\documentclass{biometrika}
\usepackage{biomet-paper}

\graphicspath{{figures/}}
\hypersetup{pdftitle={Censored quantile regression for streaming data}}

\begin{document}
\jname{Biometrika}
\jyear{}\jnum{}\jvol{}\cyear{}
\markboth{Y. Huang, H. Ma, B. Zhang and Q. Zheng}{Censored quantile regression for streaming data}
\title{Censored quantile regression for streaming data}
\author{YING HUANG}
\affil{School of Statistics and Data Science, Capital University of Economics and Business, Beijing 100070, China
\email{yingerh21@gmail.com}}
\author{HUIJUAN MA\textsuperscript{*}}
\affil{KLATASDS-MOE, School of Statistics and Academy of Statistics and Interdisciplinary Sciences, East China Normal University, Shanghai 200062, China
\email{hjma@fem.ecnu.edu.cn}}
\author{BAOXUE ZHANG}
\affil{School of Statistics and Data Science, Capital University of Economics and Business, Beijing 100070, China
\email{zhangbaoxue@cueb.edu.cn}}
\author{\and QI ZHENG\textsuperscript{*}}
\affil{Department of Bioinformatics and Biostatistics, University of Louisville, Louisville, Kentucky 40242, U.S.A.
\email{qi.zheng@louisville.edu}}
\maketitle
\thispagestyle{empty}
{\centering\small\textsuperscript{*}Corresponding authors.\par\smallskip}

\begin{abstract}
Censored quantile regression (CQR) provides a robust alternative to proportional hazards models in survival analysis, yet encounters practical challenges in streaming data scenarios due to the need for frequent estimation updates and constraints on storage capacity.
In this paper, we develop a martingale-based streaming CQR framework that enables online quantile inference for survival data.
By integrating kernel smoothing with a one-step linearization strategy,
we derive a closed-form recursive estimator that resolves optimization challenges induced by non-smooth CQR objectives.
Our incremental update algorithm achieves both computational efficiency and low storage requirements through sufficient statistics, and the framework naturally extends to distributed computing environments.
Theoretically, we establish uniform consistency and derive Bahadur representations under mild regularity conditions.
Empirically, simulations and real-data analyses demonstrate the computational
benefits and estimation performance of the proposed procedures.
\end{abstract}

\section{Introduction}
Streaming data generated by real-time sensing devices and continuous monitoring systems have spurred the need for analytical tools capable of processing sequential incoming observations, moving beyond conventional batch-based static modeling. Practical applications across precision medicine, intensive care unit (ICU) monitoring, and high-frequency financial risk assessment routinely require online statistical inference over continuously updated streams.

Although the literature on streaming data analytics has expanded rapidly, the vast majority of existing methods are tailored to fully observed, uncensored data. Mainstream online learning paradigms, including stochastic gradient descent and renewable estimation to sequential online regression, often assume that all outcome variables are immediately and accurately recorded upon arrival \citep{luo2020renewable, wang2022renewable, fan2024sequential}. In contrast, high-stakes longitudinal environments such as post-operative patient tracking, wearable biosensing, and industrial reliability monitoring frequently produce time-to-event outcomes subject to right-censoring. In these contexts, the event of interest may not have occurred by the current evaluation window, rendering classical complete-data streaming algorithms invalid and prone to substantial bias. Despite the growing prevalence of continuous time-to-event streams, rigorous analytical frameworks that simultaneously handle real-time sequential updates and incomplete survival records remain acutely underdeveloped.

Among the few methods developed for streaming censored data, most rely on the Cox proportional hazards framework \citep{cox1972regression}. Recent algorithmic extensions include recursive estimating equations \citep{xue2020online}, renewable model averaging \citep{li2025renewable}, and adaptive risk evaluation procedures \citep{ding2024renewable}.
While these advances enhance computational tractability for online inference, they remain constrained by the proportional hazards assumption. This structural restriction requires time-constant relative risks, failing to accommodate heterogeneous covariate effects across survival quantiles.
In our analysis of the SUPPORT clinical cohort in Section~5, the estimated association between metastatic cancer and survival time is nearly zero at the lower quartile and turns substantially more negative at the median and upper quartile.
Such differences across survival quantiles motivate flexible approaches that permit covariate effects to change over survival quantiles and permit efficient updates upon arrival of newly censored observations.

Censored quantile regression (CQR) offers a principled and flexible alternative for survival modeling \citep{powell1984, powell1986} by directly characterizing conditional survival quantiles and yielding interpretable, quantile-specific covariate effects. In particular, the martingale-based sequential estimating equation framework of \citet{peng2008survival} has emerged as a cornerstone paradigm, effectively accommodating conditionally independent censoring without requiring global Kaplan--Meier weights \citep{portnoy2003censored}. Nevertheless, virtually all existing censored quantile regression methodologies are designed for static batch environments and cannot be directly deployed in streaming contexts due to two fundamental bottlenecks: (1) Standard CQR objective functions and estimating equations \citep[e.g.,][]{powell1986, portnoy2003censored, peng2008survival} involve non-differentiable indicator functions, requiring computationally demanding interior-point optimization or linear programming. (2) In the martingale-based paradigm \citep{peng2008survival}, estimation is inherently sequential across the quantile continuum, where solutions at upper quantiles depend on estimates from lower quantiles. In streaming regimes, naive updating requires re-optimizing the entire quantile path over all accumulated historical records upon each batch arrival, incurring prohibitive computational overhead and memory complexity.

Recent studies have attempted to scale censored quantile regression through smoothed estimating equations \citep{he2022scalable} and distributed computing frameworks \citep{sit2023}. However, these approaches remain unsuitable for genuine streaming applications. The gradient-based optimization in \citet{he2022scalable} requires full-data iterative updates and repeated access to historical records, incurring prohibitive memory overhead and latency for real-time inference. Meanwhile, the distributed framework in \citet{sit2023} relies on locally estimated Kaplan--Meier weights across separate data nodes. Extending this framework to streaming data requires additional mechanisms for updating both the conditional Kaplan--Meier estimates and the regression coefficients as new observations arrive.
Moreover, kernel estimation of these conditional distributions imposes sample-size and bandwidth requirements that depend on the covariate dimension. These considerations motivate a streaming CQR framework that combines theoretical guarantees, low memory consumption, and recursive parameter updates without a separate conditional Kaplan--Meier estimation step.

To bridge these gaps, this paper proposes a scalable methodological framework for valid censored quantile regression on streaming survival data. By combining kernel smoothing with recursive one-step linearization, our approach resolves the coupled temporal and quantile updating bottlenecks, transforming non-smooth estimating equations into explicit, closed-form recursive updating rules. All real-time parameter updates rely solely on low-dimensional summary statistics, supporting memory-efficient execution in both single-stream and decentralized distributed environments.

The primary contributions of this work are threefold:
\begin{enumerate}
 \item \,  We begin with the classical martingale-based estimating equations for censored quantile regression \citep{peng2008survival}, whose standard implementation involves nonsmooth optimization. To overcome these computational bottlenecks, we leverage a kernel-smoothed estimating framework coupled with a one-step linearization, yielding a closed-form martingale-based quantile propagation via additively separable summary statistics.

\item \, Building on these summary statistics,  we design a batch-updating algorithm that compresses incoming data batches into fixed-dimensional summaries with $O(mp^2)$ memory complexity, excluding storage of the current batch, where $m+1$ is the number of grid points and $p$ is the dimension of covariates. This decouples sequential quantile tracking from historical raw data storage.

\item \, We extend the proposed framework to distributed settings to match decentralized data collection schemes such as multi-center clinical trials. Different from existing distributed methods \citep{sit2023} that adopt local Kaplan-Meier weighting, the proposed framework uses martingale estimating equations and aggregates node-level estimating-equation summaries to produce accurate global parameter updates. Our design avoids sharing raw data while attaining the full-sample uniform convergence rate under the stated regularity conditions.
\end{enumerate}

The remainder of this article is organized as follows. Section 2 details the methodological formulation, including the closed-form estimator, the online streaming updating scheme, and the distributed extension. Section 3 establishes the theoretical asymptotic properties, presenting uniform consistency and Bahadur representation theorems. Section 4 investigates finite-sample numerical performance and computational efficiency via simulations. Section 5 illustrates the proposed methods using SUPPORT clinical survival data and KKBox subscription duration data. 
The Supplementary Material contains technical lemmas (Appendix A) and derivations for the main theoretical results (Appendix B).

\section{The Proposed Framework}

\subsection{CQR and Martingale-Based Estimating Equations}

We begin by presenting the CQR model, reviewing the martingale estimating equations of \citet{peng2008survival}, and examining their computational limitations in streaming settings.

Let $Y=\min(\log T, \log C)$ denote the observed log-transformed event time, where $T>0$ is the failure time of interest and $C>0$ is the censoring time. The censoring indicator is $\Delta = \mathbb{I}(T \leq C)$, where $\mathbb{I}(\cdot)$ is the indicator function. Consider $n$ independent and identically distributed observations $D=\{(Y_{i}, \Delta_{i}, \bX_i), i = 1, \ldots, n\}$ drawn from the distribution of $(Y, \Delta, \bX)$,  where $\bX_i =(1, X_{i,1}, \ldots, X_{i, p-1})^{\T} \in \mathbb{R}^p$ is a $p$--dimensional vector of covariates.

We aim to estimate the $\tau$-th conditional quantile of the log-failure time, defined as $Q_{\log T}(\tau \mid \bX) = \inf\{t : \Pr(\log T \leq t \mid \bX) \geq \tau\}$. Over a pre-specified quantile range $[\tau_L, \tau_U] \subseteq (0, 1)$, we assume the linear quantile regression model:
\begin{equation}\label{1}
Q_{\log T}(\tau | \bX) = \bX^{\T}\bbeta^*(\tau), \quad \text{for ~any~} \tau \in [\tau_L, \tau_U],
\end{equation}
where the coefficient function $\bbeta^*(\cdot) \in \bR^p$ captures dynamic covariate effects across different quantiles. Additionally, we impose a standard technical assumption at the lowest quantile of interest,  $\tau_L$,
\begin{equation}\label{eq:lowQcond}
\Pr\{ Y \leq \bX^{\T}\bbeta^*(\tau_L), \Delta=0 \} = 0.
\end{equation}

Condition \eqref{eq:lowQcond} ensures that no censored observations fall below the $\tau_L$-th conditional quantile hyperplane, thereby preventing censoring from interfering with initialization at the lower boundary. In practice, because right-censoring predominantly occurs at later follow-up times (i.e., censoring times $C$ are bounded away from the lower support of $T$), this assumption is mild and can be satisfied by choosing $\tau_L$ sufficiently close to zero. This condition is standard in the CQR literature and has been widely adopted  \citep[e.g.,][]{portnoy2003censored, zheng2018high, he2022scalable}.

Denote the counting process for log-transformed observed event time as $N_i(t)=\mathbb{I}(Y_i\leq t, \Delta_i=1)$. Under the conditional independent censoring assumption in Condition C1, \citet{peng2008survival} connected the martingale structure inherent in censored data with the quantile regression model \eqref{1} as follows:
\begin{equation}\label{3}
\mathbb{E} \left[N_i(\bX_i^{\T} \bbeta^*(\tau)) \right] = \mathbb{E} \left[  \int_0^{\tau} \mathbb{I}\{ Y_i \geq \bX_i^{\T}\bbeta^*(u) \} \mathrm{d} H(u) \right],
\end{equation}
where $H(u)=-\log(1-u)$. In addition, it follows from \eqref{eq:lowQcond} that
\begin{equation}\label{4}
\begin{aligned}
&\mathbb{E}\left[\int_0^{\tau_L}\mathbb{I}\{Y_i\geq\bX_i^{\T}\bbeta^*(u)\}\mathrm{d}H(u)\right]
=\mathbb{E}\left[\int_0^{\tau_L}\left\{1-\mathbb{I}\{Y_i\leq\bX_i^{\T}\bbeta^*(u),\Delta_i=1\}\right\}\mathrm{d}H(u)\right]
=\tau_L.
\end{aligned}
\end{equation}

We now present the estimation procedure adapted from \citet{peng2008survival}, along with its corresponding equivalent convex objective function. Unlike the original formulation in \citet{peng2008survival}, our adapted procedure explicitly incorporates condition \eqref{eq:lowQcond} and the resulting identity \eqref{4}. With a slight abuse of notation, we denote the resulting estimator by $\hat{\bbeta}_{\text{PH}}(\tau)$. To estimate $\bbeta^*(\tau)$ over $\tau \in [\tau_L, \tau_U]$, we construct an equidistant grid $\{\tau_k\}_{k=0}^{m}$ on $[\tau_L, \tau_U]$ with $\tau_L = \tau_0 < \tau_1 < \dots < \tau_m = \tau_U$. We assume the estimator $\hat{\bbeta}_{\text{PH}}(\tau)$ is right-continuous and piecewise constant, with jumps occurring exclusively at the grid points. Consequently, $\hat{\bbeta}_{\text{PH}}(\tau)$ is completely determined by its values $\{\hat{\bbeta}_{\text{PH}}(\tau_k)\}_{k=0}^m$ on the grid.

For the lowest quantile $\tau_0 = \tau_L$, the estimator $\hat{\bbeta}_{\text{PH}}(\tau_0)$ is obtained by solving the estimating equation derived from \eqref{3}--\eqref{4}:
\begin{equation*}
n^{-1} \sum_{i=1}^n \left\{ N_i(\bX_i^{\top} \bbeta) - \tau_0 \right\} \bX_i = \mathbf{0}.
\end{equation*}
This equation can be recast as a convex optimization problem using the check function $\rho_{\tau}(u) = u (\tau - \mathbb{I}(u < 0))$. Letting $\varepsilon_i(\bbeta) = Y_i - \bX_i^{\top}\bbeta$ denote the $i$-th residual, $\hat{\bbeta}_{\text{PH}}(\tau_0)$ minimizes
\begin{equation}\label{eq:obj_tau0_ph}
n^{-1} \sum_{i=1}^n \left[ \Delta_i \rho_{\tau_0} \big(\varepsilon_i(\bbeta)\big) + \tau_0 (\Delta_i - 1) \bX_i^{\top} \bbeta \right].
\end{equation}
For subsequent quantiles $\tau_k$ ($1 \leq k \leq m$), the right-continuity of $\hat{\bbeta}_{\text{PH}}(\tau)$ enables recursive estimation of $\hat{\bbeta}_{\text{PH}}(\tau_k)$ by solving
\begin{equation*}
n^{-1} \sum_{i=1}^n \left[ N_i( \bX_i^{\top}\bbeta ) - \sum_{j=1}^{k} \omega_{j} \mathbb{I}\left\{ \varepsilon_i\big(\hat{\bbeta}_{\text{PH}}(\tau_{j-1})\big) \geq 0 \right\} - \tau_0 \right] \bX_i = \mathbf{0},
\end{equation*}
where $\omega_j = H(\tau_j) - H(\tau_{j-1})$. Solving this recursive equation is equivalent to minimizing the objective function
\begin{equation}\label{eq:obj_tauk_ph}
n^{-1} \sum_{i=1}^n \left[ \Delta_i \rho_{\tau_0} \big( \varepsilon_i(\bbeta)\big) + \tau_0 (\Delta_i - 1) \bX_i^{\top} \bbeta - \sum_{j=1}^{k} \omega_{j} \mathbb{I}\left\{ \varepsilon_i\big(\hat{\bbeta}_{\text{PH}}(\tau_{j-1})\big) \geq 0\right\} \bX_i^{\top} \bbeta \right].
\end{equation}
While the recursive structure in \eqref{eq:obj_tau0_ph} and \eqref{eq:obj_tauk_ph} provides a principled framework for sequential CQR estimation, its direct implementation becomes computationally challenging for large-scale streaming data or in distributed environments. This difficulty stems from the non-smooth indicator functions and the sequential dependence on historical quantile estimators, which hinder efficient real-time updates and effective parallelization.

\subsection{A novel approach for censored quantile regression}

To address the computational challenges of nonsmooth optimization while preserving statistical efficiency, we develop a kernel-smoothed CQR framework. This is achieved by replacing the discontinuous indicator function $\mathbb{I}(x > 0)$ with a differentiable kernel $K(x/h)$, where $h>0$ is a bandwidth parameter. The kernel $K(\cdot)$ is a monotonic function with bounded second derivatives, satisfying $\lim _{x \to -\infty}K(x)=0$ and $\lim _{x \to +\infty}K(x) = 1$ to ensure numerical stability. For more details on the kernel function specifications, see Condition C3 in the theoretical properties section. This substitution yields the following smoothed quantile check function:
\[
\rho_{\tau, h}(x) = x\big(K(x/h)+\tau-1\big),
\]
which has the derivative ${\rm d} \rho_{\tau, h}(x)/{\rm d} x = K(x/h)+\tau-1 + (x/h) \dot{K}(x/h)$, where $\dot{K}(\cdot)$ denotes the derivative of $K(\cdot)$. This reformulation converts the original non-smooth objectives in \eqref{eq:obj_tau0_ph} and \eqref{eq:obj_tauk_ph}  into continuously differentiable functions.
Let $ \omega_0=0$ and $\hat{\bbeta}_h(\tau_{-1})=0$. The smoothed objective function at $\tau_k, 0\leq k\leq m$ is
\begin{equation*}
\hat{L}_k(\bbeta) = n^{-1} \sum_{i=1}^n  \left[ \Delta_i \rho_{\tau_0, h} ( \varepsilon_i(\bbeta)) +  \tau_0 (\Delta_i - 1) \bX_i^{\T} \bbeta  -  \sum_{j=0}^{k}  \omega_j  K\left( \frac{\varepsilon_{i}\left(\hat{\bbeta}_h(\tau_{j-1})\right)}{h} \right) \bX_i^{\T} \bbeta\right],
\end{equation*}
and the resulting minimizer is denoted by $\hat{\bbeta}_h(\tau_{k})$.
For $0\leq k\leq m$, the first-order condition for minimizing $\hat{L}_k(\bbeta)$  is given by
\begin{align}  \label{eq2.2}
&n^{-1} \sum_{i=1}^n \bX_i \Bigg[ \Delta_i  K \left( \frac{\varepsilon_i\Big(\hat{\bbeta}_h(\tau_{k})\Big)}{h} \right) + \Delta_i \frac{\varepsilon_i\Big(\hat{\bbeta}_h(\tau_{k})\Big)}{h} \dot{K} \left( \frac{\varepsilon_i\Big(\hat{\bbeta}_h(\tau_{k})\Big)}{h} \right)\nonumber\\
&\hspace{2.2in}\left.- (\Delta_i - \tau_0) +\sum_{j=0}^{k}  \omega_j  K\left( \frac{\varepsilon_{i}\left(\hat{\bbeta}_h(\tau_{j-1})\right)}{h} \right) \right] =0.
\end{align}

Although \eqref{eq2.2} is smooth, it remains nonlinear in $\hat{\bbeta}_h(\tau_k)$ and generally has no closed-form solution. While standard algorithms, such as Newton--Raphson or gradient descent, can solve these equations numerically, they demand repeated passes over the full dataset,
making them costly in streaming and distributed settings.
To circumvent this optimization bottleneck, we exploit readily available, consistent initial estimators $\bar{\bbeta}(\tau_k)$ constructed from historical batches in sequential streams. Following the one-step linearization approach of \citet{chen2019quantile}, we substitute $\bar{\bbeta}(\tau_k)$ for $\hat{\bbeta}_h(\tau_k)$ inside the kernel components $K(\cdot)$. This surrogate substitution linearizes estimating equations, delivering closed-form estimators for all $0 \le k \le m$:
\begin{align*} 
	\hat{\bbeta}_{h}(\tau_{k}) = & \left[ \sum_{i=1}^n \Delta_i\bX_i \bX_i^{\T} \frac{1}{h}\dot{K} \left( \frac{\varepsilon_i\left( \bar{\bbeta}(\tau_{k})\right)}{h} \right) \right]^{-1} \times \Bigg[ \sum_{i=1}^n \bX_i \left\lbrace  \Delta_i  K \left( \frac{\varepsilon_i\left( \bar{\bbeta}(\tau_{k})\right)}{h} \right) \right. \\
	& \hspace{1in}+ \left. \Delta_i \frac{Y_i}{h} \dot{K} \left( \frac{\varepsilon_i\left( \bar{\bbeta}(\tau_{k})\right)}{h} \right)- (\Delta_i - \tau_0)  + \sum_{j=0}^{k} \omega_j  K\left( \frac{\varepsilon_{i}\left(\hat{\bbeta}_h(\tau_{j-1})\right)}{h} \right) \right\rbrace
	\Bigg].
\end{align*}

To simplify notation, we define three core quantities for the full estimation procedure. Given the observed dataset $D=\{(Y_{i}, \Delta_{i}, \bX_i), i = 1, \ldots, n\}$ and bandwidth $h>0$, let
 \begin{align}
 &V_h(\bbeta;D) =  \sum_{i =1}^{n} \Delta_{i} \bX_{i} \bX_{i} ^{\T}\frac{1}{h} \dot{K} \Big( \frac{\varepsilon_{i}\left(\bbeta\right)}{h} \Big), \nonumber \\
 &U_h(\bbeta;D) = \sum_{i =1}^{n} \bX_{i} \left[\Delta_{i} K \Big( \frac{\varepsilon_{i}\left(\bbeta\right)}{h} \Big) + \Delta_{i}  \frac{Y_{i} }{h} \dot{K} \Big( \frac{\varepsilon_{i}\left(\bbeta\right)}{h} \Big) - (\Delta_{i}  - \tau_0)\right],
 \label{UVWdef}\\
 &W_{h,k}(\bbeta;D) = \sum_{i =1}^{n} \omega_{k}\bX_{i} K\Big( \dfrac{\varepsilon_{i}\left(\bbeta\right)}{h} \Big). \nonumber
 \end{align}
Then, the closed-form estimators can be re-expressed as
 \begin{align} \label{eq3}
 \hat{\bbeta}_{h}(\tau_k)  &= \left[ V_{h}(\bar{\bbeta}(\tau_k);D)\right] ^{-1}\left[ U_h(\bar{\bbeta}(\tau_k); D) +  \sum_{j=0}^{k} W_{h,j}(\hat{\bbeta}_{h}(\tau_{j-1});D)\right], ~~k \ge 0.
 \end{align}
The closed-form estimators in \eqref{eq3} avoid iterative optimization procedures, such as interior-point and gradient-based methods, thereby removing a major computational bottleneck in censored quantile regression. Their tractability follows from the additive structure of \(V_h\), \(U_h\), and \(W_{h,k}\), which are constructed from covariates, kernel function evaluations, and quantile increments.

This additive representation also lends itself naturally to streaming and distributed computation. Incoming observations can be processed in batches and compressed into fixed-dimensional summaries requiring \(O(mp^2)\) storage, eliminating the need to retain or repeatedly scan all previously observed data. In distributed settings, worker nodes compute these summaries in parallel and transmit only the aggregated quantities at each refinement iteration, reducing communication relative to transferring individual-level records.

\subsection{Online Updating CQR for Streaming Data}
In a streaming environment, observations arrive sequentially and may not be available for subsequent analysis. We therefore seek an update that processes each incoming batch once and does not require storage of the accumulated raw data.
Let $D_{0}=\{(Y_{0,i}, \Delta_{0,i}, \bX_{0,i})\}_{i=1}^{n_0}$ denote an initial batch. Applying the method of \citet{peng2008survival} (i.e., solving Equation \eqref{eq:obj_tauk_ph}) to $D_0$ yields a consistent initial coefficient path $\{\widetilde{\bbeta}^{(0)}(\tau_k)\}_{k=0}^m$.
Subsequent observations arrive in batches $D_b=\{(Y_{b,i},\Delta_{b,i},\bX_{b,i})\}_{i=1}^{n_b}$ for $b \ge 1$, and $\widetilde{\bbeta}^{(b)}(\tau_k)$ denotes the estimator obtained after processing batch $b$. We associate each batch with a bandwidth $h^{(b)}$ chosen according to its sample size, and the theoretical rate conditions are given in Section~\ref{theoretical}.

For each $\tau_k$, the most recent estimator $\widetilde{\bbeta}^{(b-1)}(\tau_k)$ serves as the pilot value in the one-step update. Using only observations in $D_b$, define
\[
\widetilde{V}^{(b)}_{k} := V_{h^{(b)}}\Big(\widetilde{\bbeta}^{(b-1)}(\tau_k);D_b\Big) \quad \text{and} \quad \widetilde{U}^{(b)}_{k} := U_{h^{(b)}}\Big(\widetilde{\bbeta}^{(b-1)}(\tau_k);D_b\Big).
\]
Within batch $b$, estimation proceeds sequentially from lower to higher quantiles, and we recursively construct the cumulative quantile adjustment statistics. Set $\widetilde{W}^{(b)}_{-1}=\mathbf{0}$ and $\widetilde{\bbeta}^{(b)}(\tau_{-1})=\mathbf{0}$. After obtaining the estimator at $\tau_{k-1}$, compute
\begin{align*}
\widebar{W}^{(b)}_k
&=W_{h^{(b)},k}\Big(\widetilde{\bbeta}^{(b)}(\tau_{k-1});D_b\Big),\\
\widetilde{W}^{(b)}_k
&=\widetilde{W}^{(b)}_{k-1}+\widebar{W}^{(b)}_k
=\sum_{j=0}^kW_{h^{(b)},j}\Big(\widetilde{\bbeta}^{(b)}(\tau_{j-1});D_b\Big).
\end{align*}
The term $\widetilde{W}^{(b)}_k$ carries the martingale-based dependence across quantile levels within the current batch $b$. Combining these quantities gives the online update
\begin{equation}\label{eq2.5}
\widetilde{\bbeta}^{(b)}(\tau_k)
=\left(\widetilde{V}^{(b)}_k\right)^{-1}
\left\{\widetilde{U}^{(b)}_k+\widetilde{W}^{(b)}_k\right\},
\qquad 0\leq k\leq m.
\end{equation}
Thus, information from earlier batches enters the current update through the pilot path $\widetilde{\bbeta}^{(b-1)}(\cdot)$, whereas $\widetilde{W}^{(b)}_k$ accounts for the sequential dependence across quantile levels. Unlike cumulative-summary approaches such as \citet{chen2019quantile}, the proposed procedure does not retain running sums of statistics from all preceding batches. 

 \begin{algo}\label{algorithm 2} Online Updating Algorithm for Censored Quantile Regression.
	\begin{algorithmic}[1]
		\Statex \textbf{Input}: Quantile levels $\{\tau_k\}_{k=0}^m$, initial batch $D_0=\{(Y_{0,i}, \Delta_{0,i}, \bX_{0,i})\}_{i=1}^{n_0}$, initial estimates $\{\widetilde{\bbeta}^{(0)}(\tau_k)\}_{k=0}^m$ derived from $D_0$,  streaming batches \(\{D_1, D_2, \cdots\}\), and bandwidth sequence $\{h^{(b)}\}_{b=1}^{\infty}$.
		\Statex \textbf{Output}: Online estimators $\{\widetilde{\bbeta}^{(b)}(\tau), \tau\in[\tau_{L},\tau_{U}]\}_{b=1}^{\infty}$. 
		
		\For{each $b$} 
		\State Receive and process batch $D_b = \{(Y_{b,i}, \Delta_{b,i}, \bX_{b,i})\}_{i=1}^{n_b}$. 
		\For{$k = 0$ \textbf{to} $m$}
		\State Compute localized sufficient statistics at $\tau_k$:
		\begin{align*}
			& \widetilde{V}^{(b)}_{k} := V_{h^{(b)}}(\widetilde{\bbeta}^{(b-1)}(\tau_k);D_b), \qquad
			\widetilde{U}^{(b)}_{k} := U_{h^{(b)}}(\widetilde{\bbeta}^{(b-1)}(\tau_k);D_b), \qquad \text{ and }\\
			&\widebar{W}^{(b)}_{k} := 
			W_{h^{(b)},k}(\widetilde{\bbeta}^{(b)}(\tau_{k-1}); D_b) . 
		\end{align*}
		\State Update the recursive statistics:
		$$
		\widetilde{W}^{(b)}_{k} := \sum_{j=0}^{k} \widebar{W}^{(b)}_{j}  =
		\widetilde{W}^{(b)}_{k-1}  + \widebar{W}^{(b)}_{k}. 
		$$
		
		\State Compute the closed-form online estimator:
		$$
		\widetilde{\bbeta}^{(b)}(\tau_k)= 
		(\widetilde{V}^{(b)}_{k})^{-1}(\widetilde{U}^{(b)}_{k} +\widetilde{W}^{(b)}_{k} ).	
		$$
		\EndFor
		\State Discard raw data $D_b$ and retain $\widetilde{\bbeta}^{(b)}(\tau_k)$ for $k=0,\cdots,m$. 
		\EndFor
	\end{algorithmic}
\end{algo} 

Algorithm~\ref{algorithm 2} summarizes the resulting online updating procedure. Each batch update proceeds in three steps: constructing $\widetilde{V}^{(b)}_k$ and $\widetilde{U}^{(b)}_k$ evaluated at the prior coefficient path, recursively computing the cross-quantile correction $\widetilde{W}^{(b)}_k$, and solving the linear system in \eqref{eq2.5}. Because these three summary matrices are additive across observations, they can be accumulated in a single pass over the current batch $D_b$. Once updated, the raw observations and batch-level summaries are discarded; only the updated coefficient path $\{\widetilde{\bbeta}^{(b)}(\tau_k)\}_{k=0}^m$ is retained for the next batch. Maintaining the summaries across all $m+1$ quantile levels requires only $O(mp^2)$ working memory, which is independent of the cumulative sample size. Consequently, the proposed algorithm eliminates the need to store or revisit historical data while preserving the consistency of the quantile estimates in streaming regimes, as shown in Section~\ref{theoretical}.

\subsection{Divide-and-Conquer CQR for Large-Scale Data}
 Large datasets are often partitioned across worker nodes because of storage, governance, or computational constraints. Examples include multicenter clinical databases and geographically distributed sensor systems. In such settings, a useful CQR procedure should exploit parallel computation while limiting communication and avoiding the transfer of individual-level records. The additive structure of $V_h$, $U_h$, and $W_{h,k}$ in \eqref{UVWdef} provides a direct route to such a procedure.

 Suppose the full sample is partitioned into disjoint datasets $D_1,\ldots,D_B$, with $n_b=|D_b|$ and $n=\sum_{b=1}^B n_b$. Let $\{\hat{\bbeta}^{(0)}(\tau_k)\}_{k=0}^m$ be a consistent initial coefficient path, obtained, for example, from a pilot subset using the method of \citet{peng2008survival}. Starting from this path, we perform $q$ refinement iterations. At iteration $g$ ($g \ge 1$), the central node broadcasts $\hat{\bbeta}^{(g-1)}(\cdot)$, and every worker evaluates the kernel-based summaries at bandwidth $h_g$. For $0\leq k\leq m$, worker $b$ computes
\begin{align*}
\hat{V}^{(b,g)}_k
=V_{h_g}\big\{\hat{\bbeta}^{(g-1)}(\tau_k);D_b\big\}, 
\quad \text{and}  \quad
\hat{U}^{(b,g)}_k
=U_{h_g}\big\{\hat{\bbeta}^{(g-1)}(\tau_k);D_b\big\}.
\end{align*}

As in the streaming procedure, the quantile levels are updated sequentially within each refinement iteration. Set $\hat{\bbeta}^{(g)}(\tau_{-1})=\mathbf{0}$ and $\hat{W}^{(b,g)}_{-1}=\mathbf{0}$. Once the central node has obtained $\hat{\bbeta}^{(g)}(\tau_{k-1})$, worker $b$ forms
\begin{align*}
\widebar{W}^{(b,g)}_k
&=W_{h_g,k}\big\{\hat{\bbeta}^{(g)}(\tau_{k-1});D_b\big\},\\
\hat{W}^{(b,g)}_k
&=\hat{W}^{(b,g)}_{k-1}+\widebar{W}^{(b,g)}_k
=\sum_{j=0}^kW_{h_g,j}\big\{\hat{\bbeta}^{(g)}(\tau_{j-1});D_b\big\}.
\end{align*}
The workers transmit these local summaries to the central node, which aggregates them and updates the global estimator according to
\begin{align}
\hat{\bbeta}^{(g)}(\tau_k)
=&\left[\sum_{b=1}^B
V_{h_g}\big\{\hat{\bbeta}^{(g-1)}(\tau_k);D_b\big\}\right]^{-1}
\sum_{b=1}^B\Bigg[
U_{h_g}\big\{\hat{\bbeta}^{(g-1)}(\tau_k);D_b\big\}\nonumber\\
&\hspace{1.35in}+\sum_{j=0}^k
W_{h_g,j}\big\{\hat{\bbeta}^{(g)}(\tau_{j-1});D_b\big\}
\Bigg],\qquad 0\leq k\leq m.\label{eq2.7}
\end{align}
The updated coefficient $\hat{\bbeta}^{(g)}(\tau_k)$ is then broadcast to workers before moving to $\tau_{k+1}$. This synchronization preserves cross-quantile dependence from the martingale estimating equation.

Algorithm~\ref{algorithm 1} summarizes the distributed computation. Each quantile update consists of parallel local evaluation, central aggregation and solution of \eqref{eq2.7}, and broadcast of the updated coefficient. No raw observations leave a worker node. This property limits data movement, but the transmitted summaries should not by themselves be interpreted as providing a formal privacy guarantee.

The procedure also avoids estimating a separate censoring distribution at each worker. Distributed CQR methods based on local Kaplan-Meier weights, such as \citet{sit2023}, introduce node-specific nuisance estimates whose accuracy may vary with local sample size and censoring patterns. In contrast, the proposed method avoids localized estimation and aggregates the martingale-based estimating quantities directly. Under the conditions presented in Section~\ref{theoretical}, our estimator is shown to achieve statistical equivalence to the full-data estimator on convergence.

For dense $p\times p$ summaries, each worker transmits $O(mp^2)$ values per refinement iteration, so total worker-to-center communication is $O(mBp^2)$. Broadcasts require an additional $O(mBp)$ values and are therefore of lower order when $p$ is not fixed at one. If the data are evenly divided, so that $n_b=n/B$, the parallel computation time per iteration is
$O\{m(n/B+B)p^2+mp^3\}$. The three terms correspond to local summary construction, central aggregation, and the solution of $m+1$ linear systems. Relative to centralized processing, parallelization reduces the leading data-processing term from $O(mnp^2)$ to $O(mnp^2/B)$, subject to the aggregation and synchronization overheads shown above.
 \begin{algo}\label{algorithm 1} Distributed CQR Algorithm with $q$-Iteration Refinement.
	\begin{algorithmic}[1]
		\Statex \textbf{Input}: Distributed batches $\{D_b\}_{b=1}^B$ across workers, quantile levels $\{\tau_k\}_{k=0}^m$, initial values $\{\hat{\bbeta}^{(0)}(\tau_k)\}_{k=0}^m$, iterations $q$, bandwidths $\{h_g\}_{g=1}^q$. 
		\Statex \textbf{Output}: Global estimators $\{\hat{\bbeta}^{(q)}(\tau_k)\}_{k=0}^m$. 
		
		\For{$g = 1$ \textbf{to} $q$} 
		\State Broadcast \( \{\hat{\bbeta}^{(g-1)}(\tau_k)\}_{k=0}^m \) to all workers. 
		\For{$k = 0$ \textbf{to} $m$} 
		\For{$b = 1$ \textbf{to} $B$} (in parallel on workers)
		\State Compute local statistics: 
		\begin{align*}
			&\hat{V}_{k}^{(b,g)} := V_{h_g}(\hat{\bbeta}^{(g-1)}(\tau_k); D_b), \quad
			\hat{U}_{k}^{(b,g)} := U_{h_g}(\hat{\bbeta}^{(g-1)}(\tau_k); D_b), \quad \text{ and}\\
			& \widebar{W}_{k}^{(b,g)} := 
			W_{h_g, k}(\hat{\bbeta}^{(g)}(\tau_{k-1}); D_b).
		\end{align*}
		
		\State Update the recursive quantile statistics:
		$$
		\hat{W}_{k}^{(b,g)} := \sum_{j=0}^{k} \widebar{W}_{j}^{(b,g)} =
		\hat{W}_{k-1}^{(b,g)} + \widebar{W}_{k}^{(b,g)}. 
		$$
		\EndFor
		\State Update global estimator:
		$$
		\hat{\bbeta}^{(g)}(\tau_k) = 
		\left( \sum_{b=1}^{B}\hat{V}_{k}^{(b,g)}\right) ^{-1} \left( \sum_{b=1}^{B}\left[ \hat{U}_{k}^{(b,g)} + \hat{W}_{k}^{(b,g)} \right]  \right).
		$$
		Broadcast $\hat{\beta}^{(g)}(\tau_k)$ to all workers before proceeding to the next quantile level.
		\EndFor
		\EndFor
	\end{algorithmic}
\end{algo}

\section{Theoretical Properties}\label{theoretical}
To establish the theoretical properties of the estimator, we impose the following regularity conditions:
\begin{enumerate}
 	\item[C1]
 	\, Conditional on $\bX_i$, the failure and censoring times are independent, $T_i\perp C_i\mid\bX_i$. The covariates $\bX_i \in \mathbb{R}^p$ are uniformly bounded with $\|\bX_i\|_{\infty} \le M$ almost surely for some $M<\infty$. The population covariance matrix $ \bE[\bX \bX^{\T}]$ is uniformly positive definite with $\lambda_{\min} \left( \bE[\bX \bX^{\T}]\right) \ge \lambda > 0$, where $\lambda_{\min}(\cdot)$ denotes the minimal eigenvalue.

 	\item[C2]
    \, The conditional distribution functions $F_Y(u | \bX) = \mathbb{P}(Y \le u | \bX)$ and $G(u | \bX) = \mathbb{P}(Y \le u, \Delta = 1|\bX)$ admit Lebesgue densities with respect to $u$ uniformly over the support of $\bX$, denoted respectively by $f_Y(u | \bX) = \partial F_Y(u | \bX)/\partial u$ and $g(u | \bX) = \partial G(u | \bX)/\partial u$. On a fixed neighbourhood of $\{\bX^{\T}\bbeta^*(\tau):\tau\in[\tau_L,\tau_U]\}$, $f_Y(\cdot\mid\bX)$ and $g(\cdot\mid\bX)$ are twice continuously differentiable, with uniformly bounded second derivatives.
    In addition, assume that both densities are globally $L$-Lipschitz continuous in $u$, i.e., for all $u, v \in \mathbb{R}$,
 	$$
	|f_Y(u|\bX) - f_Y(v|\bX)| \le L | u -v |,  \quad | g(u|\bX) - g(v|\bX)| \le L | u -v |, \quad  \text{for some } L>0. 
	$$
 	There also exist constants $0<\underline{f}\le \bar{f} < \infty$, and $0<\underline{g}\le \bar{g} < \infty$ such that for all $\tau\in [\tau_{L},\tau_{U}]$, $\underline{f} \le f_Y(\bX^{\top}\bbeta^*(\tau)|\bX) \le \bar{f} $ and $\underline{g} \le g(\bX^{\top}\bbeta^*(\tau)|\bX) \le \bar{g}$. 
   In addition, for each $\tau \in [\tau_L, \tau_U]$, we define $\mathbf{\Sigma}_{\tau}= \mathbb{E}\left[\bX \bX^{\T} f_Y\left( \bX^{\T} \bbeta^*(\tau) \mid \bX \right) \right]$ and $\bGamma_{\tau} = \allowbreak\mathbb{E}\left[ \bX \bX^{\T} g\left(  \bX^{\T} \bbeta^*(\tau) \mid \bX \right) \right]$. For simplicity, $\mathbf{\Sigma}_{k}= \allowbreak\mathbb{E}\left[\bX \bX^{\T} f_Y\left( \bX^{\T} \bbeta^*(\tau_k) \mid \bX \right) \right]$ and $\bGamma_{k} = \mathbb{E}\left[ \bX \bX^{\T} g\left(  \bX^{\T} \bbeta^*(\tau_k) \mid \bX \right) \right]$.

 	\item[C3]
 	\,  The kernel $K: \mathbb{R} \to [0,1]$ is Lipschitz continuous, approximating $\mathbb{I}(u>0)$, and satisfies $K(u)=0$ for $u\le -1$ and $K(u)=1$ for $u\ge 1$.
 	The function $K$ is three times continuously differentiable. Its derivative $\dot{K}(u)=\mathrm{d}K(u)/\mathrm{d}u$ is a symmetric density supported on $[-1,1]$ satisfying $\dot K(\pm1)=\ddot K(\pm1)=0$, $\int_{-1}^{1}\dot{K}(u)\,\mathrm{d}u=1$, and with bounded third derivative. Thus, $\dot K$ and $u\dot K(u)$ are Lipschitz continuous.
\end{enumerate}

Condition C1 guarantees the well-posedness of estimating equations by enforcing uniform covariate boundedness and population covariance positive definiteness, jointly preventing instability in kernel-weighted matrices $\hat{V}_{b,k}$.
Condition C2 resolves the fundamental identifiability challenge in censored quantile regression through dual density regularity. The Lipschitz continuity enforces uniform smoothness of quantile-specific loss surfaces, while their uniform bounds constrain the entropy of kernel-weighted empirical processes. Crucially, the censoring density lower bound $\underline{g}>0$ eliminates tail non-identifiability, whereas $\bar{f}$ maintains uniform curvature conditions for the information matrix $\mathbf{\Sigma}(\tau)$ across $\tau \in [\tau_L, \tau_U]$. Condition C3 specifies a boundary-exact kernel smoothing process that eliminates boundary effects in extreme quantile estimation through compactly supported derivative $\dot{K}$, balancing bias and variance in the non-parametric part of the model.

Under the preceding conditions, we first establish uniform consistency and a
uniform Bahadur representation for the closed-form estimator. We then apply
these two propositions to the online and distributed procedures.

\begin{proposition}[Uniform consistency for closed-form estimators in \eqref{eq3}]\label{theorem1}
Suppose Conditions \textup{C1}--\textup{C3} hold, and assume the following:
(1) there exists a constant $C_\beta > 0$ such that $
        \|\bbeta^*(\tau) - \bbeta^*(\tau')\| \leq C_\beta |\tau - \tau'|, \quad \forall\, \tau, \tau' \in [\tau_L, \tau_U]$; (2) the bandwidth satisfies $h=o(1)$ and $p\log n =o(nh^2)$, and the initial estimator satisfies $
        \sup_{\tau \in [\tau_L, \tau_U]} \|\bar{\bbeta}(\tau) - \bbeta^*(\tau)\| \leq r_{\init} = o(h)$; (3) the grid $\{\tau_k\}_{k=0}^m \subset [\tau_L, \tau_U]$ satisfies
$
        n^{-1} \leq \min_{1 \leq k \leq m} |\tau_k - \tau_{k-1}| \leq \max_{1 \leq k \leq m} |\tau_k - \tau_{k-1}| = o(n^{-1/2}h)$. Then, there exists a constant $C_1 > 0$ independent of $n$ such that
\[
    \sup_{\tau \in [\tau_L, \tau_U]} \|\hat{\bbeta}(\tau) - \bbeta^*(\tau)\| \leq C_1 \left( \frac{r_{\init}^2}{h} + h^2+\sqrt{\frac{p \log n}{n}} \right)
\]
with probability at least $1 - 10n^{-p}$.
\end{proposition}

Proposition \ref{theorem1} establishes uniform consistency for the closed-form estimators defined in \eqref{eq3} across the quantile levels $\tau \in [\tau_L, \tau_U]$. This result quantifies the interplay between initial estimation error, kernel smoothing bias, and stochastic variability. 

\begin{remark}\label{rmk1}
	If $h\asymp n^{-\gamma}$, Proposition \ref{theorem1} allows any
	$\gamma\in(0,1/2)$. When $\gamma \ge 1/4$, the smoothing bias satisfies
	$h^2=o(\sqrt{p\log n/n})$, and the bound reduces to the one used below for
	the online estimator in Theorem \ref{theorem1.1}.
	Thus, the proposed estimator attains the target uniform rate
	$O(\sqrt{p\log n/n})$ \citep{peng2008survival} whenever the contribution of
	the initial estimator is of no larger order:
	$
	r_{\init}^2/h
	=O\left(\sqrt{p\log n/n}\right)$.
	Equivalently,
	$r_{\init}
	=O\left(
	n^{-(\gamma/2+1/4)}(p\log n)^{1/4}
	\right)$.
	Since $\gamma<1/2$, this requirement also implies $r_{\init}=o(h)$. In the
	special case $\gamma=1/3$, it reduces to
	$r_{\init}^2=O(n^{-5/6}(p\log n)^{1/2})$.
	For $\gamma < 1/4$, the term $h^2$ is non-negligible in a single
	update; retaining it in Proposition \ref{theorem1} permits the iterative
	bias-reduction scheme in Theorem \ref{theorem:distributed_consistency}. 
	At $\gamma=1/4$, the smoothing bias is negligible relative to $\sqrt{p\log n/n}$, but remains of order $n^{-1/2}$ and therefore requires separate consideration for pointwise inference.
\end{remark}

Uniform consistency controls the magnitude of the estimation error but does
not identify its leading stochastic component, which is needed for
distributional approximation and statistical inference. We therefore next
derive a uniform Bahadur representation for the closed-form estimator. This
representation separates the estimation error into an additive 
sample score and a higher-order remainder, thereby quantifying the effects of
kernel smoothing and the initial estimator. Its additive leading term also
provides the theoretical link from the single-sample estimator to the online
and distributed procedures considered below.

\begingroup\setlength{\labelsep}{0pt}
\begin{proposition}[Uniform Bahadur representation for closed-form estimators in \eqref{eq3}]
	\label{theorem2}
	Under the conditions of Proposition \ref{theorem1}, suppose additionally that $h^2=O\!\left(\sqrt{p n^{-1} \log n}\right)$ and $r_{\init}^2/h
	=o\!\left(\sqrt{p n^{-1} \log n}\right)$. 
	Then there exists a deterministic sequence $a_n\to0$ such that, with
	probability at least $1-20n^{-p}$, the estimator $\hat{\bbeta}(\tau)$ admits
	the following representation uniformly over $\tau\in[\tau_L,\tau_U]$:
	\begin{align*}
		&\bGamma_{\tau} \left(\hat{\bbeta}(\tau) - \bbeta^*(\tau)\right) + \int_{\tau_0}^{\tau} \mathbf{\Sigma}_{u} \left(\hat{\bbeta}(u) - \bbeta^*(u) \right)\mathrm{d} H(u) \\
		= &  \frac{1}{n}\left[U_{h}(\bbeta^*(\tau); D)+\sum_{i \in D} \int_{\tau_L}^{\tau} \bX_i K\Big( \frac{Y_i - \bX_i^{\top}\bbeta^*(u) }{h} \Big) \mathrm{d} H(u)-V_{h}(\bbeta^*(\tau); D)\bbeta^*(\tau) \right]+ R_n(\tau), 
	\end{align*}
	where $
	\sup_{\tau\in[\tau_L,\tau_U]}\|R_n(\tau)\|
	\leq a_n\sqrt{pn^{-1}\log n}$.
\end{proposition}
\endgroup

Proposition \ref{theorem2} provides a uniform Bahadur representation for the
closed-form estimator $\hat{\bbeta}(\tau)$ over $[\tau_L,\tau_U]$. The leading
term is additive across observations because $U_h$, $V_h$, and the integrated
kernel score are all sample-wise sums. This representation provides the
basis for analyzing the batch-updated estimator: at update $b$, the estimator
from batch $b-1$ is used as the pilot, while the leading stochastic term is
formed using only the observations in the incoming batch $D_b$.

The remainder $R_n(\tau)$ contains the pilot, empirical-process, matrix-approximation and grid errors, which are uniformly $o(\sqrt{p\log n/n})$ under the additional conditions in Proposition \ref{theorem2}. The additive smoothed score on the right-hand side generally has a nonzero expectation of order $h^2$. A centered pointwise root-$n$ limit requires separate control of this bias and of the remainder at the $n^{-1/2}$ scale.

\subsection{Theoretical Properties of Online Updating CQR}
We first apply Propositions \ref{theorem1} and \ref{theorem2} to the online
updating estimator.  The estimator from batch $b-1$, $\widetilde{\bbeta}^{(b-1)}(\tau)$,
provides a natural initial value for the update based on batch $b$. Suppose
inductively that $r^{(b-1)}= \sup_{\tau \in [\tau_L, \tau_U]} \|\widetilde{\bbeta}^{(b-1)}(\tau) - \bbeta^*(\tau)\|$ attains the optimal rate, so that $
r^{(b-1)}
=O\left(\sqrt{pn_{b-1}^{-1}\log n_{b-1}}\right).
$
Proposition \ref{theorem1} shows that the error at update $b$ consists of the
preceding-estimator contribution, the smoothing bias, and the current-batch
stochastic error. With
$h^{(b)}\asymp n_b^{-\gamma}$ and $\gamma\in(1/4,1/2)$, we have
$
p\log n_b=o\left(n_b(h^{(b)})^2\right)$ and $
(h^{(b)})^2
=o\left(\sqrt{pn_b^{-1}\log n_b}\right).
$
Therefore, the preceding-estimator contribution is the only additional term
that must be controlled. Under the inductive rate from batch $b-1$, this
requires
\[
\frac{p\log n_{b-1}}{n_{b-1}h^{(b)}}
=o\left(\sqrt{\frac{p\log n_b}{n_b}}\right).
\]
A convenient sufficient condition is $n_{b-1}\leq n_b=O(n_{b-1}^{\kappa})$, $1\leq\kappa<\frac{1}{\gamma+1/2}$.

    \begin{theorem}[Uniform consistency for batch-update estimators in \eqref{eq2.5}]\label{theorem1.1}
Suppose Conditions \textup{C1}--\textup{C3} hold uniformly over
batches, and the true coefficient path satisfies the Lipschitz condition
in Proposition \ref{theorem1}. Let
$
h^{(b)}\asymp n_b^{-\gamma},
\gamma\in(1/4,1/2)$ and assume that the initial estimator satisfies
\[
\sup_{\tau\in[\tau_L,\tau_U]}
\|\bar{\bbeta}(\tau)-\bbeta^*(\tau)\|
\leq C_1\sqrt{\frac{p\log n_1}{n_1}},
\]
where $C_1$ is the constant in Proposition \ref{theorem1}.
Suppose that, for every $b\geq2$,
$
n_{b-1}\leq n_b=O\left(n_{b-1}^{\kappa}\right)
$ for
some fixed $\kappa$ satisfying
$
1\leq\kappa<(\gamma+1/2)^{-1},
$
For each batch $b$, let
$\tau_L=\tau_0^{(b)}<\cdots<\tau_{m^{(b)}}^{(b)}=\tau_U$ satisfy
\[
n_b^{-1}\leq
\min_{1\leq k\leq m^{(b)}}
\left(\tau_k^{(b)}-\tau_{k-1}^{(b)}\right)\leq
\max_{1\leq k\leq m^{(b)}}
\left(\tau_k^{(b)}-\tau_{k-1}^{(b)}\right)
=o\left(n_b^{-1/2}h^{(b)}\right).
\]
Then, for each fixed $b\geq1$ and sufficiently large $n_1$,
\[
\mathbb P\left[
\bigcap_{\ell=1}^b
\left\{
\sup_{\tau\in[\tau_L,\tau_U]}
\|\widetilde{\bbeta}^{(\ell)}(\tau)-\bbeta^*(\tau)\|
\leq2C_1\sqrt{\frac{p\log n_\ell}{n_\ell}}
\right\}
\right]
\geq
1-10\sum_{\ell=1}^b n_\ell^{-p}.
\]
 \end{theorem}
 When $\gamma=1/3$, any $1\leq\kappa<6/5$ is admissible. In a streaming
application, an incoming batch may be buffered or divided into smaller
sub-batches so that the relative batch-size condition is satisfied before
each update.

Theorem \ref{theorem1.1} shows that, for any fixed number of updates, the
batch-update estimator is uniformly consistent over the entire quantile
interval and attains the rate
$O\{(p\log n_b/n_b)^{1/2}\}$ at batch $b$. Thus, the recursive use of the
preceding estimator as a pilot does not accumulate estimation error across
batches: each updated estimator has the same order of accuracy as an
estimator constructed directly from a sample of size $n_b$. The condition
$1\leq\kappa<(\gamma+1/2)^{-1}$ permits the incoming batch to be larger than
the preceding batch, while preventing it from growing so rapidly that the
previous estimator ceases to provide a sufficiently accurate warm start.

In addition, if $
n_{b-1}^{1+\delta}=O(n_b),
n_b=O(n_{b-1}^{\kappa}),
0<\delta<\kappa-1$, and
$\kappa<(\gamma+1/2)^{-1}$, it can be shown that
$N_b=\sum_{l=0}^b n_l \asymp n_b$. Consequently, the rate in Theorem \ref{theorem1.1} can be written
as $O(\sqrt{p\log N_b/N_b})$, which agrees with the corresponding uniform rate of the Peng-Huang estimator based on all $N_b$ observations. Thus, the proposed batch-update estimator can attain the same convergence rate as the full-sample estimator.

For the $b$th update, Proposition \ref{theorem2} is applied with
$n=n_b$, $h=h^{(b)}$, and
$\bar{\bbeta}=\widetilde{\bbeta}^{(b-1)}$. Theorem
\ref{theorem1.1} gives the preceding estimator the uniform rate
$O_p\{\sqrt{p\log n_{b-1}/n_{b-1}}\}$, so its quadratic contribution to the
current $b$th  update is $
O_p\left((n_{b-1}h^{(b)})^{-1}p\log n_{b-1}\right)$.
The relative batch-size condition in Theorem \ref{theorem1.1} makes this
term negligible relative to $\sqrt{p\log n_b/n_b}$. Consequently, the
preceding estimator from the $b-1$th batch provides a sufficiently accurate warm start, and the
updated estimator in the $b$th batch inherits the uniform Bahadur representation stated
in the following theorem without requiring the raw observations from
earlier batches.

 \begin{theorem}[Uniform Bahadur representation for online estimators in \eqref{eq2.5}]\label{theorem:online_bahadur}
	Under the conditions of  Theorem \ref{theorem1.1}, the online censored quantile regression estimator $\widetilde{\bbeta}^{(b)}(\tau)$ satisfies the following Bahadur representation uniformly over $\tau \in [\tau_L, \tau_U]$: 
	\begin{align*}
		&\bGamma_{\tau}
		\left\{\widetilde{\bbeta}^{(b)}(\tau)-\bbeta^*(\tau)\right\}
		+ \int_{\tau_0}^{\tau}\mathbf{\Sigma}_{u}
		\left\{\widetilde{\bbeta}^{(b)}(u)-\bbeta^*(u)\right\}\,\mathrm{d}H(u)
		\\=&
		\frac{1}{n_b}\Bigg[U_{h^{(b)}}\bigl(\bbeta^*(\tau);D_b\bigr)
		+\sum_{i\in D_b}\int_{\tau_L}^{\tau}\bX_i K\left(\frac{Y_i-\bX_i^{\top}\bbeta^*(u)}{h^{(b)}}\right)\,\mathrm{d}H(u)
		\Bigg.
\\&\qquad\qquad\Bigg. - V_{h^{(b)}}\bigl(\bbeta^*(\tau);D_b\bigr) \bbeta^*(\tau)\Bigg]
		+R_{n_b}(\tau),
	\end{align*}
	where 
	$
	\sup_{\tau\in[\tau_L,\tau_U]} \|R_{n_b}(\tau)\|
	\leq a_{n_1,b}\sqrt{p n_b^{-1} \log n_b},
	$
	with probability at least  $1 - 20\sum_{l=1}^{b}n_{l}^{-p}$.
\end{theorem} 

Theorem \ref{theorem:online_bahadur} provides a basis for simultaneous
inference over the quantile interval. By separating an additive leading score
from a uniformly negligible remainder, the representation facilitates the
derivation of limiting distributions and covariance estimators. Moreover,
the required quantities can be updated without revisiting earlier raw
observations, preserving the storage and computational advantages of the
online procedure.

\subsection{Theoretical Properties of Divide-and-Conquer CQR}
We first establish uniform consistency of the multi-round distributed
estimator and then derive its Bahadur representation.
\begin{theorem}[Uniform consistency for distributed estimators in \eqref{eq2.7}]
	\label{theorem:distributed_consistency}
	Suppose that Conditions \textup{C1}--\textup{C3} hold and that the true
	coefficient path satisfies the Lipschitz condition in Proposition
	\ref{theorem1}. Suppose that,  the initial estimator
	satisfies $
	\sup_{\tau\in[\tau_L,\tau_U]}
	\|\hat{\bbeta}^{(0)}(\tau)-\bbeta^*(\tau)\|
	\leq r_0=O(n^{-a_0})$ for some $0<a_0\leq 1/2$.
	Fix $\gamma\in(1/4,1/2)$ and define
	\[
	q_\gamma
	=
	\min\left\{g\geq1:
	\left(\frac{4}{3}\right)^{g-1}a_0
	\geq\frac14+\frac{\gamma}{2}
	\right\}.
	\]
	For $1\leq g<q_\gamma$, choose $
	h_g\asymp n^{-\frac23(4/3)^{g-1}a_0}$, $h_{q_\gamma}\asymp n^{-\gamma}$
	and assume that the quantile grid satisfies
	\[
	n^{-1}\leq\min_{1\leq k\leq m}(\tau_k-\tau_{k-1}),
	\leq 
	\max_{1\leq k\leq m}(\tau_k-\tau_{k-1})
	=o\left(n^{-1/2}h_{q_\gamma}\right).
	\]
	Then, for some constant $C>0$ and all sufficiently large $n$,
	\[
	\mathbb P\left\{
	\sup_{\tau\in[\tau_L,\tau_U]}
	\|\hat{\bbeta}^{(q_\gamma)}(\tau)-\bbeta^*(\tau)\|
	\leq C\sqrt{\frac{p\log n}{n}}
	\right\}
	\geq1-10q_\gamma n^{-p}.
	\]
\end{theorem}

The preliminary bandwidth schedule is asymptotically equivalent to
$h_g\asymp r_{g-1}^{2/3}$, which balances
$r_{g-1}^2/h_g$ and $h_g^2$, reducing the error from order
$r_{g-1}$ to order $r_{g-1}^{4/3}$ at each refinement. Thus, if
$r_0=O(n^{-a_0})$, the error exponent increases from $a_0$ to
$(4/3)^g a_0$ until it reaches the full-sample stochastic rate. The value
$q_\gamma$ is the smallest number of rounds that makes the final update with
$h_{q_\gamma}\asymp n^{-\gamma}$ attain this rate. 
Each refinement round has parallel computational cost
$O\{m(n/B+B)p^2+mp^3\}$ and communication cost $O(mBp^2)$. Hence the total
cost through round $q_\gamma$ is linear in $q_\gamma$. Additional rounds do
not improve the first-order rate, so stopping at $q_\gamma$ balances
statistical precision and computation.

We next strengthen this result by deriving a uniform Bahadur representation
for the refined estimator.
\begin{theorem}[Uniform Bahadur representation for distributed estimators in
	\eqref{eq2.7}]
	\label{theorem:distributed_bahadur}
	Suppose that the conditions of Theorem
	\ref{theorem:distributed_consistency} hold, and let $q_\gamma$ and the
	bandwidths $h_1,\ldots,h_{q_\gamma}$ be specified as in Theorem
	\ref{theorem:distributed_consistency}. After
	obtaining $\hat{\bbeta}^{(q_\gamma)}$, perform one additional refinement in
	\eqref{eq2.7} with a deterministic bandwidth
	$h_{q_\gamma+1}\asymp n^{-\gamma}$ and the same quantile grid. Then  for all sufficiently
	large $n$, with probability at least $
	1-(10q_\gamma+20)n^{-p}$,
	the following representation holds 
	\begin{align*}
		&\hspace{0.2in}\bGamma_\tau
		\left\{\hat{\bbeta}^{(q_\gamma+1)}(\tau)-\bbeta^*(\tau)\right\}
		+\int_{\tau_0}^{\tau}\mathbf\Sigma_u
		\left\{\hat{\bbeta}^{(q_\gamma+1)}(u)-\bbeta^*(u)\right\}
		\,\mathrm dH(u)\\
		&=\frac{1}{n}\Bigg[
		U_{h_{q_\gamma+1}}\{\bbeta^*(\tau);D\}
		+\sum_{i\in D}\int_{\tau_L}^{\tau}\bX_i
		K\left\{\frac{Y_i-\bX_i^{\T}\bbeta^*(u)}{h_{q_\gamma+1}}\right\}
		\,\mathrm dH(u)\\
		&\hspace{1.15in}
		-V_{h_{q_\gamma+1}}\{\bbeta^*(\tau);D\}\bbeta^*(\tau)
		\Bigg]+R_n^{(q_\gamma+1)}(\tau),
	\end{align*}
	uniformly over
	$\tau\in[\tau_L,\tau_U]$, where
	$\sup_{\tau\in[\tau_L,\tau_U]}
	\|R_n^{(q_\gamma+1)}(\tau)\|
	\leq o_p\left(\sqrt{pn^{-1}\log n}\right)$.
\end{theorem}

Theorem \ref{theorem:distributed_bahadur} shows that, after the refinement
rounds required for uniform consistency, one additional distributed update
has the same leading stochastic representation as the corresponding pooled
estimator. Because the leading term is additive across workers, the result
supports pooled-sample inference without transferring individual-level data.

\section{Simulation}\label{simulation}

We evaluate the finite-sample accuracy and computational performance of the proposed streaming and distributed CQR procedures through Monte Carlo simulations. All experiments are implemented in \textsf{R}, with the proposed closed-form updates implemented in \textsf{C++} through \textsf{Rcpp} and \textsf{RcppArmadillo} \citep{eddelbuettel2011rcpp}. We adopt the two data-generating models from \citet{peng2008survival}, with homoscedastic errors in Case~1 and heteroscedastic errors in Case~2. The censoring distributions are chosen to attain a nominal 25\% censoring rate. We conduct $R=300$ Monte Carlo replications for each configuration. Both proposed procedures estimate the coefficient paths over $\mathcal T=\{0.10,0.11,\ldots,0.80\}$, and performance is reported at $\tau\in\{0.25,0.50,0.75\}$. Supplementary Appendix~D gives the model specifications, bandwidths and performance measures.

\subsection{Streaming Data Setting}\label{sec:sim-stream}

Each stream begins with $n_0=500$ observations, from which the \citet{peng2008survival} estimator supplies the initial coefficient path. The first update uses $n_1=n_0$ new observations. For $b\ge2$, we set $n_b=\lfloor n_{b-1}^{1.05}\rfloor$, adjusting the final batch to reach the target sample size. The streaming estimator $\widetilde{\bbeta}$ follows the update in~\eqref{eq2.5} and takes the preceding coefficient path as its pilot. The full-data benchmark uses all observations available at the corresponding evaluation point.

We first examine estimation accuracy at $n=30{,}000$. The streaming estimator has absolute biases below 0.018 for all reported coefficients and quantiles in Case~1. Full-data fitting yields smaller empirical standard errors and root mean squared errors, while the streaming procedure obtains its estimates using only the current batch and the preceding coefficient path. At $n=30{,}000$, the final streaming update processes 10,948 observations without revisiting historical data. Supplementary Tables~S4 and~S1 give the results for the two cases.

\begin{figure}[tbp]
	\centering
	\includegraphics[width=0.9\linewidth]{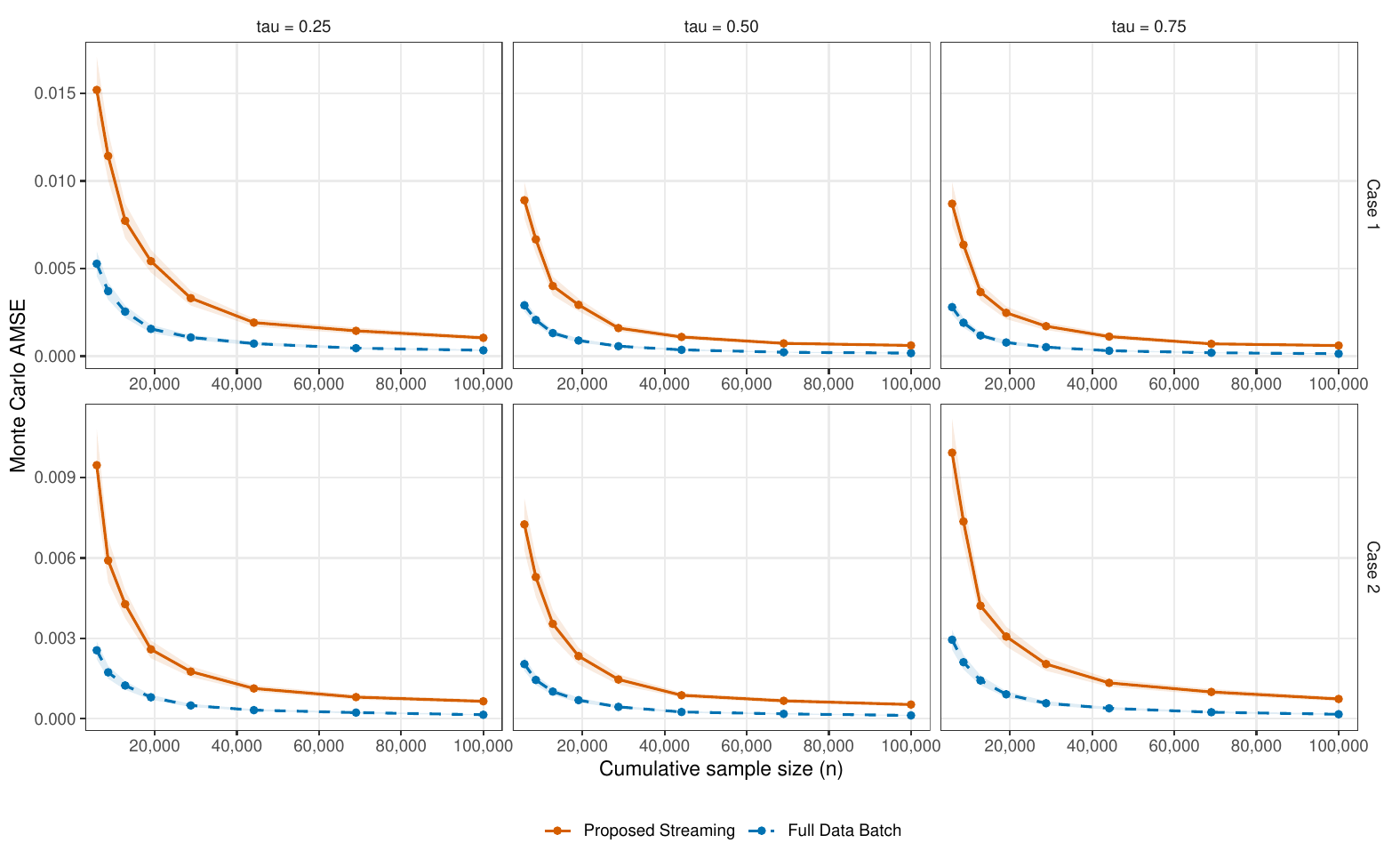}
	\caption{AMSE of the proposed streaming estimator and the full-data benchmark \citet{peng2008survival} upon successive batch arrivals for $n \ge 5,000$. The top and bottom rows are Cases~1 and~2, and columns correspond to $\tau=0.25,0.50,0.75$. Shaded bands show two Monte Carlo standard errors around estimated AMSE.}
	\label{fig1}
\figurealt{Six panels plot average mean squared error against cumulative sample size. Both curves decline at all three quantiles under both error models. The absolute gap between streaming and full-data estimates narrows as observations accumulate.}
\end{figure}

To examine performance as data accumulate, we conduct a separate experiment with 300 independent streams, each with a total sample size of $n=100{,}000$. Figure~\ref{fig1} shows decreasing average mean squared error (AMSE) across the three coefficients as data accumulate in both cases and at all three target quantiles. At $\tau=0.50$, streaming AMSE decreases from $8.89\times10^{-3}$ at $n=5865$ to $6.09\times10^{-4}$ at $n=100{,}000$ in Case~1, and from $7.26\times10^{-3}$ to $5.30\times10^{-4}$ in Case~2.

\begin{figure}[tbp]
	\centering 
	\includegraphics[width=0.9\linewidth]{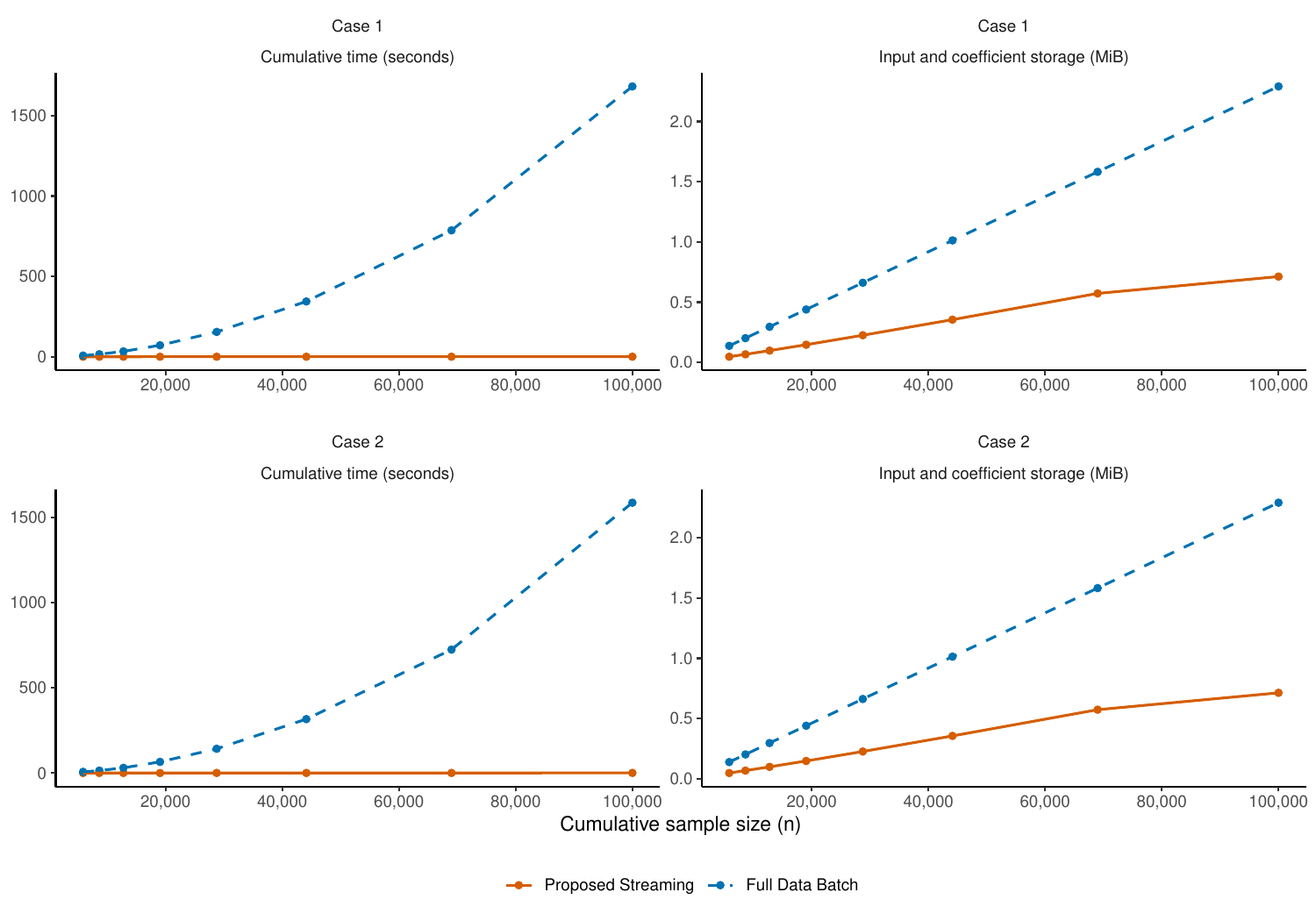}
	\caption{Cumulative fitting time (left column) and estimated storage for input data and coefficient arrays in MiB (right column), plotted against cumulative sample size $n$. The top and bottom rows show Cases~1 and~2, respectively. 
	}
	\label{fig2}
\figurealt{In both error models the cumulative cost of refitting all observations increases steeply. The streaming update takes about half a second in total at 100,000 observations and uses about 31\% of the estimated storage of the full-data fit.}
\end{figure}

Figure~\ref{fig2} compares cumulative fitting time and estimated memory usage across identical batch arrivals. At $n=100{,}000$, the mean cumulative times are 0.512 and 0.514 seconds for the streaming procedure in Cases~1 and~2, respectively, compared with 1681.18 and 1588 seconds for the full-data benchmark. These correspond to ratios of approximately 3285 and 3090 between the benchmark and streaming cumulative times. Although the absolute times and their ratios are implementation-specific, their growth patterns illustrate the cost of repeated full-data refitting. At $n=100{,}000$, the estimated storage requirements are 0.712~MiB for the streaming procedure and 2.292~MiB for the benchmark in both cases, corresponding to a reduction of approximately 68.9\%, where $1~\mathrm{MiB}=2^{20}$ bytes.

\subsection{Distributed Data Setting}\label{sec:sim-dist}

We investigate the iteration requirements, estimation accuracy, and computational performance of the distributed CQR estimator in two separately simulated experiments. The observations are divided into $B$ equal subsets, each containing $n_b=n/B$ observations. The proposed estimator is initialized by the \citet{peng2008survival} estimator fit on the first subset and estimates the coefficient path on $\mathcal T$.

The first experiment considers $n\in\{2000,10000,30000\}$ and $B\in \{5,10,20,40\}$. Supplementary Table~S5 reports the mean and standard deviation of the iteration counts among successful replications, together with their number out of 300. The mean iteration counts decline from 7.96--9.84 at $n=2000$ to 4.02--4.68 at $n=30000$, indicating that only a modest number of refinement rounds is needed in these experiments. All 300 replications are valid in every configuration with $n=30000$. At $n=2000$ and $B=40$, where each node contains 50 observations, the valid counts are 223 and 193 for Cases~1 and~2, respectively. Thus, a modest number of refinement rounds is sufficient once the initial local fit is stable, whereas very small worker samples can compromise initialization or convergence.

The second experiment fixes $n_b=200$ and varies $B\in\{10,50,100,200\}$, giving total sample sizes $n\in\{2000,10000,20000,40000\}$. We compare the proposed estimator with an R reconstruction of Algorithm~2 of \citet{sit2023}, using identical samples and partitions within each replication. At $B=10$, the methods have similar AMSE in Case~1, while the comparison estimator has lower AMSE in Case~2. For $B\geq50$, the proposed estimator has lower AMSE at all three quantiles in both cases. At $B=200$, its relative AMSE reductions are 45.0\%, 52.5\%, and 65.5\% in Case~1, and 18.7\%, 30.4\%, and 57.8\% in Case~2, for $\tau=0.25,0.50,0.75$, respectively (Supplementary Fig.~S1). Across the eight configurations, the ratio of comparison to proposed mean time ranges from approximately 260 to 721 (Supplementary Fig.~S2).

\section{Data applications}\label{sec:applications}
In both applications, we process records in a fixed random order to simulate arrivals.
\subsection{Clinical survival in the SUPPORT cohort}\label{sec:support}
The preprocessed SUPPORT cohort contains 8873 patients with 31.97\% right-censoring and a median observed follow-up of 231 days \citep{knaus1995support,katzman2017data}. We model conditional log survival time using age, comorbidity count, cancer status, heart rate, white blood cell count and sodium. Initial estimation uses 2000 patients, followed by batches of 2000 and 4873. Both the streaming and full-data estimates associate greater age and higher heart rate with shorter survival at all three quartiles. The estimated metastatic-cancer effect is small at the lower quartile and more negative at the median and upper quartile. Streaming estimates at the latter quantiles are $-1.570$ and $-2.217$, compared with $-1.654$ and $-2.046$ for the full-data method. Streaming generally has larger bootstrap standard errors. Mean fitting times are 0.773 and 12.081 seconds, respectively. Table~\ref{tab:support_online} gives all streaming and full-data estimates. Supplementary Table~S2 gives the distributed results.

\begin{table}[tbp]
\setlength{\tabcolsep}{3.5pt}
\renewcommand{\arraystretch}{1}
\tbl{Streaming CQR estimates for SUPPORT ($n=8873$)}{%
\begin{tabular}{lrrrrrrr}
		\toprule
		\multirow{2}{*}{Variable} & \multicolumn{2}{c}{$\tau=0.25$} & \multicolumn{2}{c}{$\tau=0.50$} & \multicolumn{2}{c}{$\tau=0.75$} & \multirow{2}{*}{\shortstack{Mean time\\(seconds)}} \\
		\cmidrule(lr){2-3}\cmidrule(lr){4-5}\cmidrule(lr){6-7}
		& Est & $10^3$ ESE & Est & $10^3$ ESE & Est & $10^3$ ESE & \\
		\midrule
		\multicolumn{8}{l}{\textit{Proposed streaming $\widetilde{\bbeta}$, $n_0=2000$}}\\[2pt]
		Intercept & 6.978 & 1414.14 & 9.789 & 1446.49 & 10.508 & 1568.80 & \multirow{8}{*}{0.773} \\
		Age (per 10 years) & -0.164 & 41.33 & -0.386 & 50.31 & -0.398 & 56.40 &  \\
		Comorbidity count & 0.170 & 49.66 & -0.054 & 53.68 & -0.107 & 52.76 &  \\
		Nonmetastatic cancer & -0.835 & 146.00 & -1.386 & 216.23 & -0.853 & 227.11 &  \\
		Metastatic cancer & 0.089 & 135.48 & -1.570 & 137.42 & -2.217 & 154.11 &  \\
		Heart rate (per 10 bpm) & -0.064 & 18.73 & -0.118 & 26.46 & -0.041 & 19.54 &  \\
		$\log(1+\mathrm{WBC})$ & -0.371 & 95.33 & -0.103 & 105.66 & -0.054 & 98.31 &  \\
		Sodium (per 5 mmol/L) & -0.051 & 47.89 & 0.012 & 50.31 & 0.028 & 54.28 &  \\
		\midrule
		\multicolumn{8}{l}{\textit{Full-data PH $\hat{\bbeta}_{\mathrm{PH}}$}}\\[2pt]
		Intercept & 6.777 & 901.27 & 8.393 & 1094.62 & 9.846 & 912.97 & \multirow{8}{*}{12.081} \\
		Age (per 10 years) & -0.198 & 31.69 & -0.403 & 30.81 & -0.312 & 28.26 &  \\
		Comorbidity count & 0.148 & 33.69 & -0.064 & 35.89 & -0.171 & 27.60 &  \\
		Nonmetastatic cancer & -0.765 & 89.25 & -1.543 & 135.28 & -0.656 & 129.50 &  \\
		Metastatic cancer & -0.109 & 95.00 & -1.654 & 102.08 & -2.046 & 74.70 &  \\
		Heart rate (per 10 bpm) & -0.091 & 12.36 & -0.096 & 16.28 & -0.045 & 11.47 &  \\
		$\log(1+\mathrm{WBC})$ & -0.160 & 68.19 & -0.097 & 75.03 & 0.082 & 46.25 &  \\
		Sodium (per 5 mmol/L) & -0.038 & 32.36 & 0.061 & 38.82 & 0.018 & 32.81 &  \\
		\bottomrule
	\end{tabular}}
\label{tab:support_online}
\begin{tabnote}
Est denotes the original-sample coefficient estimate; only ESE is multiplied by $10^3$. ESEs and mean fitting times use the same 100 valid patient-level bootstrap resamples.
\end{tabnote}
\end{table}

\subsection{Subscription durations in KKBox}\label{sec:kkbox}
The KKBox analytic sample comprises 23,590 subscription episodes from 19,144 users, with 19.77\% right-censoring \citep{kvamme2019time,kkbox2017data}. We model time to churn, defined by the 30-day renewal rule, using age, log plan price, log registration duration and prior churn. Initial batches of 1000 and 2000 episodes yield six and four updates. Both streaming fits recover the positive price and negative prior-churn associations of the full-data benchmark. At the median, their prior-churn estimates are $-1.401$ and $-1.367$, compared with $-1.409$ for full-data fitting. Over 20 and 50 balanced nodes, the maximum absolute difference between the two proposed distributed coefficient paths at the three reported quantiles is 0.0051. Supplementary Tables~S6 and~S3 give coefficients, bootstrap standard errors and fitting times.

Both applications use 100 bootstrap resamples, taken at the patient or user level, with resamples and partitions shared across methods. The proposed implementations fit the full 66-point quantile grid and the reconstructed distributed benchmark fits the three target quantiles. All nodes are logical partitions on one computer. Supplementary Appendix~E gives the preprocessing, timing and resampling details.

\section*{Data availability}
The preprocessed SUPPORT data are available from the DeepSurv repository \citep{katzman2017data}. The KKBox source data are available from Kaggle \citep{kkbox2017data}, subject to its access requirements and terms of use.

\section*{Declaration of the use of generative AI and AI-assisted technologies}
During the preparation of this work the authors used OpenAI Codex to adapt the manuscript to the journal's LaTeX format and assist with figure descriptions and the presentation of simulation and application results.
After using this tool, the authors reviewed and edited the content as necessary and take full responsibility for the content of the publication.

\section*{Acknowledgement}
This work is partly supported by the Fundamental and Interdisciplinary Disciplines Breakthrough Plan of the Ministry of Education of China (JYB2025XDXM904) and National Natural Science Foundation of China (12471253, 72331005, 72531003).

\section*{Supplementary material}
The Supplementary Material includes technical lemmas, proofs of the propositions and theorems, the full simulation and application designs, coefficient tables, resampling details and additional performance figures.

\bibliographystyle{biometrika}
\bibliography{resbib}
\end{document}


\jname{Biometrika}
\jyear{}\jnum{}\jvol{}\cyear{}
\markboth{Y. Huang, H. Ma, B. Zhang and Q. Zheng}{Supplementary material}
\title{Censored quantile regression for streaming data}
\author{YING HUANG}
\affil{School of Statistics and Data Science, Capital University of Economics and Business, Beijing 100070, China
\email{yingerh21@gmail.com}}
\author{HUIJUAN MA\textsuperscript{*}}
\affil{KLATASDS-MOE, School of Statistics and Academy of Statistics and Interdisciplinary Sciences, East China Normal University, Shanghai 200062, China
\email{hjma@fem.ecnu.edu.cn}}
\author{BAOXUE ZHANG}
\affil{School of Statistics and Data Science, Capital University of Economics and Business, Beijing 100070, China
\email{zhangbaoxue@cueb.edu.cn}}
\author{\and QI ZHENG\textsuperscript{*}}
\affil{Department of Bioinformatics and Biostatistics, University of Louisville, Louisville, Kentucky 40242, U.S.A.
\email{qi.zheng@louisville.edu}}
\maketitle
\thispagestyle{empty}
{\centering\small\textsuperscript{*}Corresponding authors.\par\smallskip}

\begin{abstract}
Appendices A and B give technical lemmas and proofs of the main results. Appendix C gives additional numerical results. Appendices D and E give the full simulation design, computational comparisons and application analyses. Notation, Conditions C1--C3 and the lower-quantile assumption follow Sections 2 and 3 of the main paper. Propositions 1 and 2 and Theorems 1--4 refer to the main paper.
\end{abstract}
\renewcommand{\thesection}{\Alph{section}}
\numberwithin{equation}{section}

\section{Technical lemmas}\label{app:technical-lemmas}

\noindent\textbf{Notation and Framework.} Throughout this appendix, the subscript $k$ denotes quantities associated with the quantile level $\tau_k$ (e.g., $\bbeta^*_k, \hat{\bbeta}_k$), and the superscript $(b)$ indicates batch-specific estimators (e.g., $\hat{\bbeta}^{(b)}_k, \widetilde{\bbeta}^{(b)}_k$). We utilize the following conventions:
\begin{enumerate}
\item \, Estimators: Barred symbols ($\bar{A}$) for initial values; hatted symbols ($\widehat{A}$) for closed-form batch estimators; tilded symbols ($\widetilde{A}$) for online estimates.
\item \, Norms and Sets: For vectors, $\|\cdot\|_q$ denotes the $L_q$ norm, and
$\|\cdot\|$ denotes the Euclidean norm. For matrices, $\|\cdot\|$ denotes the induced Euclidean operator norm (spectral norm). For $r>0$, define $\Theta(r):=\{\balpha\in\mathbb{R}^p:\|\balpha\|\le r\}$.
\item \, Asymptotics: The symbol $\lesssim$ denotes inequality up to a constant independent of $n$ and $k$ ($a \lesssim b \implies a \le C_1 b$), and $\asymp$ denotes equivalence in order ($a \asymp b \implies C_1 b \le a \le C_2 b$). $C_j$ denotes generic positive constants that may vary by line and may depend on $p$, the fixed kernel, and the regularity bounds, as specified in the proofs.
\item \, Empirical Process: $\mathbb{G}(Z_i) := Z_i - \mathbb{E}(Z_i)$ denotes the centered empirical variable.
\item \, Residuals: For each $\tau_k$ ($0 \le k \le m$), let $\bbeta^*_k = \bbeta^*(\tau_k)$ be the true coefficient vector. We define the true residual as $\varepsilon_{i,k} = \varepsilon_{i}(\bbeta^*(\tau_k)) = Y_i - \bX_i^{\T} \bbeta^*_k$.
\item \, Grid Construction: We employ two covering nets:
\begin{enumerate}
\item Sphere Covering: Let $\mathcal{S}_{1/3}^{p-1}$ be a $(1/3)$-covering net of the unit sphere $\mathcal{S}^{p-1}$ with centers $\{\bs_1, \dots, \bs_{d_p}\}$. By Lemma 3 in \citet{cai2010optimal}, $|\mathcal{S}_{1/3}^{p-1}| \le 7^p$. For any $\bs \in \mathcal{S}^{p-1}$, there exists $\bs_j \in \mathcal{S}_{1/3}^{p-1}$ such that $\|\bs - \bs_j\| \le 1/3$.
\item Parameter Covering: Fix $\tau_k$ and consider $\bbeta$ such that $\balpha = \bbeta - \bbeta_k^* \in \Theta(r)$. The parameter-dependent residual is $\varepsilon_{i}(\bbeta) = \varepsilon_{i,k} - \bX_i^{\T}\balpha$. We partition the hypercube $[-1, 1]^p$ into a grid $\{\balpha_l\}$ of size $n^p$ by dividing each coordinate interval into $n$ segments. For any deviation $\balpha$, there exists $\balpha_l$ satisfying $\|\balpha - r\balpha_l\| \le 2r \sqrt{p}/ n$.
\end{enumerate}
\end{enumerate}
Throughout the technical lemmas, $h$ denotes a deterministic bandwidth satisfying $0<h<1$, $h\to0$, and $p\log n=o(nh)$ as $n\to\infty$. Additional bandwidth conditions are imposed as stated in the corresponding propositions and theorems. 
Let $r = r_n$ denote a deterministic sequence controlling the radius of the parameter neighborhood $\Theta(r_n)$, with $r_n = o(h)$. Each concentration statement holds for a fixed $\tau_k$. When applying these results simultaneously over the quantile grid, we take a union bound across its $m + 1$ grid points.

\begin{lemma}\label{lem:concentration_components}
Under Conditions \textup{C1}--\textup{C3}, for every $\tau_k$, there exists a constant $C_1>0$ that does not depend on $k$ such that, when $n$ is sufficiently large, each of the following inequalities holds with probability at least $1-4n^{-3p}$:
\begin{align*}
	&\textup{(i)} && \left\| \sum_{i=1}^n \mathbb{G} \left[ K\left( \frac{\varepsilon_{i,k}}{h} \right) \bX_i\right] \right\| \le C_1 \sqrt{p n \log n}; \\
	&\textup{(ii)} && \left\| \sum_{i=1}^n \mathbb{G}\left[ \Delta_i \dot{K}\left( \frac{\varepsilon_{i,k}}{h} \right) \bX_i \right]\right\| \le C_1 \sqrt{pnh\log n}; \\
	&\textup{(iii)} && \left\| \sum_{i=1}^n \mathbb{G}\left[ \Delta_i \frac{\varepsilon_{i,k}}{h} \dot{K}\left( \frac{\varepsilon_{i,k}}{h} \right) \bX_i \right] \right\| \le C_1 \sqrt{pnh\log n}; \\
	&\textup{(iv)} && \left\| \sum_{i=1}^n \mathbb{G}\left[ \int_{\tau_L}^{\tau_k} K\left( \frac{\varepsilon_{i}(\bbeta^{*}(u))}{h} \right) \mathrm{d}H(u) \bX_i \right] \right\| \le C_1 \sqrt{p n\log n}.
\end{align*}
\end{lemma}

\begin{proof}
(i) By the sphere covering property on $\mathcal{S}_{1/3}^{p-1}$:
\begin{align*}
&\hspace{0.2in} \left\|\sum_{i=1}^n \mathbb{G} \left[ K\left( \frac{\varepsilon_{i,k}}{h} \right) \bX_i \right] \right\|
= \sup_{\bs\in \mathcal{S}^{p-1} }\left|\sum_{i=1}^n \mathbb{G} \left[ K\left( \frac{\varepsilon_{i,k}}{h} \right) \bs^{\T}\bX_i\right]\right| \\
&\le \max_{j}\left|\sum_{i=1}^n \mathbb{G} \left[ K\left( \frac{\varepsilon_{i,k}}{h} \right) \bs_j^{\T}\bX_i \right]\right| + \max_{j}\sup_{\|\bs-\bs_j\|\le 1/3}\left|\sum_{i=1}^n \mathbb{G} \left[ K\left( \frac{\varepsilon_{i,k}}{h} \right) \left(\bs-\bs_j\right)^{\T}\bX_i \right]\right| \\
&\le \max_{j} \left|\sum_{i=1}^n \mathbb{G} \left[ K\left( \frac{\varepsilon_{i,k}}{h} \right) \bs_j^{\T}\bX_i\right]\right| + \frac{1}{3}\left\|\sum_{i=1}^n \mathbb{G} \left[ K\left( \frac{\varepsilon_{i,k}}{h} \right) \bX_i \right]\right\|,
\end{align*}
which implies
\begin{equation}
\left\|\sum_{i=1}^n \mathbb{G} \left[ K\left( \frac{\varepsilon_{i,k}}{h} \right) \bX_i \right]\right\| \le \frac{3}{2}\max_{j} \left| \sum_{i=1}^n \mathbb{G} \left[ K\left( \frac{\varepsilon_{i,k}}{h} \right) \bs_j^{\T}\bX_i\right]\right|. \label{eq:lem1_sphere_bound}
\end{equation}
Define the scalar random variable $Z_{1,i}^{(j)} = K\left(h^{-1}\varepsilon_{i,k}\right)\bs_j^{\T}\bX_i$. By Conditions C1 and C3, $0 \le K(\cdot) \le 1$ and $\|\bX_i\| \le \sqrt{p}M$, so $|Z_{1,i}^{(j)}| \le C_2$ almost surely for some constant $C_2 > 1$. Consequently, $|\mathbb{G}(Z_{1,i}^{(j)})|\leq 2C_2$, while $\mathrm{Var}(Z_{1,i}^{(j)}) \le \mathbb{E}[(\bs_j^{\T}\bX_i)^2] \le pM^2 \le C_2^2$. By Bernstein's inequality, for any $x > 0$:
\[
\mathbb{P}\left( \left|\sum_{i=1}^{n}\mathbb{G}\left[Z_{1,i}^{(j)}\right] \right| > x\right) \le 2\exp\left(-\frac{1}{2}\frac{x^2}{C_2^2n + 2C_2 x/3}\right).
\]
Choosing $x = 10C_2\sqrt{pn \log n}$, for sufficiently large $n$, we have:
\begin{align*}
&
\mathbb{P}\left( \left|\sum_{i=1}^{n}\mathbb{G}\left[Z_{1,i}^{(j)} \right]\right| > 10C_2\sqrt{p n \log n }\right)\\ &\quad\le 2\exp\left(-\frac{1}{2}\frac{100C_2^2 pn \log n}{C_2^2n + \frac{20}{3}C_2^2 \sqrt{pn \log n }} \right) \le 2n^{-4p}.
\end{align*}
Setting $C_1 \ge 15C_2$ and combining with \eqref{eq:lem1_sphere_bound}, a union bound over the at most $7^p$ points of $\mathcal{S}_{1/3}^{p-1}$ yields
\begin{align*}
&\hspace{0.2in}\mathbb{P}\left(\left\| \sum_{i=1}^n \mathbb{G}\left[ K\left( \frac{\varepsilon_{i,k}}{h} \right) \bX_i \right] \right\| > C_1\sqrt{p n\log n } \right)\\
&
\le \mathbb{P}\left( \max_{j}\left|\sum_{i=1}^{n}\mathbb{G}\left[Z_{1,i}^{(j)} \right]\right| > 10C_2 \sqrt{pn \log n}\right) \le 2\times 7^{p}\times n^{-4p} \le n^{-3p},
\end{align*}
for all sufficiently large $n$.

(ii) Define $Z_{2,i}^{(j)} = \Delta_i \dot{K} ( h^{-1}\varepsilon_{i,k} )\bs_j^{\T}\bX_i$. By Condition C3, $\dot{K}(\cdot)$ is supported on $[-1,1]$ and bounded, so $|Z_{2,i}^{(j)}| \le C_3$ almost surely for some constant $C_3>0$. Consequently, $|\mathbb{G}(Z_{2,i}^{(j)})|\leq 2C_3$. Applying the change of variable $u = (y - \bx^{\T}\bbeta_k^*)/h$, the second moment satisfies:
\begin{align*}
&\hspace{0.2in}\mathbb{E}\left[\left(Z_{2,i}^{(j)}\right)^2\right]
= h \int \left(\int \dot{K}^2(u) g\left(\bx^{\T}\bbeta_k^* + hu \mid \bx \right) \mathrm{d} u \right)\left(\bs_j^{\T}\bx\right)^2 \mathrm{d}F_{\bX}(\bx) \\
&\leq h \int \left(\int \dot{K}^2(u)\left[g\left(\bx^{\T}\bbeta_k^*\mid\bx\right)+Lh|u|\right] \mathrm{d} u \right)\left(\bs_j^{\T}\bx\right)^2 \mathrm{d}F_{\bX}(\bx)\\
&\le (\bar{g}+L) h \int \int \dot{K}^2(u) \mathrm{d} u \left(\bs_j^{\T}\bx\right)^2 \mathrm{d}F_{\bX}(\bx) \le C_4 h,
\end{align*}
for some constant $C_4>0$, where the second inequality follows because $h<1$ and $|u|\leq 1$ on the support of $\dot K$, together with Condition C2; the third inequality follows from $\int \dot{K}^2(u)\mathrm{d}u<\infty$ and Condition C1. By Bernstein's inequality:
\[
\mathbb{P}\left( \left|\sum_{i=1}^{n}\mathbb{G}\left[Z_{2,i}^{(j)} \right]\right| > x\right) \le 2\exp\left(-\frac{1}{2}\frac{x^2}{C_4nh + 2C_3x/3} \right).
\]
Setting $x = 10\sqrt{C_4pnh\log n}$, under the condition $p\log n=o(nh)$:
\[
\mathbb{P}\left( \left|\sum_{i=1}^{n}\mathbb{G}\left[Z_{2,i}^{(j)} \right]\right| > 10\sqrt{C_4pnh\log n}\right) \le 2n^{-4p}.
\]
Setting $C_1 \ge 15\sqrt{C_4}$ and applying the covering bound completes the proof of (ii).

(iii) Define $Z_{3,i}^{(j)} = \Delta_i h^{-1}\varepsilon_{i,k} \dot{K} ( h^{-1}\varepsilon_{i,k})\bs_j^{\T}\bX_i$. Since $\dot{K}(u) = 0$ for $|u| > 1$, we have $| h^{-1}\varepsilon_{i,k} \dot{K} ( h^{-1}\varepsilon_{i,k})| \le | \dot{K} ( h^{-1}\varepsilon_{i,k})|$. Thus $|Z_{3,i}^{(j)}|\leq C_3$. The rest of the proof follows identically from (ii).

(iv) Since $\int_{\tau_L}^{\tau_k} K(h^{-1}\varepsilon_{i}(\bbeta^*(u))) \mathrm{d}H(u) \le H(\tau_U) - H(\tau_L) = \log\left((1-\tau_L)/(1-\tau_U)\right) < \infty$, the summands are bounded uniformly over $k$, and the result follows from the same Bernstein and sphere-covering argument as in (i). Taking $C_1$ to be the maximum of the constants required in Parts (i)--(iv) gives a single constant that does not depend on $k$.
\end{proof}

\begin{lemma}\label{lem:smoothed_loss_diff}
Under Conditions \textup{C1}--\textup{C3}, if $r=o(h)$, then there exist constants $C_1,C_2>0$, neither of which depends on $k$, such that, for every $\tau_k$, uniformly over $\bbeta - \bbeta_k^* \in \Theta(r)$
\begin{enumerate}
\item[$(i)$]
\begin{align}
	& \left\| \mathbb{E}\left[ \Delta_i \left(K\left(\dfrac{\varepsilon_{i}(\bbeta)}{h}\right) - K\left(\dfrac{\varepsilon_{i,k}}{h}\right)\right)\bX_i \right] + \bGamma_k \left( \bbeta - \bbeta_k^* \right) \right\| \leq C_1 \left( rh^2+\frac{r^2}{h} \right), \label{eq:lem2_exp_delta} \\
	& \left\| \mathbb{E}\left[ \left(K\left(\dfrac{\varepsilon_{i}(\bbeta)}{h}\right) - K\left(\dfrac{\varepsilon_{i,k}}{h}\right)\right)\bX_i \right] + \mathbf{\Sigma}_k \left( \bbeta - \bbeta_k^* \right) \right\| \leq C_1 \left( rh^2+\frac{r^2}{h} \right). \label{eq:lem2_exp_full}
\end{align}
\item[$(ii)$] if $p\log n=o(nh)$,
\begin{align}
	& \left\| \sum_{i=1}^{n} \mathbb{G} \left[ \Delta_i\left( K\left(\dfrac{\varepsilon_{i}(\bbeta)}{h}\right) - K\left(\dfrac{\varepsilon_{i,k}}{h}\right)\right)\bX_i \right] \right\| \le C_2 r\sqrt{\frac{pn\log n}{h}}, \label{eq:lem2_emp_delta}\\
	& \left\| \sum_{i=1}^{n} \mathbb{G} \left[ \left( K\left(\dfrac{\varepsilon_{i}(\bbeta)}{h}\right) - K\left(\dfrac{\varepsilon_{i,k}}{h}\right)\right)\bX_i \right] \right\| \le C_2 r\sqrt{\frac{pn\log n}{h}}, \label{eq:lem2_emp_full}
\end{align}
hold jointly with probability at least $1-2n^{-2p}$.
\end{enumerate}
\end{lemma}

\begin{proof}

(i) Let $\balpha=\bbeta-\bbeta_k^*$. Taylor's expansion gives
\[
K\left(\frac{y-\bX^{\T}\bbeta_k^*-\bX^{\T}\balpha}{h}\right)
-K\left(\frac{y-\bX^{\T}\bbeta_k^*}{h}\right)
=-\dot K\left(\frac{y-\bX^{\T}\bbeta_k^*}{h}\right)
\frac{\bX^{\T}\balpha}{h}+\mathcal R(y,\bX,\balpha),
\]
where, for some constant $C_3>0$,
\[
|\mathcal R(y,\bX,\balpha)|
\leq C_3\frac{(\bX^{\T}\balpha)^2}{h^2}
\mathbb I\left\{|y-\bX^{\T}\bbeta_k^*|
\leq h+|\bX^{\T}\balpha|\right\}.
\]
This bound follows from the compact support and boundedness of $\ddot K$.

By Condition C1 and $r=o(h)$, $|\bX^{\T}\balpha|/h$ is uniformly bounded over $\balpha\in\Theta(r)$. Moreover, for sufficiently large $n$, the interval in the indicator has length at most $C_4h$ and lies in the fixed neighborhood specified in Condition C2. Hence, by uniform boundedness of $g$ on this neighborhood, the integrated remainder satisfies
\begin{align*}
&\sup_{\balpha\in\Theta(r)}
\Bigg\|
\mathbb E\left[
\Delta_i\left\{
K\left(\frac{\varepsilon_{i,k}-\bX_i^{\T}\balpha}{h}\right)
-K\left(\frac{\varepsilon_{i,k}}{h}\right)
\right\}\bX_i
\right] \\
&\qquad+
\int \bx\bx^{\T}\balpha
\left[
\int \dot K(u)
g\left(\bx^{\T}\bbeta_k^*+hu\mid\bx\right)
\,\mathrm du
\right]
\,\mathrm dF_{\bX}(\bx)
\Bigg\|
\leq C_5\frac{r^2}{h}.
\end{align*}
To evaluate the inner integral, Taylor's expansion of the density around $\bx^{\T}\bbeta_k^*$ gives, uniformly for $u$ in the support of $\dot K$,
\[
\left|
g\left(\bx^{\T}\bbeta_k^*+hu\mid\bx\right)
-g\left(\bx^{\T}\bbeta_k^*\mid\bx\right)
-hu\,g^{(1)}\left(\bx^{\T}\bbeta_k^*\mid\bx\right)
\right|
\leq C_6h^2u^2.
\]
This bound follows from Condition C2, $h\to0$, and the compact support of $\dot K$. Since $\dot K$ is a symmetric density,
$\int\dot K(u)\,\mathrm du=1$ and
$\int u\dot K(u)\,\mathrm du=0$. Therefore,
\[
\left|
\int\dot K(u)g\left(\bx^{\T}\bbeta_k^*+hu\mid\bx\right)\,\mathrm du
-g\left(\bx^{\T}\bbeta_k^*\mid\bx\right)
\right|
\leq C_6h^2\int u^2\dot K(u)\,\mathrm du
\leq C_7h^2.
\]
Because $\|\balpha\|\leq r$ and $\|\bX\|$ is bounded,
\[
\sup_{\balpha\in\Theta(r)}
\left\|
\int \bx\bx^{\T}\balpha
\left[
\int \dot K(u)
g\left(\bx^{\T}\bbeta_k^*+hu\mid\bx\right)\mathrm du
-g\left(\bx^{\T}\bbeta_k^*\mid\bx\right)
\right]
\mathrm dF_{\bX}(\bx)
\right\|
\leq C_8rh^2.
\]
Combining the preceding two bounds and choosing $C_1\geq C_5+C_8$ give
\[
\sup_{\balpha\in\Theta(r)}
\left\|\mathbb E\left[\Delta_i\left\{
K\left(\frac{\varepsilon_i(\bbeta)}{h}\right)
-K\left(\frac{\varepsilon_{i,k}}{h}\right)
\right\}\bX_i\right]+\bGamma_k\balpha\right\|
\leq C_1\left(rh^2+\frac{r^2}{h}\right).
\]
This proves \eqref{eq:lem2_exp_delta}. The same calculation without $\Delta_i$, with $f_Y$ replacing $g$, proves \eqref{eq:lem2_exp_full}. The constants $C_3,\ldots,C_8$ depend only on $p$, the uniform bounds in Conditions C1--C3, and the fixed kernel moments. None of these constants depends on $\tau_k$. Enlarging $C_1$ as necessary, this same $C_1$ satisfies both inequalities in Part (i) uniformly across the quantile grid.

(ii)  For $\balpha\in\Theta(r)$, define
\[
\boldsymbol\phi_i(\balpha)=\Delta_i\left\{
K\left(\frac{\varepsilon_{i,k}-\bX_i^{\T}\balpha}{h}\right)
-K\left(\frac{\varepsilon_{i,k}}{h}\right)\right\}\bX_i.
\]
Let $\{\balpha_l\}_{l=1}^{n^p}$ be the grid of $[-1,1]^p$ used above, so that every $\balpha\in\Theta(r)$ has a grid point $r\balpha_l$ satisfying
$\|\balpha-r\balpha_l\|\leq2r\sqrt p/n$. For a fixed grid point and a direction $\bs_j$ in a $1/3$-net of the unit sphere, set
\[
Z_{i,l}(\bs_j)=\bs_j^{\T}\boldsymbol\phi_i(r\balpha_l).
\]
The Lipschitz continuity of $K$ and boundedness of $\bX_i$ give
$|Z_{i,l}(\bs_j)|\leq C_9r/h$. The kernel difference is nonzero only when
$|\varepsilon_{i,k}|\leq h+pM r$. By Condition C2 and $r=o(h)$,
\[
\mathbb P\left(\Delta_i=1,\ |\varepsilon_{i,k}|\leq h+ pM r\right)
\leq C_{10}h.
\]
Consequently, $
\operatorname{Var}\{Z_{i,l}(\bs_j)\}\leq C_{11}r^2/h
$ and $
|\mathbb G\{Z_{i,l}(\bs_j)\}|\leq 2C_9r/h$.

Hence Bernstein's inequality gives
\[
\mathbb P\left\{
\left|\sum_{i=1}^n\mathbb G\{Z_{i,l}(\bs_j)\}\right|>x
\right\}
\leq2\exp\left\{-\frac{x^2/2}{C_{11}nr^2/h+(2C_9r/h)x/3}\right\}.
\]
Since $p\log n=o(nh)$, a sufficiently large constant $C_{12}$ satisfies
\[
\mathbb P\left\{
\left|\sum_{i=1}^n\mathbb G\{Z_{i,l}(\bs_j)\}\right|
>C_{12}r\sqrt{\frac{pn\log n}{h}}\right\}
\leq2n^{-4p}.
\]
A union bound over the at most $7^pn^p$ pairs $(j,l)$, together with the sphere-net inequality (similar to \eqref{eq:lem1_sphere_bound}), yields
\begin{align*}
&
\mathbb{P}\left( \max_{1\le l\le n^p}
\left\| \sum_{i=1}^n \mathbb G\{\boldsymbol\phi_i(r\balpha_l)\}
\right\| > \frac{3C_{12}}{2}\, r\sqrt{\frac{pn\log n}{h}} \right)
\\ &\quad\le 2\cdot 7^p n^p n^{-4p}
= 2\cdot 7^p n^{-3p}
\le n^{-2p}
\end{align*}
for all sufficiently large $n$. Consequently,
\[
\max_{1\le l\le n^p}
\left\| \sum_{i=1}^n \mathbb G\{\boldsymbol\phi_i(r\balpha_l)\} \right\|
\le \frac{3C_{12}}{2}\, r\sqrt{\frac{pn\log n}{h}}
\]
with probability at least $1-n^{-2p}$.

Moreover, the Lipschitz continuity of $K$ and the grid approximation imply
\[
\sup_{\balpha\in\Theta(r)}\min_l
\sum_{i=1}^n\left\|
\mathbb G\{\boldsymbol\phi_i(\balpha)-
\boldsymbol\phi_i(r\balpha_l)\}\right\|
\leq C_{13}\frac{r}{h}
\leq C_{14}r\sqrt{\frac{pn\log n}{h}},
\]
where the last inequality holds for all sufficiently large $n$ as $p\log n=o(nh)$. Combining the grid and approximation bounds proves \eqref{eq:lem2_emp_delta} after choosing $C_2\geq 3C_{12}/2+C_{14}$. Repeating the same argument without $\Delta_i$ and using the uniform bound on $f_Y$ proves \eqref{eq:lem2_emp_full}. Its failure probability is at most $n^{-2p}$. A final union bound gives the claimed joint probability $1-2n^{-2p}$.

Every constant $C_j$ introduced above depends only on $p$, the uniform bounds in Conditions C1--C3, and the fixed kernel moments. None of these constants depends on $\tau_k$. In particular, $C_1$ and $C_2$ can be chosen uniformly over all quantile levels in the grid.
\end{proof}

\begin{lemma}\label{lem:kernel_derivative_diff}
Under the conditions of Lemma \ref{lem:smoothed_loss_diff}, there exist constants $C_1,C_2>0$, neither of which depends on $k$, such that, for every $\tau_k$,  uniformly over  $\bbeta - \bbeta_k^* \in \Theta(r)$
\begin{enumerate}
\item[$(i)$]
\begin{equation*}
\left\|\mathbb{E} \left[ \Delta_i\dfrac{\varepsilon_{i,k}}{h} \left( \dot{K}\left(\dfrac{\varepsilon_{i}(\bbeta)}{h}\right) - \dot{K}\left(\dfrac{\varepsilon_{i,k}}{h}\right) \right) \bX_i \right] - \bGamma_k (\bbeta - \bbeta_k^*) \right\| \leq C_1 \left( rh^2+\frac{r^2}{h} \right).
\end{equation*}
\item[$(ii)$] if $p\log n=o(nh)$,
\begin{equation*}
\left\| \sum_{i=1}^{n} \mathbb{G} \left[ \Delta_i\dfrac{\varepsilon_{i,k}}{h} \left( \dot{K}\left(\dfrac{\varepsilon_{i}(\bbeta)}{h}\right) - \dot{K}\left(\dfrac{\varepsilon_{i,k}}{h}\right) \right) \bX_i \right]\right\| \leq C_2 r\sqrt{\frac{pn\log n}{h}},
\end{equation*}
holds with probability at least $1-2n^{-2p}$.
\end{enumerate}
\end{lemma}

\begin{proof}
The proof follows the same Taylor-expansion and Bernstein-and-covering arguments used in Lemma \ref{lem:smoothed_loss_diff}, with two modifications.

First, Taylor expansion in Part (i) is applied to $\dot K$, and integration by parts gives
\[
\int u\ddot K(u)\,\mathrm du=-1
\qquad\text{and}\qquad
\int u^2\ddot K(u)\,\mathrm du=0.
\]
Together with the bounded third derivative of $K$ and the second-order density expansion in Condition C2, these identities yield the bound in Part (i).

Second, because the summand in Part (ii) involves $\dot K$ and the factor $\varepsilon_{i,k}/h$, its envelope and variance bounds must be verified separately.

Let $\balpha=\bbeta-\bbeta_k^*$ and define
\[
A_i(\balpha)=\frac{\varepsilon_{i,k}}{h}
\left\{
\dot K\left(\frac{\varepsilon_{i,k}-\bX_i^{\T}\balpha}{h}\right)
-\dot K\left(\frac{\varepsilon_{i,k}}{h}\right)
\right\}.
\]
Writing $\varphi(u)=u\dot K(u)$ gives
\[
A_i(\balpha)
=\varphi\left(\frac{\varepsilon_i(\bbeta)}{h}\right)
-\varphi\left(\frac{\varepsilon_{i,k}}{h}\right)
+\frac{\bX_i^{\T}\balpha}{h}
\dot K\left(\frac{\varepsilon_i(\bbeta)}{h}\right).
\]
Since $\varphi$ is Lipschitz, $\dot K$ is bounded, and $\bX_i$ is bounded, there exists $C_3>0$ such that, uniformly over $\balpha\in\Theta(r)$ and over the parameter-grid points used below,
\[
\left\|\Delta_iA_i(\balpha)\bX_i\right\|
\leq C_3\frac{r}{h}.
\]
This is the required envelope bound.

The compact support of $\dot K$ implies that $A_i(\balpha)$ can be nonzero only when
$
|\varepsilon_{i,k}|
\leq h+|\bX_i^{\T}\balpha|
\leq h+C_4r$.
Condition C2 and $r=o(h)$ therefore give
\[
\mathbb P\left(\Delta_i=1,\ |\varepsilon_{i,k}|\leq h+C_4r\right)
\leq C_5h.
\]
Consequently, for every unit vector $\bs$,
\[
\operatorname{Var}\left\{
\bs^{\T}\Delta_iA_i(\balpha)\bX_i
\right\}
\leq
\mathbb E\left[
\left\{\bs^{\T}\Delta_iA_i(\balpha)\bX_i\right\}^2
\right]
\leq C_6\frac{r^2}{h^2}\,C_5h
\leq C_7\frac{r^2}{h}.
\]
Thus the required variance bound holds. Applying the Bernstein, parameter-covering, sphere-covering, and grid-approximation steps from Lemma \ref{lem:smoothed_loss_diff}(ii) proves Part (ii). The constants can be chosen uniformly in $\tau_k$ because Conditions C1--C3 are uniform over the quantile grid.

\end{proof}

\begin{lemma}\label{lem:scaled_derivative_diff}
Under the conditions of Lemma \ref{lem:smoothed_loss_diff}, there exist constants $C_1,C_2>0$, neither of which depends on $k$, such that, for every $\tau_k$,  uniformly over $\bbeta - \bbeta_k^* \in \Theta(r)$

\begin{enumerate}
\item[$(i)$]
\[
\left\|\mathbb E\left[
\Delta_i\left\{
\frac{\varepsilon_i(\bbeta)}{h}
\dot K\left(\frac{\varepsilon_i(\bbeta)}{h}\right)
-\frac{\varepsilon_{i,k}}{h}
\dot K\left(\frac{\varepsilon_{i,k}}{h}\right)
\right\}\bX_i
\right]\right\|
\leq C_1r(h+r).
\]
\item[$(ii)$] if $p\log n=o(nh)$, then
\[
\left\|\sum_{i=1}^n\mathbb G\left[
\Delta_i\left\{
\frac{\varepsilon_i(\bbeta)}{h}
\dot K\left(\frac{\varepsilon_i(\bbeta)}{h}\right)
-\frac{\varepsilon_{i,k}}{h}
\dot K\left(\frac{\varepsilon_{i,k}}{h}\right)
\right\}\bX_i
\right]\right\|
\leq C_2r\sqrt{\frac{pn\log n}{h}},
\]
with probability at least $1-2n^{-2p}$.
\end{enumerate}
\end{lemma}

\begin{proof}
The proof follows arguments similar to those used for Lemmas \ref{lem:smoothed_loss_diff} and \ref{lem:kernel_derivative_diff}. We thus omit details here.
\end{proof}

\begin{lemma}\label{lem:population_gradient_bias}
Assume the lower-quantile condition~\textup{(2)} from the main text, together with Conditions~\textup{C1}--\textup{C3}. Suppose there exists a constant $C_{\beta}>0$ such that $\|\bbeta^*_{k} - \bbeta^*_{k-1}\| \le C_{\beta} |\tau_{k} - \tau_{k-1}|$ for all $k = 1, \dots, m$.
With the convention $\omega_0=0$, so that the $l=0$ summand is zero, there exist constants $C_1,C_2>0$, neither of which depends on $k$, such that the following holds for every $0 \le k \le m$:
\begin{enumerate}
\item[$(i)$]
\begin{align*}
	&\quad \left\| \frac{1}{n} \mathbb{E} \left(U_h(\bbeta_k^*; D) + \sum_{l=0}^{k} W_{h,l}(\bbeta_{l-1}^*; D) - V_h (\bbeta_k^*; D)\bbeta_k^*\right) \right\| \leq C_1 \left( h^2 + \sum_{l=0}^{k} \omega_l |\tau_{l} - \tau_{l-1}| \right),
\end{align*}
\item[$(ii)$]
\begin{align*}
	&\quad \left\| \frac{1}{n}\mathbb{E} \left(U_h(\bbeta_k^*; D) + \sum_{i\in D}\int_{\tau_{L}}^{\tau_k} \bX_iK\left(\frac{\varepsilon_i(\bbeta^{*}(u))}{h}\right)\mathrm{d}H(u) - V_h (\bbeta_k^*; D)\bbeta_k^*\right) \right\| \leq C_2h^2.
\end{align*}
\end{enumerate}
\end{lemma}

\begin{proof}
We first establish the smoothing bounds used in both parts. Conditionally on
$\bX_i=\bx$,
\begin{align}
&\quad \left|
\mathbb E\left[
\Delta_i\frac{\varepsilon_{i,k}}{h}
\dot K\left(\frac{\varepsilon_{i,k}}{h}\right)
\middle|\bX_i=\bx
\right]
\right| =
\left|
\int
\frac{y-\bx^{\T}\bbeta_k^*}{h}
\dot K\left(\frac{y-\bx^{\T}\bbeta_k^*}{h}\right)
g(y\mid\bx)\,\mathrm dy
\right| \nonumber\\
&=
\left|
h\int u\dot K(u)
g\left(\bx^{\T}\bbeta_k^*+hu\mid\bx\right)\,\mathrm du
\right| \nonumber\\
&=
\left|h\int u\dot K(u)
\left\{g\left(\bx^{\T}\bbeta_k^*+hu\mid\bx\right)
-g\left(\bx^{\T}\bbeta_k^*\mid\bx\right)\right\}\,\mathrm du\right|
\leq C_3h^2, \label{eq:lem5_term1}
\end{align}
where
$u=(y-\bx^{\T}\bbeta_k^*)/h$,  the third equality
uses $\int u\dot K(u)\,\mathrm du=0$,  and the final inequality follows from the uniform Lipschitz
continuity of $g$ and the compact support of $\dot K$.
Integration by parts gives
\[
\mathbb E\left[
\Delta_i\left\{
K\left(\frac{\varepsilon_{i,k}}{h}\right)-1
\right\}
\middle|\bX_i=\bx
\right]
=-\int G\left(\bx^{\T}\bbeta_k^*+hu\mid\bx\right)\dot K(u)\,\mathrm du.
\]
Because $g$ is uniformly Lipschitz and $\int u\dot K(u)\,\mathrm du=0$,
\begin{align}
&\left|
\mathbb E\left[
\Delta_i\left\{
K\left(\frac{\varepsilon_{i,k}}{h}\right)-1
\right\}
\middle|\bX_i=\bx
\right]
+G\left(\bx^{\T}\bbeta_k^*\mid\bx\right)
\right| \nonumber\\
&\quad\leq
\int\left|
G\left(\bx^{\T}\bbeta_k^*+hu\mid\bx\right)
-G\left(\bx^{\T}\bbeta_k^*\mid\bx\right)
-hu\,g\left(\bx^{\T}\bbeta_k^*\mid\bx\right)
\right|\dot K(u)\,\mathrm du
\leq C_4h^2. \label{eq:lem5_term2}
\end{align}
The conditional martingale identity and the lower-quantile condition give
\begin{align}
\mathbb E\left[
\int_{\tau_0}^{\tau_k}
\mathbb I\left\{Y_i\geq \bX_i^{\T}\bbeta^*(u)\right\}\,\mathrm dH(u)
\middle|\bX_i
\right] =G\left(\bX_i^{\T}\bbeta_k^*\mid\bX_i\right)-\tau_0. \label{eq:lem5_martingale}
\end{align}
Combining \eqref{eq:lem5_term1}--\eqref{eq:lem5_martingale} and using the boundedness of $\bX_i$ yield
\begin{align}
&\Bigg\|
\mathbb E\Bigg[
\bX_i\Bigg\{
\Delta_iK\left(\frac{\varepsilon_{i,k}}{h}\right)
+\Delta_i\frac{\varepsilon_{i,k}}{h}
\dot K\left(\frac{\varepsilon_{i,k}}{h}\right)
-(\Delta_i-\tau_0) \nonumber\\
&\hspace{1.5in}
+\int_{\tau_0}^{\tau_k}
\mathbb I\left\{Y_i\geq \bX_i^{\T}\bbeta^*(u)\right\}\,\mathrm dH(u)
\Bigg\}
\Bigg]
\Bigg\|
\leq C_5h^2. \label{eq:lem5_main_bound}
\end{align}

We next control the smoothing of the cumulative term. For any $u\in[\tau_L,\tau_U]$, integration by parts gives
\[
\mathbb E\left[
K\left(\frac{Y_i-\bx^{\T}\bbeta^*(u)}{h}\right)
\middle|\bX_i=\bx
\right]
=1-\int F_Y\left(\bx^{\T}\bbeta^*(u)+hv\mid\bx\right)\dot K(v)\,\mathrm dv.
\]
Using the Lipschitz continuity of $f_Y$ and the symmetry of $\dot K$, we obtain
\begin{align}
&\left|
\mathbb E\left[
K\left(\frac{Y_i-\bx^{\T}\bbeta^*(u)}{h}\right)
\middle|\bX_i=\bx
\right]
-\mathbb P\left\{Y_i\geq \bx^{\T}\bbeta^*(u)\mid\bX_i=\bx\right\}
\right| \nonumber\\
&\quad\leq
\int\left|
F_Y\left(\bx^{\T}\bbeta^*(u)+hv\mid\bx\right)
-F_Y\left(\bx^{\T}\bbeta^*(u)\mid\bx\right)
\right.\nonumber\\ &\qquad\left.{}-hv f_Y\left(\bx^{\T}\bbeta^*(u)\mid\bx\right)
\right|\dot K(v)\,\mathrm dv
\leq C_6h^2. \label{eq:lem5_cum_w}
\end{align}
The constant $C_6$ is uniform in $u$ and $\bx$. Since
$H(\tau_U)-H(\tau_L)<\infty$, \eqref{eq:lem5_cum_w} implies
\begin{align}
&\left\|
\mathbb E\left[
\bX_i\int_{\tau_0}^{\tau_k}
\left\{
K\left(\frac{Y_i-\bX_i^{\T}\bbeta^*(u)}{h}\right)
-\mathbb I\left\{Y_i\geq \bX_i^{\T}\bbeta^*(u)\right\}
\right\}\,\mathrm dH(u)
\right]
\right\|
\leq C_7h^2. \label{eq:lem5_integrated_smoothing}
\end{align}

By the definitions of $U_h$ and $V_h$,  \eqref{eq:lem5_main_bound} and
\eqref{eq:lem5_integrated_smoothing} together yield
\begin{align*}
\left\|
\frac{1}{n}\mathbb E\left[
U_h(\bbeta_k^*;D)
+\sum_{i\in D}\int_{\tau_L}^{\tau_k}
\bX_iK\left(\frac{\varepsilon_i(\bbeta^*(u))}{h}\right)\,\mathrm dH(u)
-V_h(\bbeta_k^*;D)\bbeta_k^*
\right]
\right\|
\leq (C_5+C_7)h^2.
\end{align*}
This proves Part (ii) after choosing $C_2\geq C_5+C_7$.

For Part (i),  using
\eqref{eq:lem5_cum_w}, $\|\bX_i\|\leq\sqrt pM$, and
$
\sum_{l=1}^k\omega_l
=H(\tau_k)-H(\tau_0)
\leq H(\tau_U)-H(\tau_L)$,
we have
\begin{align*}
&\quad \left\|
\mathbb E\left[
\bX_i\left\{
\sum_{l=1}^k\omega_l
K\left(\frac{Y_i-\bX_i^{\T}\bbeta_{l-1}^*}{h}\right)
-\int_{\tau_0}^{\tau_k}
K\left(\frac{Y_i-\bX_i^{\T}\bbeta^*(u)}{h}\right)\,\mathrm dH(u)
\right\}
\right]
\right\|\\
&\leq
\sum_{l=1}^k\omega_l
\left\|
\mathbb E\left[
\bX_i\left\{
K\left(\frac{Y_i-\bX_i^{\T}\bbeta_{l-1}^*}{h}\right)
-\mathbb I\left(Y_i\geq\bX_i^{\T}\bbeta_{l-1}^*\right)
\right\}
\right]
\right\|\\
&\qquad+
\left\|
\mathbb E\left[
\bX_i\left\{
\sum_{l=1}^k\omega_l
\mathbb I\left(Y_i\geq\bX_i^{\T}\bbeta_{l-1}^*\right)
-\int_{\tau_0}^{\tau_k}
\mathbb I\left(Y_i\geq\bX_i^{\T}\bbeta^*(u)\right)\,\mathrm dH(u)
\right\}
\right]
\right\|\\
&\qquad+
\int_{\tau_0}^{\tau_k}
\left\|
\mathbb E\left[
\bX_i\left\{
K\left(\frac{Y_i-\bX_i^{\T}\bbeta^*(u)}{h}\right)
-\mathbb I\left(Y_i\geq\bX_i^{\T}\bbeta^*(u)\right)
\right\}
\right]
\right\|\,\mathrm dH(u)\\
&\leq
2C_6\sqrt pM\{H(\tau_U)-H(\tau_L)\}h^2\\
&\qquad+
\left\|
\mathbb E\left[
\bX_i\left\{
\sum_{l=1}^k\omega_l
\mathbb I\left(Y_i\geq\bX_i^{\T}\bbeta_{l-1}^*\right)
-\int_{\tau_0}^{\tau_k}
\mathbb I\left(Y_i\geq\bX_i^{\T}\bbeta^*(u)\right)\,\mathrm dH(u)
\right\}
\right]
\right\|.
\end{align*}
For the remaining Riemann--Stieltjes term, the monotonicity of the conditional
quantile function implies that $
\left|\bx^{\T}\bbeta^*(u)-\bx^{\T}\bbeta_{l-1}^*\right|
\leq
\left|\bx^{\T}\bbeta_l^*-\bx^{\T}\bbeta_{l-1}^*\right|$, for any
 $u\in[\tau_{l-1},\tau_l]$. The boundedness of $\bX_i$ and $f_Y$, together with the Lipschitz bound on the grid coefficients, yields
 \begin{align*}
\left\|
\mathbb E\left[
\bX_i\left\{
\mathbb I\left(Y_i\geq \bX_i^{\T}\bbeta^*(u)\right)
-\mathbb I\left(Y_i\geq \bX_i^{\T}\bbeta_{l-1}^*\right)
\right\}
\right]
\right\|
\leq
C_9\left\|\bbeta_l^*-\bbeta_{l-1}^*\right\|
\leq C_9C_{\beta}|\tau_l-\tau_{l-1}|.
\end{align*}
Integrating this inequality over each interval and summing over $l$ yields
\begin{align*}
&
\left\|
\mathbb E\left[
\bX_i\left\{
\int_{\tau_0}^{\tau_k}
\mathbb I\left(Y_i\geq \bX_i^{\T}\bbeta^*(u)\right)\,\mathrm dH(u)
-\sum_{l=1}^k\omega_l
\mathbb I\left(Y_i\geq \bX_i^{\T}\bbeta_{l-1}^*\right)
\right\}
\right]
\right\|\\ &\quad\leq C_{10}\sum_{l=1}^k
\omega_l|\tau_l-\tau_{l-1}|.
\end{align*}
Consequently,
\begin{align*}
&\quad \left\|
\mathbb E\left[
\bX_i\left\{
\sum_{l=1}^k\omega_l
K\left(\frac{Y_i-\bX_i^{\T}\bbeta_{l-1}^*}{h}\right)
-\int_{\tau_0}^{\tau_k}
K\left(\frac{Y_i-\bX_i^{\T}\bbeta^*(u)}{h}\right)\,\mathrm dH(u)
\right\}
\right]
\right\|\\
&\leq
C_{11}\left\{h^2+\sum_{l=1}^k
\omega_l|\tau_l-\tau_{l-1}|\right\}.
\end{align*}
Combining this bound with Part (ii) and $\omega_0=0$ shows Part (i) after enlarging $C_1$ if necessary.

All constants introduced above depend only on $C_{\beta}$, $p$, the uniform bounds in Conditions C1--C3 rather than $k$.
\end{proof}

\begin{lemma}\label{lem:hessian_concentration}
Under Conditions \textup{C1}--\textup{C3}, suppose that
$r=o(h)$ and $p\log n=o(nh)$. Then there exists a constant $C_1>0$ that does
not depend on $k$ such that, for every $\tau_k$,
\begin{align*}
\sup_{\bbeta-\bbeta_k^*\in \Theta(r)}
\left\|
\sum_{i=1}^{n}
\Delta_i\bX_i\bX_i^{\T}\frac{1}{h}
\dot K\left(\frac{\varepsilon_i(\bbeta)}{h}\right)
-n\bGamma_k
\right\|
\leq
C_1\left\{
\sqrt{\frac{pn\log n}{h}}
+n(r+h^2)
+\frac{\sqrt p\,r}{h^2}
\right\},
\end{align*}
with probability at least $1-2n^{-2p}$ for all sufficiently large
$n$.
\end{lemma}

\begin{proof}
By the sphere covering argument \eqref{eq:lem1_sphere_bound}:
\begin{equation}
\begin{aligned}
&
\left\| \sum_{i =1}^{n} \Delta_{i} \bX_{i} \bX_{i} ^{\T}\frac{1}{h} \dot{K} \Big( \frac{\varepsilon_{i}\left(\bbeta\right)}{h} \Big) - n \bGamma_k \right\|\\ &\quad\le 3 \sup_{1 \le j \le d_p} \left| \bs_j^{\top} \left(\sum_{i =1}^{n} \Delta_{i} \bX_{i} \bX_{i} ^{\T}\frac{1}{h} \dot{K} \Big( \frac{\varepsilon_{i}\left(\bbeta\right)}{h} \Big) - n \bGamma_k \right) \bs_j \right|. \label{eq:lem6_sphere_proj}
\end{aligned}
\end{equation}
By the Lipschitz continuity of $\dot{K}(\cdot)$, replacing $\balpha$ with the nearest net point $r\balpha_l$ incurs an error bounded by $C_2 \sqrt{p} rh^{-2}$. For fixed $\bs_j$ and $\balpha_l$, decomposing into centered empirical process and bias components:
\[
\mathrm{Var}\left( \Delta_{i} \left(\bs_j^{\top}\bX_{i}\right)^{2}\frac{1}{h} \dot{K} \Big( \frac{Y_i-\bX_i^{\T}\bbeta_k^*-r\bX_i^{\T}\balpha_{l}}{h} \Big) \right) \le \frac{C_3}{h}.
\]
Applying Bernstein's inequality with $x = C_4\sqrt{pn\log n h^{-1}}$, for a sufficiently large constant $C$, gives a tail bound $\le 2n^{-4p}$. The bias is less than $ C_5n(r + h^2)$ by Taylor expansion. Combining this bound with the displayed discretization remainder and taking a union bound over $7^p \cdot n^p$ points completes the proof.
\end{proof}

\begin{lemma}\label{lem:linearized_score_concentration}
Under Conditions \textup{C1}--\textup{C3}, suppose that
$r=o(h)$ and $p\log n=o(nh)$. Then there exists a constant $C_1>0$ that does
not depend on $k$ such that, for every $\tau_k$,
\begin{align*}
&\sup_{\bbeta-\bbeta_k^*\in\Theta(r)}
\Bigg\|
\sum_{i=1}^n\Delta_i\bX_i\left[
K\left(\frac{\varepsilon_i(\bbeta)}{h}\right)
-K\left(\frac{\varepsilon_{i,k}}{h}\right)
+\frac{\varepsilon_{i,k}}{h}\left\{
\dot K\left(\frac{\varepsilon_i(\bbeta)}{h}\right)
-\dot K\left(\frac{\varepsilon_{i,k}}{h}\right)
\right\}
\right]\\
&\hspace{0.4in}
+\sum_{i=1}^n\mb{G}\left[
\bX_i\left\{
\Delta_iK\left(\frac{\varepsilon_{i,k}}{h}\right)
+\Delta_i\frac{\varepsilon_{i,k}}{h}
\dot K\left(\frac{\varepsilon_{i,k}}{h}\right)
-(\Delta_i-\tau_0)
\right\}
\right]
\Bigg\|\\
&\quad\leq
C_1\left\{
nr\left(h^2+\frac{r}{h}\right)
+r\sqrt{\frac{pn\log n}{h}}
+\sqrt{pn\log n}
\right\}.
\end{align*}
with probability at least $1 - 6n^{-2p}$ for all sufficiently large
$n$.
\end{lemma}

\begin{proof}
Algebraic expansion decomposes the expression into $\mathbf{B}_{1}(\bbeta) + \mathbf{B}_{2}$, where:
\begin{align*}
\mathbf{B}_{1}(\bbeta) &= \sum_{i=1}^{n}\left\lbrace \bX_i \Delta_i \left\{ K \Big( \frac{\varepsilon_i(\bbeta)}{h}\Big) - K \Big( \frac{\varepsilon_{i,k}}{h}\Big) +\frac{\varepsilon_{i,k}}{h} \left[\dot{K} \Big( \frac{\varepsilon_i(\bbeta)}{h} \Big) - \dot{K} \Big( \frac{\varepsilon_{i,k}}{h} \Big)\right]\right\}\right\rbrace, \\
\mathbf{B}_{2} &= \sum_{i=1}^{n} \mathbb{G}\left[ \bX_i \left\{ \Delta_i K \Big( \frac{\varepsilon_{i,k}}{h}\Big) + \Delta_i \frac{\varepsilon_{i,k}}{h} \dot{K} \Big( \frac{\varepsilon_{i,k}}{h} \Big)-(\Delta_i-\tau_0) \right\} \right] .
\end{align*}
By Part (i) of Lemmas~\ref{lem:smoothed_loss_diff} and \ref{lem:kernel_derivative_diff}, the two linear terms in $\mathbb{E}\mathbf{B}_{1}(\bbeta)$ are $-n\bGamma_k\balpha$ and $n\bGamma_k\balpha$, respectively, and hence cancel. Therefore,
\[
\sup_{\balpha\in\Theta(r)}
\|\mathbb{E}\mathbf{B}_{1}(\bbeta_k^*+\balpha)\|
\le C_3n\left(rh^2+\frac{r^2}{h}\right).
\]
Part~(ii) of those lemmas and a union bound imply
\[
\sup_{\balpha\in\Theta(r)}
\|\mathbf{B}_{1}(\bbeta_k^*+\balpha)
-\mathbb{E}\mathbf{B}_{1}(\bbeta_k^*+\balpha)\|
\le C_4r\sqrt{\frac{pn\log n}{h}}
\]
with probability at least $1-4n^{-2p}$.

For every unit vector $\bs$, the scalar summand of
$\bs^{\T}\mathbf B_2$ has uniformly bounded envelope and variance, because
$K$, $u\dot K(u)$, $\bX_i$ and $\Delta_i-\tau_0$ are bounded. Bernstein's inequality and a union bound over at most $7^p$ sphere-net points used in Lemma \ref{lem:concentration_components}(i) therefore give $\|\mathbf B_2\|\leq C_5\sqrt{pn\log n}$, with probability at least $1-2n^{-2p}$ for sufficiently large $n$.
Combining the two probability bounds and applying the triangle inequality proves the stated result with probability at least $1-6n^{-2p}$. The constants can be chosen uniformly in $k$.
\end{proof}

\section{Proofs of the main results}\label{app:main-proofs}

\subsection*{Proof of Proposition 1}\label{proof:prop1}
To establish the uniform consistency of $\hat{\bbeta}(\tau)$ over $\tau \in [\tau_L, \tau_U]$, we analyze the grid points $\tau_k$ ($k=0, \dots, m$) for the batch with bandwidth $h$. The estimation error decomposes as:
\begin{align}
\hat{\bbeta}_k - \bbeta_k^*
&= \left(V_{h}(\bar{\bbeta}_k; D)\right)^{-1} \times \Bigg[ \Big( U_{h}(\bar{\bbeta}_k; D) - V_{h}(\bar{\bbeta}_k; D)\bbeta^*_k\Big.\nonumber\\ &\qquad\Big.{}-\mathbb{E} U_{h}(\bbeta^*_k; D) + \mathbb{E} V_{h}(\bbeta^*_k; D)\bbeta^*_k \Big) \nonumber \\
&\quad + \sum_{j=0}^{k}\Big(W_{h,j}(\hat{\bbeta}_{j-1}; D) - \mathbb{E} W_{h,j}(\bbeta_{j-1}^*; D) \Big) \nonumber\\
&\quad + \Big(\mathbb{E} U_{h}(\bbeta^*_k; D)+ \sum_{j=0}^{k}\mathbb{E} W_{h,j}(\bbeta_{j-1}^*; D) - \mathbb{E} V_{h}(\bbeta^*_k; D) \bbeta^*_{k} \Big) \Bigg]. \label{prop1:decom}
\end{align}

By Lemma \ref{lem:hessian_concentration}, uniformly over the pilot
neighborhood,
\[
\left\|n^{-1}V_h(\bar{\bbeta}_k;D)-\bGamma_k\right\|
\leq C_2\left\{
\sqrt{\frac{p\log n}{nh}}+r_{\init}+h^2
+\frac{\sqrt p\,r_{\init}}{nh^2}
\right\}=o(1)
\]
with probability at least $1-2n^{-2p}$ for each fixed $\tau_k$.
Condition C2 and the positive definiteness in Condition C1 imply
$\lambda_{\min}(\bGamma_k)\geq\lambda\underline g$ uniformly in $k$.
Hence for all sufficiently large $n$,
$
\left\|\{n^{-1}V_h(\bar{\bbeta}_k;D)\}^{-1}\right\|
\leq 2(\lambda\underline g)^{-1}.
$
Lemma \ref{lem:linearized_score_concentration} and Lemma
\ref{lem:population_gradient_bias}(i) imply that, for constants
$C_3,C_4>0$ that do not depend on $k$, the first and third terms in the
decomposition satisfy, respectively,
\begin{align*}
&\quad \left\|
U_h(\bar{\bbeta}_k;D)-V_h(\bar{\bbeta}_k;D)\bbeta_k^*
-\mathbb EU_h(\bbeta_k^*;D)
+\mathbb EV_h(\bbeta_k^*;D)\bbeta_k^*
\right\|\\
&\leq
C_3\left\{
nr_{\init}\left(h^2+\frac{r_{\init}}{h}\right)
+\sqrt{pn\log n}
\right\},\\
&\quad \left\|
\mathbb EU_h(\bbeta_k^*;D)
+\sum_{j=0}^k\mathbb EW_{h,j}(\bbeta_{j-1}^*;D)
-\mathbb EV_h(\bbeta_k^*;D)\bbeta_k^*
\right\|\\
&\leq
C_4n\left\{
h^2+\max_{1\leq j\leq m}|\tau_j-\tau_{j-1}|
\right\}.
\end{align*}
In the first inequality, the term
$r_{\init}\sqrt{pn\log n/h}$ from Lemma
\ref{lem:linearized_score_concentration} is absorbed into
$\sqrt{pn\log n}$ because $r_{\init}=o(h)$. The first inequality holds with
probability at least $1-6n^{-2p}$. Consequently, the inverse-Hessian and first-term
bounds hold jointly with probability at least $1-8n^{-2p}$ for each fixed
$\tau_k$.

Let $r_k=\|\hat{\bbeta}_k-\bbeta_k^*\|$. For sufficiently large constants
$C_5,C_6>0$ that do not depend on $k$, set
\[
a_n=C_5\left\{
\frac{r_{\init}^2}{h}+h^2
+\max_{1\leq j\leq m}|\tau_j-\tau_{j-1}|
+\sqrt{\frac{p\log n}{n}}
\right\}\]
and $
\rho_n=2a_n\exp\left\{C_6\bigl(H(\tau_U)-H(\tau_L)\bigr)\right\}
$.
Because $r_{\init}=o(h)$, $h\to0$,
$\sqrt{p\log n/n}=o(h)$, and
$\max_{1\leq j\leq m}|\tau_j-\tau_{j-1}|=o(n^{-1/2}h)$, we have
$a_n=o(h)$ and hence $\rho_n=o(h)$.

Let $\mathcal E_n$ be the event on which the conclusions of Lemmas
\ref{lem:hessian_concentration}, \ref{lem:linearized_score_concentration},
\ref{lem:smoothed_loss_diff}, and
\ref{lem:concentration_components}(i) hold simultaneously over the quantile
grid, with Lemma \ref{lem:smoothed_loss_diff} applied on the
neighbourhood $\Theta(\rho_n)$. A union bound gives
\[
\mathbb P(\mathcal E_n^c)
\leq (m+1)\left\{10n^{-2p}+n^{-3p}\right\}.
\]
The minimum-spacing condition implies
$m\leq n(\tau_U-\tau_L)<n$. It follows that
$
\mathbb P(\mathcal E_n)\geq 1-10n^{-p}
$
for all sufficiently large $n$.

We now work on $\mathcal E_n$. Suppose inductively that
$r_{j-1}\leq\rho_n$. Since
$\hat{\bbeta}_{j-1}-\bbeta_{j-1}^*\in\Theta(\rho_n)$, Lemma
\ref{lem:smoothed_loss_diff} yields
\begin{align*}
&\quad \left\|W_{h,j}(\hat{\bbeta}_{j-1};D)
-W_{h,j}(\bbeta_{j-1}^*;D)\right\|\\
&\leq n\omega_j C_7r_{j-1}
+n\omega_j C_7\left\{\rho_nh^2+\frac{\rho_n^2}{h}\right\}
+\omega_jC_7\rho_n\sqrt{\frac{pn\log n}{h}}.
\end{align*}
Moreover, Lemma \ref{lem:concentration_components}(i) gives
\begin{align*}
&
\left\|\sum_{j=1}^k
\left\{W_{h,j}(\bbeta_{j-1}^*;D)
-\mathbb EW_{h,j}(\bbeta_{j-1}^*;D)\right\}\right\|
\\ &\quad\leq
\sum_{j=1}^k\omega_j
\left\|\sum_{i=1}^n\mathbb G\left[
K\left(\frac{\varepsilon_{i,j-1}}{h}\right)\bX_i
\right]\right\|
\leq C_8\sqrt{pn\log n}.
\end{align*}
In addition,
\[
\rho_nh^2+\frac{\rho_n^2}{h}
+\rho_n\sqrt{\frac{p\log n}{nh}}
=o(a_n).
\]
Thus these remainder terms can be absorbed into $a_n$. Combining the
preceding bounds with \eqref{prop1:decom} and the inverse bound gives
\[
r_0\leq a_n,
\qquad
r_k\leq a_n+C_6\sum_{j=1}^k\omega_jr_{j-1}.
\]
Therefore,
\[
r_k
\leq a_n\prod_{j=1}^k(1+C_6\omega_j)
\leq a_n\exp\left(C_6\sum_{j=1}^k\omega_j\right)
=\left(\frac{1-\tau_0}{1-\tau_k}\right)^{C_6}a_n
\leq \frac{\rho_n}{2}.
\]
Since $r_0\leq a_n<\rho_n$, this bound closes the induction and shows that
$r_k\leq\rho_n=o(h)$ uniformly over $k$ on $\mathcal E_n$.

Finally, since
$\hat{\bbeta}(\tau)=\hat{\bbeta}_k$ for
$\tau\in[\tau_k,\tau_{k+1})$,
\begin{align*}
&\quad \sup_{\tau\in[\tau_L,\tau_U]}
\|\hat{\bbeta}(\tau)-\bbeta^*(\tau)\|
\leq \max_{0\leq k\leq m}
\|\hat{\bbeta}_k-\bbeta_k^*\|
+C_{\beta}\max_{1\leq k\leq m}|\tau_k-\tau_{k-1}|\\
&\leq C_{9}\left\{
\frac{r_{\init}^2}{h}+h^2
+\max_{1\leq k\leq m}|\tau_k-\tau_{k-1}|
+\sqrt{\frac{p\log n}{n}}
\right\}.
\end{align*}
Since
$\max_{1\leq k\leq m}|\tau_k-\tau_{k-1}|=o(n^{-1/2}h)$,
the maximum grid spacing is absorbed by
$\sqrt{p\log n/n}$. Consequently,
\[
\sup_{\tau \in [\tau_L, \tau_U]}\|\hat{\bbeta}(\tau) - \bbeta^*(\tau) \|
\le C_1 \left( \frac{r_{\init}^2}{h} + h^2
+ \sqrt{\frac{p \log n}{n}}\right),
\]
with probability at least $1-10n^{-p}$.
\hfill $\square$

\subsection*{Proof of Proposition 2}\label{proof:prop2}
For a grid point $\tau_k$, we obtain  the
exact decomposition from  \textup{(9)}
\begin{align}
&\frac{1}{n}V_h(\bar{\bbeta}_k;D)
(\hat{\bbeta}_k-\bbeta_k^*)\nonumber\\
&=\frac{1}{n}\Bigg[
U_h(\bbeta_k^*;D)
+\sum_{i=1}^n\int_{\tau_L}^{\tau_k}
\bX_iK\left\{\frac{\varepsilon_i(\bbeta^*(u))}{h}\right\}
\,\mathrm dH(u)
-V_h(\bbeta_k^*;D)\bbeta_k^*
\Bigg]\nonumber\\
&\quad+\frac{1}{n}\left[
U_h(\bar{\bbeta}_k;D)-V_h(\bar{\bbeta}_k;D)\bbeta_k^*
-U_h(\bbeta_k^*;D)+V_h(\bbeta_k^*;D)\bbeta_k^*
\right]\nonumber\\
&\quad+\frac{1}{n}\Bigg[
\sum_{j=1}^kW_{h,j}(\bbeta_{j-1}^*;D)
-\sum_{i=1}^n\int_{\tau_L}^{\tau_k}
\bX_iK\left\{\frac{\varepsilon_i(\bbeta^*(u))}{h}\right\}
\,\mathrm dH(u)
\Bigg]\nonumber\\
&\quad+\frac{1}{n}\sum_{j=1}^k
\left\{
W_{h,j}(\hat{\bbeta}_{j-1};D)
-W_{h,j}(\bbeta_{j-1}^*;D)
\right\}.
\label{eq:prop2_exact}
\end{align}

We work on the intersection of the high-probability events in Proposition
1 and Lemmas \ref{lem:smoothed_loss_diff},
\ref{lem:kernel_derivative_diff}, and \ref{lem:hessian_concentration}. The
minimum grid spacing gives $m<n$, so a
union bound over the grid shows that this intersection has probability at
least $1-20n^{-p}$ for all sufficiently large $n$. Proposition 1 implies
\begin{equation}
\max_{0\leq k\leq m}
\|\hat{\bbeta}_k-\bbeta_k^*\|
=O\left(\sqrt{\frac{p\log n}{n}}\right)
=o(h).
\label{eq:prop2_uniform_rate}
\end{equation}

By Lemma \ref{lem:hessian_concentration}, uniformly over $k$,
\begin{align*}
\left\|\frac{1}{n}V_h(\bar{\bbeta}_k;D)-\bGamma_k\right\|
&\leq C_2\left\{
\sqrt{\frac{p\log n}{nh}}+r_{\init}+h^2
+\frac{\sqrt p\,r_{\init}}{nh^2}
\right\}
=o(1).
\end{align*}
Combining the above inequality with \eqref{eq:prop2_uniform_rate} gives
\begin{equation}
\max_{0\leq k\leq m}
\left\|\left\{\frac{1}{n}V_h(\bar{\bbeta}_k;D)-\bGamma_k\right\}
(\hat{\bbeta}_k-\bbeta_k^*)\right\|
=o\left(\sqrt{\frac{p\log n}{n}}\right).
\label{eq:prop2_hessian_rem}
\end{equation}

Parts (i)--(ii) of Lemmas \ref{lem:smoothed_loss_diff} and
\ref{lem:kernel_derivative_diff}, applied with radius $r_{\init}$, yield
uniformly over $k$,
\begin{align}
&\quad \frac{1}{n}\Big\|
U_h(\bar{\bbeta}_k;D)-V_h(\bar{\bbeta}_k;D)\bbeta_k^*
-U_h(\bbeta_k^*;D)+V_h(\bbeta_k^*;D)\bbeta_k^*
\Big\| \nonumber \\
& \leq C_3\left\{
r_{\init}h^2+\frac{r_{\init}^2}{h}
+r_{\init}\sqrt{\frac{p\log n}{nh}}
\right\}
=o\left(\sqrt{\frac{p\log n}{n}}\right).
\label{eq:prop2_pilot_rem}
\end{align}

Next, apply Lemma \ref{lem:smoothed_loss_diff} to each cross-quantile term
with radius equal to a sufficiently large constant multiple of
$\sqrt{p\log n/n}$. Since $\sum_{j=1}^k\omega_j\leq
H(\tau_U)-H(\tau_L)$, uniformly over $k$,
\begin{align}
&\quad \Bigg\|
\frac{1}{n}\sum_{j=1}^k
\left\{
W_{h,j}(\hat{\bbeta}_{j-1};D)
-W_{h,j}(\bbeta_{j-1}^*;D)
\right\}
+\sum_{j=1}^k\omega_j\mathbf\Sigma_{j-1}
(\hat{\bbeta}_{j-1}-\bbeta_{j-1}^*)
\Bigg\| \nonumber \\
&\leq C_4\left\{
\sqrt{\frac{p\log n}{n}}h^2
+\frac{p\log n}{nh}
+\sqrt{\frac{p\log n}{n}}
\sqrt{\frac{p\log n}{nh}}
\right\}
=o\left(\sqrt{\frac{p\log n}{n}}\right).
\label{eq:prop2_cross_rem}
\end{align}

The Lipschitz continuity of $K$ and $\bbeta^*(\cdot)$, together with the
boundedness of $\bX_i$, gives the cumulative-kernel discretization bound
\begin{align}
&\quad \max_{0\leq k\leq m}\frac{1}{n}\Bigg\|
\sum_{j=1}^kW_{h,j}(\bbeta_{j-1}^*;D)
-\sum_{i=1}^n\int_{\tau_L}^{\tau_k}
\bX_iK\left\{\frac{\varepsilon_i(\bbeta^*(u))}{h}\right\}
\,\mathrm dH(u)
\Bigg\| \nonumber \\
&\leq
\frac{C_5}{h}
\max_{1\leq j\leq m}|\tau_j-\tau_{j-1}|
=o(n^{-1/2})
=o\left(\sqrt{\frac{p\log n}{n}}\right).
\label{eq:prop2_grid_rem}
\end{align}

Substituting \eqref{eq:prop2_hessian_rem}--\eqref{eq:prop2_grid_rem} into
\eqref{eq:prop2_exact} yields, uniformly over the grid,
\begin{align}
&\quad \bGamma_k(\hat{\bbeta}_k-\bbeta_k^*)
+\sum_{j=1}^k\omega_j\mathbf\Sigma_{j-1}
(\hat{\bbeta}_{j-1}-\bbeta_{j-1}^*)
\nonumber \\
&=\frac{1}{n}\Bigg[
U_h(\bbeta_k^*;D)
+\sum_{i=1}^n\int_{\tau_L}^{\tau_k}
\bX_iK\left\{\frac{\varepsilon_i(\bbeta^*(u))}{h}\right\}
\,\mathrm dH(u)
-V_h(\bbeta_k^*;D)\bbeta_k^*
\Bigg]+R_{n,k}, \label{eq:prop2_grid}
\end{align}
where
\[
\max_{0\leq k\leq m}\|R_{n,k}\|
=o\left(\sqrt{\frac{p\log n}{n}}\right).
\]

Finally, consider $\tau\in[\tau_k,\tau_{k+1})$ for $0\leq k<m$. Condition C2 and the Lipschitz
continuity of $\bbeta^*(\cdot)$ imply that $\bGamma_\tau$ and
$\mathbf\Sigma_\tau$ are uniformly Lipschitz on $[\tau_L,\tau_U]$.
Moreover, $H(\cdot)$ has a bounded derivative on this interval. Therefore,
\eqref{eq:prop2_uniform_rate} gives
\begin{align*}
&\max_{0\leq k<m}\sup_{\tau\in[\tau_k,\tau_{k+1})}
\left\|
\bGamma_\tau\{\hat{\bbeta}(\tau)-\bbeta^*(\tau)\}
-\bGamma_k(\hat{\bbeta}_k-\bbeta_k^*)
\right\|\leq C_6
\max_{1\leq j\leq m}|\tau_j-\tau_{j-1}|.
\end{align*}
The same Lipschitz properties and the piecewise-constant extension yield
\begin{align*}
&\max_{0\leq k<m}\sup_{\tau\in[\tau_k,\tau_{k+1})}
\Bigg\|
\sum_{j=1}^k\omega_j\mathbf\Sigma_{j-1}
(\hat{\bbeta}_{j-1}-\bbeta_{j-1}^*)
-\int_{\tau_0}^{\tau}\mathbf\Sigma_u
\{\hat{\bbeta}(u)-\bbeta^*(u)\}\,\mathrm dH(u)
\Bigg\|\\
&\qquad\leq C_7
\max_{1\leq j\leq m}|\tau_j-\tau_{j-1}|.
\end{align*}

For the leading score on the right-hand side of \eqref{eq:prop2_grid},
Condition C3 implies that $K(u)+u\dot K(u)$ is Lipschitz. Combining
$U_h(\bbeta;D)-V_h(\bbeta;D)\bbeta$ and using the Lipschitz continuity of
$\bbeta^*(\cdot)$ and boundedness of $\bX_i$ give
\begin{align*}
&\max_{0\leq k<m}\sup_{\tau\in[\tau_k,\tau_{k+1})}
\frac{1}{n}\Bigg\|\\
&\quad 
U_h\{\bbeta^*(\tau);D\}
+\sum_{i=1}^n\int_{\tau_L}^{\tau}
\bX_iK\left\{\frac{\varepsilon_i(\bbeta^*(u))}{h}\right\}
\,\mathrm dH(u)
-V_h\{\bbeta^*(\tau);D\}\bbeta^*(\tau)\\
&\quad
-U_h(\bbeta_k^*;D)
-\sum_{i=1}^n\int_{\tau_L}^{\tau_k}
\bX_iK\left\{\frac{\varepsilon_i(\bbeta^*(u))}{h}\right\}
\,\mathrm dH(u)
+V_h(\bbeta_k^*;D)\bbeta_k^*
\Bigg\|\\
&\qquad\leq \frac{C_8}{h}
\max_{1\leq j\leq m}|\tau_j-\tau_{j-1}|
=o(n^{-1/2}).
\end{align*}
The integral over $[\tau_k,\tau]$ is $O(|\tau-\tau_k|)$ and is absorbed
into this bound.

Combining these interpolation bounds with
\eqref{eq:prop2_hessian_rem}--\eqref{eq:prop2_grid_rem} extends
\eqref{eq:prop2_grid} uniformly to $[\tau_L,\tau_U]$. Every bound used
above is deterministic on the event of probability at least $1-20n^{-p}$,
and the sum of these bounds is
$o(\sqrt{p\log n/n})$. Taking $a_n$ to be this deterministic sum divided
by $\sqrt{p\log n/n}$ gives $a_n\to0$ and
\[
\sup_{\tau\in[\tau_L,\tau_U]}\|R_n(\tau)\|
\leq a_n\sqrt{\frac{p\log n}{n}}.
\]
This completes the proof.
\hfill $\square$

\subsection*{Proof of Theorem 1}\label{proof:thm1}
For $b\geq1$, define
\[
\mathcal A_b
=
\bigcap_{l=1}^b
\left\{
\sup_{\tau\in[\tau_L,\tau_U]}
\|\widetilde{\bbeta}^{(l)}(\tau)-\bbeta^*(\tau)\|
\leq2C_1\sqrt{\frac{p\log n_l}{n_l}}
\right\}.
\]
We prove the result by induction on $b$.

For $b=1$, the assumed initial bound gives
$r_{\init}\leq C_1\sqrt{p\log n_1/n_1}$. Since
$h^{(1)}\asymp n_1^{-\gamma}$ and $\gamma<1/2$,
\[
\frac{r_{\init}^2}{h^{(1)}}
\leq
C_1^2\frac{p\log n_1}{n_1h^{(1)}}
=o\left(\sqrt{\frac{p\log n_1}{n_1}}\right) \qquad \text{ and }
\qquad
r_{\init}=o(h^{(1)}).
\]
Proposition 1 therefore implies, for all sufficiently large
$n_1$,
\[
\sup_{\tau\in[\tau_L,\tau_U]}
\|\widetilde{\bbeta}^{(1)}(\tau)-\bbeta^*(\tau)\|
\leq2C_1\sqrt{\frac{p\log n_1}{n_1}}
\]
with probability at least $1-10n_1^{-p}$. Thus
$\mathbb P(\mathcal A_1)\geq1-10n_1^{-p}$.

Now let $b\geq2$ and suppose that $\mathcal A_{b-1}$ holds. Conditional on
the preceding batches, $\widetilde{\bbeta}^{(b-1)}(\tau)$ is the initial estimator
for batch $b$ and satisfies
\[
r^{(b-1)}
:=
\sup_{\tau\in[\tau_L,\tau_U]}
\|\widetilde{\bbeta}^{(b-1)}(\tau)-\bbeta^*(\tau)\|
\leq2C_1\sqrt{\frac{p\log n_{b-1}}{n_{b-1}}}.
\]
Because  $h^{(b)}\asymp n_b^{-\gamma}$,
$n_{b-1}\leq n_b=O(n_{b-1}^{\kappa})$, and
$\kappa(\gamma+1/2)<1$, we have
\begin{align*}
\frac{p\log n_{b-1}/n_{b-1}}
{h^{(b)}\sqrt{p\log n_b/n_b}}\lesssim
n_{b-1}^{\kappa(\gamma+1/2)-1}
\frac{\log n_{b-1}}{\sqrt{\log n_b}}
\lesssim n_{b-1}^{\kappa(\gamma+1/2)-1}
\sqrt{\log n_{b-1}}
=o(1).
\end{align*}
Thus,
\[
\frac{p\log n_{b-1}}{n_{b-1}}
=o\left(
h^{(b)}\sqrt{\frac{p\log n_b}{n_b}}
\right),
\]
which is  the required warm-start relation.
Moreover, $\gamma<1/2$ implies
$\sqrt{p\log n_b/n_b}=o(h^{(b)})$. Hence
$p\log n_{b-1}/n_{b-1}=o\{(h^{(b)})^2\}$ and therefore
$r^{(b-1)}=o(h^{(b)})$. Proposition 1, applied conditionally
to batch $b$, now yields
\begin{align*}
&\quad \sup_{\tau\in[\tau_L,\tau_U]}
\|\widetilde{\bbeta}^{(b)}(\tau)-\bbeta^*(\tau)\|\\
&\leq
C_1\left\{
\frac{\{r^{(b-1)}\}^2}{h^{(b)}}
+(h^{(b)})^2+\sqrt{\frac{p\log n_b}{n_b}}
\right\}
\leq
C_1\left\{
\frac{4C_1^2p\log n_{b-1}}{n_{b-1}h^{(b)}}
+(h^{(b)})^2+\sqrt{\frac{p\log n_b}{n_b}}
\right\}
\\ &\leq2C_1\sqrt{\frac{p\log n_b}{n_b}}
\end{align*}
for all sufficiently large $n_1$, since $(h^{(b)})^2=o(\sqrt{p\log n_b/n_b})$. By the uniformity in the initial
neighbourhood in Proposition 1 and the independence of the
incoming batch from the preceding batches,
$
\mathbb P\left(\mathcal A_b^c\cap\mathcal A_{b-1}\right)
\leq10n_b^{-p}.$
Consequently,
\[
\mathbb P(\mathcal A_b^c)
\leq
\mathbb P(\mathcal A_{b-1}^c)+10n_b^{-p}
\leq
10\sum_{l=1}^b n_{l}^{-p}.
\]
This completes the induction.
\hfill $\square$

\subsection*{Proof of Theorem 2}\shortreftitle{Proof of the online representation}\label{proof:thm2}
Following the same arguments as used for Theorem~1,  it is straightforward to verify that all pilot conditions in Proposition
2 hold at every update.

Therefore, Proposition 2 applies to the current batch with
$n=n_b$, $h=h^{(b)}$, and $D=D_b$, using the original initial estimator when
$b=1$ and $\widetilde{\bbeta}^{(b-1)}$ when $b\geq2$. We obtain
\begin{align*}
&\quad \bGamma_{\tau}
\left\{\widetilde{\bbeta}^{(b)}(\tau)-\bbeta^*(\tau)\right\}
+\int_{\tau_0}^{\tau}\mathbf\Sigma_u
\left\{\widetilde{\bbeta}^{(b)}(u)-\bbeta^*(u)\right\}
\,\mathrm dH(u)\\
&=\frac{1}{n_b}\Bigg[
U_{h^{(b)}}\{\bbeta^*(\tau);D_b\}
+\sum_{i\in D_b}\int_{\tau_L}^{\tau}
\bX_iK\left\{
\frac{Y_i-\bX_i^{\T}\bbeta^*(u)}{h^{(b)}}
\right\}\,\mathrm dH(u)
\Bigg.\\ &\qquad\Bigg.{}-V_{h^{(b)}}\{\bbeta^*(\tau);D_b\}\bbeta^*(\tau)
\Bigg]
+R_{n_b}(\tau),
\end{align*}
where $
\sup_{\tau\in[\tau_L,\tau_U]}\|R_{n_b}(\tau)\|
\;=\;
o\left(\sqrt{pn_b^{-1}\log n_b}\right) $
on the joint event that the consistency bounds in Theorem
1 hold through batch $b-1$ and the current-batch event in
Proposition 2 holds. By Theorem 1, Proposition 2, and the independence
of $D_b$, this joint event has probability at least
\[
1-10\sum_{\ell=1}^{b-1}n_\ell^{-p}-20n_b^{-p}
\geq1-20\sum_{\ell=1}^b n_\ell^{-p}.
\]
This completes the proof. 
\hfill $\square$

\subsection*{Proof of Theorem 3}\shortreftitle{Proof of distributed consistency}\label{proof:thm3}
Let $D=\bigcup_{b=1}^B D_b$. By the additivity of the summary statistics,
for every iteration $g$ and quantile index $k$,
\begin{align*}
\sum_{b=1}^B
V_{h_g}\left(\hat{\bbeta}^{(g-1)}(\tau_k);D_b\right)
&=V_{h_g}\left(\hat{\bbeta}^{(g-1)}(\tau_k);D\right),\\
\sum_{b=1}^B
U_{h_g}\left(\hat{\bbeta}^{(g-1)}(\tau_k);D_b\right)
&=U_{h_g}\left(\hat{\bbeta}^{(g-1)}(\tau_k);D\right),\\
\sum_{b=1}^B
W_{h_g,j}\left(\hat{\bbeta}^{(g)}(\tau_{j-1});D_b\right)
&=W_{h_g,j}\left(\hat{\bbeta}^{(g)}(\tau_{j-1});D\right).
\end{align*}
Hence the distributed update in \textup{(11)} is exactly the closed-form
update in \textup{(9)} computed from the pooled sample $D$, with bandwidth
$h_g$ and pilot $\hat{\bbeta}^{(g-1)}$.

Let $C_1$ be the constant in Proposition 1, and define the bounds
\[
r_g=C_1\left\{
\frac{r_{g-1}^2}{h_g}+h_g^2+\sqrt{\frac{p\log n}{n}}
\right\},
\qquad 1\leq g\leq q_\gamma.
\]
For $g<q_\gamma$, the minimality of $q_\gamma$ gives
$(4/3)^{g-1}a_0<1/4+\gamma/2<1/2$. Hence
\[
r_{g-1}
=O\left(n^{-(4/3)^{g-1}a_0}+\sqrt{\frac{p\log n}{n}}\right)
=O\left(n^{-(4/3)^{g-1}a_0}\right),
\]
and the bandwidth choice gives
\[
\frac{r_{g-1}^2}{h_g}+h_g^2
=O\left\{n^{-(4/3)^g a_0}\right\}.
\]
Consequently, induction yields
\[
r_g=O\left\{n^{-(4/3)^g a_0}+\sqrt{\frac{p\log n}{n}}\right\},
\qquad 1\leq g<q_\gamma,
\]
and $r_{g-1}=o(h_g)$. Moreover, the preliminary bandwidth exponents are less
than $1/2$, so $p\log n=o(nh_g^2)$. They increase with $g$, and, when
$q_\gamma>1$, the minimality of $q_\gamma$ gives
\[
\frac23\left(\frac43\right)^{q_\gamma-2}a_0
<\frac16+\frac{\gamma}{3}<\gamma.
\]
Thus, the bandwidths are nonincreasing, and the grid condition at
$h_{q_\gamma}$ implies the corresponding condition at every earlier round.

At the final round, the definition of $q_\gamma$ gives
$(4/3)^{q_\gamma-1}a_0\geq1/4+\gamma/2>\gamma$, and hence
$r_{q_\gamma-1}=o(h_{q_\gamma})$. Furthermore,
$p\log n=o(nh_{q_\gamma}^2)$ because $\gamma<1/2$, and
\begin{align*}
\frac{r_{q_\gamma-1}^2}{h_{q_\gamma}}
&=O\left(n^{-2(4/3)^{q_\gamma-1}a_0+\gamma}
       +n^{-(4/3)^{q_\gamma-1}a_0+\gamma}
        \sqrt{\frac{p\log n}{n}}
       +\frac{p\log n}{n}n^\gamma\right)
=O\left(\sqrt{\frac{p\log n}{n}}\right),\\
h_{q_\gamma}^2
&=o\left(\sqrt{\frac{p\log n}{n}}\right).
\end{align*}
Thus $r_{q_\gamma}=O\{\sqrt{p\log n/n}\}$.

The initial assumption establishes the bound for $g=0$. At each subsequent
round, whenever the bound holds at iteration $g-1$, the preceding calculations
verify the conditions of Proposition 1. Induction and a union bound over
the $q_\gamma$ rounds prove the stated probability and rate.
\hfill $\square$

\subsection*{Proof of Theorem 4}\shortreftitle{Proof of the distributed representation}\label{proof:thm4}
By Theorem 3, with probability at least
$1-10q_\gamma n^{-p}$,
\[
\sup_{\tau\in[\tau_L,\tau_U]}
\|\hat{\bbeta}^{(q_\gamma)}(\tau)-\bbeta^*(\tau)\|
\leq C\sqrt{\frac{p\log n}{n}}.
\]
Then apply Proposition 2 to
the additional refinement with $r_{\init}=C\sqrt{p\log n/n}$. Since
$h_{q_\gamma+1}\asymp n^{-\gamma}$, $\gamma\in(1/4,1/2)$, we have
$r_{\init}/h_{q_\gamma+1}=o(1), r_{\init}^2/h_{q_\gamma+1}=o(\sqrt{p\log n/n})$, and $
h_{q_\gamma+1}^2=o(\sqrt{p\log n/n})$.
Moreover, $p\log n=o(nh_{q_\gamma+1}^2)$, and the grid condition in
Theorem 3 remains valid because
$h_{q_\gamma+1}\asymp h_{q_\gamma}$. Thus all conditions of Proposition
2 hold for the additional update on the preceding consistency
event. The uniformity of Proposition 2 over the pilot
neighbourhood allows the random pilot
$\hat{\bbeta}^{(q_\gamma)}$ to be used without an independence assumption.

Applying Proposition 2 with
$h=h_{q_\gamma+1}$ gives the displayed representation. Finally,
the consistency event fails with probability at most $10q_\gamma n^{-p}$,
and the event in Proposition 2 fails with probability at most
$20n^{-p}$. A union bound therefore gives the asserted probability
$1-(10q_\gamma+20)n^{-p}$.
\hfill $\square$

\clearpage
\section{Additional numerical results}\label{app:additional-results}
This appendix reports the additional simulation results and distributed real-data analyses associated with Sections~4--5 of the main manuscript. Full experimental designs, data definitions and resampling procedures appear in Appendices~\ref{app:sim-design} and~\ref{app:full-applications}.

\setcounter{table}{0}
\renewcommand{\thetable}{S\arabic{table}}
\renewcommand{\theHtable}{S\arabic{table}}

\subsection{Streaming estimation under the heteroscedastic model}\label{app:case2-results}
The simulation design, streaming construction and performance measures follow Appendices~\ref{app:sim-measures} and~\ref{app:sim-stream}. At $n=30{,}000$, Table~\ref{tab:hetero_results} reports ABias, ESE, and RMSE for Case~2, with all entries scaled by $10^3$.
Both methods are evaluated on the same valid replications, with 299 replications retained for Case~2. One replication in Case~2 is discarded, as the local \citet{peng2008survival} pilot for the streaming procedure is invalid. A valid replication requires finite coefficient paths across all grid points for both the sequential streaming updates and the corresponding full-data fit.
The streaming estimator has absolute biases below 0.018 for all reported coefficients and quantiles in Case~2. Full-data fitting yields smaller ESE and RMSE, while the streaming procedure obtains its estimates using only the current batch and the preceding coefficient path. At $n=30{,}000$, the final streaming update processes 10,948 observations without revisiting historical data.

\begin{table}[tbp]
\setlength{\tabcolsep}{4pt}
\tbl{Estimation performance under Case 2 (heteroscedastic error model, $n=30{,}000$)}{%
\begin{tabular}{ccccccccc}
		\toprule
		\multirow{2}{*}{$\tau$}
		& \multirow{2}{*}{Variable}
		& \multicolumn{3}{c}{$\hat{\bbeta}_{\text{PH}}$}
		& & \multicolumn{3}{c}{$\widetilde{\bbeta}$} \\
		\cmidrule{3-5} \cmidrule{7-9}
		& & ABias & ESE & RMSE & & ABias & ESE & RMSE \\
		\midrule
		\multirow{3}{*}{0.25}
		& $\beta_0$ & 1.24 & 19.60 & 19.61 & & 10.73 & 30.99 & 32.74 \\
		& $\beta_1$ & 4.01 & 31.50 & 31.70 & & 8.73 & 50.47 & 51.14 \\
		& $\beta_2$ & 0.80 & 16.75 & 16.74 & & 8.13 & 28.70 & 29.78 \\
		\midrule
		\multirow{3}{*}{0.50}
		& $\beta_0$ & 0.18 & 17.76 & 17.73 & & 10.89 & 29.80 & 31.68 \\
		& $\beta_1$ & 1.70 & 28.31 & 28.31 & & 3.10 & 49.57 & 49.58 \\
		& $\beta_2$ & 1.22 & 16.41 & 16.42 & & 4.87 & 27.31 & 27.70 \\
		\midrule
		\multirow{3}{*}{0.75}
		& $\beta_0$ & 0.29 & 19.73 & 19.70 & & 17.69 & 33.44 & 37.78 \\
		& $\beta_1$ & 1.86 & 30.95 & 30.95 & & 4.77 & 54.68 & 54.80 \\
		& $\beta_2$ & 2.37 & 18.15 & 18.27 & & 3.59 & 31.13 & 31.28 \\
		\bottomrule
	\end{tabular}}
\label{tab:hetero_results}
\begin{tabnote}
ABias, absolute bias; ESE, empirical standard error; RMSE, root mean squared error. All entries are multiplied by $10^3$.
\end{tabnote}
\end{table}

\FloatBarrier
\subsection{Distributed analysis of the SUPPORT cohort}\label{app:support-distributed}
The dataset, covariates and streaming comparison are described in Section~5.1 of the main manuscript. The preprocessing, bootstrap resampling and timing conventions are those specified in Appendix~\ref{app:full-applications}.

\textit{Distributed analysis.} We use $B=10$ balanced nodes. 
Table~\ref{tab:support_distributed} shows similar coefficient estimates from the two distributed methods at $\tau=0.25$. At the median, the proposed age and metastatic-cancer estimates are $-0.406$ and $-1.665$, closely matching the PH estimates of $-0.403$ and $-1.654$ in Table~1 of the main paper.
For these two covariates, the proposed estimates are also closer to PH than the \citet{sit2023} estimates at $\tau=0.75$. The mean fitting times are 0.223 seconds for the proposed implementation and 68.710 seconds for the \citet{sit2023} implementation.

\begin{table}[tbp]
\setlength{\tabcolsep}{3.5pt}
\renewcommand{\arraystretch}{1.04}
\tbl{Distributed CQR estimates for SUPPORT ($n=8873$, $B=10$)}{%
\begin{tabular}{lrrrrrrr}
		\toprule
		\multirow{2}{*}{Variable} & \multicolumn{2}{c}{$\tau=0.25$} & \multicolumn{2}{c}{$\tau=0.50$} & \multicolumn{2}{c}{$\tau=0.75$} & \multirow{2}{*}{\shortstack{Mean time\\(seconds)}} \\
		\cmidrule(lr){2-3}\cmidrule(lr){4-5}\cmidrule(lr){6-7}
		& Est & $10^3$ ESE & Est & $10^3$ ESE & Est & $10^3$ ESE & \\
		\midrule
		\multicolumn{8}{l}{\textit{Proposed distributed $\hat{\bbeta}$}}\\[2pt]
		Intercept & 6.860 & 949.55 & 8.409 & 999.82 & 10.920 & 1228.70 & \multirow{8}{*}{0.223} \\
		Age (per 10 years) & -0.202 & 32.02 & -0.406 & 30.38 & -0.404 & 37.83 &  \\
		Comorbidity count & 0.155 & 32.91 & -0.065 & 36.57 & -0.191 & 36.85 &  \\
		Nonmetastatic cancer & -0.764 & 91.64 & -1.529 & 143.02 & -0.849 & 179.43 &  \\
		Metastatic cancer & -0.094 & 89.16 & -1.665 & 105.11 & -2.334 & 140.40 &  \\
		Heart rate (per 10 bpm) & -0.089 & 12.20 & -0.093 & 15.85 & -0.054 & 12.55 &  \\
		$\log(1+\mathrm{WBC})$ & -0.168 & 69.44 & -0.103 & 71.28 & 0.108 & 54.94 &  \\
		Sodium (per 5 mmol/L) & -0.041 & 33.38 & 0.061 & 34.36 & 0.014 & 41.41 &  \\
		\midrule
		\multicolumn{8}{l}{\textit{Sit--Xing $\hat{\bbeta}_{\mathrm{SX}}$}}\\[2pt]
		Intercept & 6.877 & 881.25 & 8.044 & 900.79 & 8.213 & 490.08 & \multirow{8}{*}{68.710} \\
		Age (per 10 years) & -0.195 & 31.79 & -0.272 & 25.45 & -0.127 & 9.57 &  \\
		Comorbidity count & 0.149 & 34.25 & 0.004 & 23.37 & -0.080 & 17.36 &  \\
		Nonmetastatic cancer & -0.749 & 88.97 & -1.338 & 148.88 & -0.529 & 66.80 &  \\
		Metastatic cancer & -0.101 & 96.32 & -1.323 & 68.36 & -1.239 & 48.31 &  \\
		Heart rate (per 10 bpm) & -0.093 & 12.68 & -0.074 & 12.09 & -0.033 & 6.73 &  \\
		$\log(1+\mathrm{WBC})$ & -0.162 & 70.04 & -0.096 & 64.96 & -0.039 & 27.35 &  \\
		Sodium (per 5 mmol/L) & -0.042 & 31.24 & 0.020 & 30.18 & 0.006 & 17.31 &  \\
		\bottomrule
	\end{tabular}}
\label{tab:support_distributed}
\begin{tabnote}
Est denotes the original-sample coefficient estimate; only ESE is multiplied by $10^3$. ESEs and mean fitting times use 94 paired valid patient-level bootstrap resamples out of 100. Each node contains 887 or 888 patients.
\end{tabnote}
\end{table}

\FloatBarrier
\subsection{Distributed analysis of KKBox subscription durations}\label{app:kkbox-distributed}
The dataset, covariates and streaming comparison are described in Section~5.2 of the main manuscript. The preprocessing, bootstrap resampling and timing conventions are those specified in Appendix~\ref{app:full-applications}.

\textit{Distributed analysis.} We consider $B=20$ and 50 balanced nodes (Table~\ref{tab:kkbox_distributed}). The proposed estimates are stable across partitions, with a maximum absolute difference of 0.0051 over all coefficients and reported quantiles. Both methods retain positive price coefficients and negative prior-churn coefficients. At $\tau=0.75$, the proposed prior-churn ESEs are 0.0298 and 0.0299, compared with 0.0573 and 0.0550 for Sit--Xing. Mean fitting times are 0.705 and 0.506 seconds for the proposed implementation, compared with 123.252 and 61.539 seconds for Sit--Xing.

\begingroup
\small

\setlength{\tabcolsep}{3.5pt}
\renewcommand{\arraystretch}{1.04}
\setlength{\LTcapwidth}{\linewidth}
\begin{longtable}{lrrrrrrr}
\caption{Distributed CQR estimates for KKBox ($n=23{,}590$).}\label{tab:kkbox_distributed}\\

		\toprule
		\multirow{2}{*}{Variable} & \multicolumn{2}{c}{$\tau=0.25$} & \multicolumn{2}{c}{$\tau=0.50$} & \multicolumn{2}{c}{$\tau=0.75$} & \multirow{2}{*}{\shortstack{Mean time\\(seconds)}} \\
		\cmidrule(lr){2-3}\cmidrule(lr){4-5}\cmidrule(lr){6-7}
		& Est & $10^3$ ESE & Est & $10^3$ ESE & Est & $10^3$ ESE & \\
		\midrule
\endfirsthead
\multicolumn{8}{l}{\textbf{Table \thetable.} Distributed CQR estimates for KKBox (continued).}\\

		\toprule
		\multirow{2}{*}{Variable} & \multicolumn{2}{c}{$\tau=0.25$} & \multicolumn{2}{c}{$\tau=0.50$} & \multicolumn{2}{c}{$\tau=0.75$} & \multirow{2}{*}{\shortstack{Mean time\\(seconds)}} \\
		\cmidrule(lr){2-3}\cmidrule(lr){4-5}\cmidrule(lr){6-7}
		& Est & $10^3$ ESE & Est & $10^3$ ESE & Est & $10^3$ ESE & \\
		\midrule
\endhead
\multicolumn{8}{r}{\footnotesize Continued on the next page.}\\
\endfoot
\bottomrule
\multicolumn{8}{p{0.96\linewidth}}{\footnotesize Est denotes the original-sample coefficient estimate; only ESE is multiplied by $10^3$. ESEs and mean fitting times use 100 paired valid user-level bootstrap resamples for $B=20$ and 91 for $B=50$, out of 100 per configuration. Node sizes are 1179--1180 and 471--472, respectively.}\\
\endlastfoot

		\multicolumn{8}{l}{\textit{Proposed distributed $\hat{\bbeta}$, $B=20$}}\\*[2pt]
		Intercept & 1.621 & 30.96 & 2.373 & 45.01 & 3.621 & 76.49 & \multirow{5}{*}{0.705} \\*
		Age (per 10 years) & 0.010 & 6.66 & 0.019 & 7.88 & 0.025 & 13.64 &  \\*
		$\log(1+\mathrm{Price})$ & 0.527 & 1.92 & 0.501 & 3.12 & 0.561 & 7.23 &  \\*
		$\log(2+\mathrm{Days})$ & 0.049 & 5.12 & 0.114 & 5.18 & -0.025 & 9.96 &  \\*
		Prior churn & -1.189 & 9.78 & -1.393 & 12.74 & -1.341 & 29.77 &  \\
		\midrule
		\multicolumn{8}{l}{\textit{Sit--Xing $\hat{\bbeta}_{\mathrm{SX}}$, $B=20$}}\\*[2pt]
		Intercept & 1.631 & 31.04 & 2.468 & 44.17 & 3.349 & 37.25 & \multirow{5}{*}{123.252} \\*
		Age (per 10 years) & 0.002 & 3.32 & 0.006 & 4.60 & 0.001 & 7.12 &  \\*
		$\log(1+\mathrm{Price})$ & 0.532 & 1.97 & 0.472 & 4.11 & 0.552 & 5.36 &  \\*
		$\log(2+\mathrm{Days})$ & 0.050 & 4.87 & 0.112 & 5.04 & 0.008 & 6.16 &  \\*
		Prior churn & -1.227 & 10.15 & -1.385 & 10.35 & -1.172 & 57.30 &  \\
		\midrule
		\multicolumn{8}{l}{\textit{Proposed distributed $\hat{\bbeta}$, $B=50$}}\\*[2pt]
		Intercept & 1.621 & 31.02 & 2.374 & 44.74 & 3.623 & 75.18 & \multirow{5}{*}{0.506} \\*
		Age (per 10 years) & 0.010 & 6.82 & 0.019 & 8.15 & 0.024 & 13.41 &  \\*
		$\log(1+\mathrm{Price})$ & 0.527 & 1.96 & 0.501 & 3.19 & 0.561 & 7.27 &  \\*
		$\log(2+\mathrm{Days})$ & 0.049 & 5.14 & 0.114 & 5.21 & -0.025 & 9.49 &  \\*
		Prior churn & -1.189 & 10.03 & -1.398 & 12.75 & -1.347 & 29.90 &  \\
		\midrule
		\multicolumn{8}{l}{\textit{Sit--Xing $\hat{\bbeta}_{\mathrm{SX}}$, $B=50$}}\\*[2pt]
		Intercept & 1.634 & 31.71 & 2.470 & 40.43 & 3.345 & 38.42 & \multirow{5}{*}{61.539} \\*
		Age (per 10 years) & 0.002 & 3.40 & 0.006 & 5.34 & 0.001 & 7.27 &  \\*
		$\log(1+\mathrm{Price})$ & 0.532 & 2.03 & 0.473 & 5.34 & 0.552 & 5.58 &  \\*
		$\log(2+\mathrm{Days})$ & 0.049 & 4.96 & 0.112 & 4.91 & 0.009 & 6.03 &  \\*
		Prior churn & -1.228 & 10.45 & -1.386 & 11.63 & -1.173 & 54.98 &  \\
		\end{longtable}
\endgroup

\FloatBarrier

\FloatBarrier
\section{Simulation design and detailed results} \label{app:sim-design}
\subsection{Design and performance measures}\label{app:sim-measures}
We evaluate the finite-sample accuracy and computational performance of the proposed streaming and distributed CQR procedures through Monte Carlo simulations. All experiments are implemented in \textsf{R}, with the proposed closed-form updates implemented in \textsf{C++} through \textsf{Rcpp} and \textsf{RcppArmadillo} \citep{eddelbuettel2011rcpp}. 

We adopt the two data-generating models from \citet{peng2008survival}. 
In both cases, let $\bX=(1,X_1,X_2)^\top$, where $X_1\sim\mathrm{Unif}(0,1)$ and $X_2\sim\mathrm{Bernoulli}(0.5)$ are independent. The fixed generating coefficients are $\beta_1=0.5$ and $\beta_2=-0.5$, with a zero fixed intercept. These coefficients are distinguished from the quantile coefficient function $\bbeta^*(\tau)=(\beta_0^*(\tau),\beta_1^*(\tau),\beta_2^*(\tau))^\top$, defined by $Q_{\log T}(\tau\mid\boldsymbol X)=\boldsymbol X^\top\bbeta^*(\tau)$. 
\begin{enumerate}
	\item[Case 1.] Homoscedastic error model.
	The log survival time is generated from
	\begin{equation}\label{eq:model1}
		\log T=\beta_1X_1+\beta_2X_2+\epsilon,  \quad \quad \epsilon \sim \text{Extreme Value} (0,1). 
	\end{equation}
	Conditional on $X_2$, censoring times follow $C\sim\operatorname{Unif}(0,3.8)$ when $X_2=0$ and $C\sim\operatorname{Unif}(0.1,3.8)$ when $X_2=1$. The true quantile coefficients are 
	$\bbeta^*(\tau) = (\beta^*_0(\tau), \beta^*_1, \beta^*_2)^\top$, 
	where $ \beta^*_1=0.5, \beta^*_2=-0.5$, and $\beta^*_0(\tau)=\log\{-\log(1-\tau)\}$ is the $\tau$-th quantile of $\epsilon$. 
	
	\item[Case 2.] Heteroscedastic error model.
	The log survival time is generated as
	\begin{equation}\label{eq:model2}
		\log T=\beta_1X_1+\beta_2X_2\xi+\epsilon, \qquad \xi\sim\mathrm{Exp}(1),\quad \epsilon\sim N(0,1),
	\end{equation}
	where $\xi$ and $\epsilon$ are mutually independent and independent of the covariates. The random coefficient induces $\operatorname{Var}(\log T\mid X_1,X_2) =1+\beta_2^2X_2$. Censoring times follow $\text{Unif}\left(0.3 \cdot \mathbb{I}(X_2=1), 5.2\right)$. The true quantile coefficient vector is $\bbeta^*(\tau) = (\beta^*_0(\tau), \beta^*_1, \beta^*_2(\tau))^\top$, with $\beta^*_0(\tau)=\Phi^{-1}(\tau)$, $\beta^*_1=0.5$, and $\beta^*_2(\tau)=Q_{\epsilon-0.5\xi}(\tau)-\Phi^{-1}(\tau)$, where $\Phi$ is the CDF of the standard normal distribution. 
\end{enumerate}

In both cases, $C$ is independent of the failure-time errors conditional on the covariates, satisfying $T\perp C\mid\boldsymbol X$. The observed data are $Y=\min(\log T,\log C)$ and $\Delta=\mathbb I(T\leq C)$. 
The censoring distributions are chosen to attain a nominal 25\% censoring rate. 
We conduct $R=300$ Monte Carlo replications for each configuration. The streaming estimator is compared with the full-data \citet{peng2008survival} estimator $\hat{\bbeta}_{\mathrm{PH}}$, while the distributed estimator is compared with an R reconstruction of Algorithm~2 of \citet{sit2023}. 
Both proposed procedures estimate the coefficient paths over $\mathcal T=\{0.10,0.11,\ldots,0.80\}$, and performance is reported at $\tau\in\{0.25,0.50,0.75\}$. Bandwidths are chosen according to the theoretical rate prescriptions, with a prespecified multiplicative constant of 1.5.

For each comparison, let $\mathcal R$ denote the common set of valid
replications, $R_v=|\mathcal R|$, and
$\bar{\hat\beta}_j(\tau)
=R_v^{-1}\sum_{r\in\mathcal R}\hat\beta_{r,j}(\tau)$.
We evaluate
\[
\begin{alignedat}{2}
	\operatorname{ABias}_j(\tau)
	&=\left|\bar{\hat\beta}_j(\tau)-\beta_j^*(\tau)\right|,
	&\qquad
	\operatorname{ESE}_j(\tau)
	&=\left[
	\frac{\sum_{r\in\mathcal R}
		\{\hat\beta_{r,j}(\tau)-\bar{\hat\beta}_j(\tau)\}^{2}}
	{R_v-1}
	\right]^{1/2},\\
	\operatorname{AMSE}(\tau)
	&=\frac13\sum_{j=0}^{2}\operatorname{RMSE}_j^2(\tau),
	&\qquad
	\operatorname{RMSE}_j(\tau)
	&=\left[
	\frac{\sum_{r\in\mathcal R}
		\{\hat\beta_{r,j}(\tau)-\beta_j^*(\tau)\}^{2}}
	{R_v}
	\right]^{1/2}.
\end{alignedat}
\]
Here AMSE averages the mean squared errors across the three coefficients.
Validity criteria are given below, and retained replication counts
accompany the results.

\subsection{Streaming data}\label{app:sim-stream}

As in Section~4.1 of the main paper, the first update uses $n_1=n_0$ new observations. For $b\ge2$, the planned batch size is $n_b=\lfloor n_{b-1}^{1.05}\rfloor$. The final batch is adjusted to attain the prescribed total sample size. If the remainder is smaller than the preceding batch, the two are merged. Each update processes the current batch, without revisiting historical observations. We retain the default internal numerical grid of the \textsf{quantreg} implementation of \citet{peng2008survival} estimator and extract estimates at the three target quantiles.

Table~\ref{tab:homo_results} reports ABias, ESE, and RMSE for Case~1, with all entries scaled by $10^3$. The corresponding Case~2 results and discussion are provided in Appendix~\ref{app:additional-results}, Table~\ref{tab:hetero_results}. Both methods are evaluated on the same valid replications, with 300 replications retained for Case~1. A valid replication requires finite coefficient paths across all grid points for both the sequential streaming updates and the corresponding full-data fit.

\begin{table}[tbp]
\setlength{\tabcolsep}{4pt}
\tbl{Estimation performance under Case 1 (homoscedastic error model, $n=30{,}000$)}{%
\begin{tabular}{ccccccccc}
		\toprule
		\multirow{2}{*}{$\tau$}
		& \multirow{2}{*}{Variable}
		& \multicolumn{3}{c}{$\hat{\bbeta}_{\text{PH}}$}
		& & \multicolumn{3}{c}{$\widetilde{\bbeta}$} \\
		\cmidrule{3-5} \cmidrule{7-9}
		& & ABias & ESE & RMSE & & ABias & ESE & RMSE \\
		\midrule
		\multirow{3}{*}{0.25}
		& $\beta_0$ & 1.95 & 26.61 & 26.64 & & 14.04 & 45.76 & 47.80 \\
		& $\beta_1$ & 1.33 & 42.63 & 42.58 & & 1.78 & 74.84 & 74.74 \\
		& $\beta_2$ & 0.01 & 24.29 & 24.25 & & 4.96 & 40.74 & 40.97 \\
		\midrule
		\multirow{3}{*}{0.50}
		& $\beta_0$ & 2.99 & 19.76 & 19.95 & & 14.90 & 35.54 & 38.48 \\
		& $\beta_1$ & 2.16 & 30.51 & 30.54 & & 3.77 & 56.21 & 56.24 \\
		& $\beta_2$ & 0.97 & 16.86 & 16.86 & & 5.29 & 26.70 & 27.18 \\
		\midrule
		\multirow{3}{*}{0.75}
		& $\beta_0$ & 1.42 & 18.05 & 18.07 & & 15.18 & 32.93 & 36.21 \\
		& $\beta_1$ & 0.36 & 29.33 & 29.29 & & 0.82 & 51.47 & 51.39 \\
		& $\beta_2$ & 0.72 & 16.02 & 16.01 & & 2.50 & 25.86 & 25.94 \\
		\bottomrule
	\end{tabular}}
\label{tab:homo_results}
\begin{tabnote}
ABias, absolute bias; ESE, empirical standard error; RMSE, root mean squared error. All entries are multiplied by $10^3$.
\end{tabnote}
\end{table}

Figure~1 of the main paper presents the results for $n\geq5000$, using 300 paired valid replications in Case~1 and 299--300 in Case~2. The shaded bands show two Monte Carlo standard errors around the estimated AMSE, where each standard error is the sample standard deviation of the replication-specific mean squared coefficient errors divided by $\sqrt{R_v}$. The streaming AMSE declines as batch sizes grow, and its absolute deviation from the full-data benchmark shrinks accordingly. These results show improved empirical accuracy under the increasing-batch design.

Figure~2 of the main paper compares cumulative fitting time across identical batch arrivals. Both timing curves start from the PH fit on the initial batch. The streaming curve thereafter accumulates computation time for incremental batch updates, while the benchmark curve accumulates the cost of refitting the PH model on all accumulated observations upon each new batch arrival.

The storage curves quantify the sizes of the input data and coefficient arrays required at each update. The full-data benchmark retains all available observations, whereas the streaming update requires the current batch and the preceding coefficient path. Streaming storage increases with the batch sizes while remaining below the persistent storage required for full-data refitting.

\subsection{Distributed data}\label{app:sim-dist}

The implementation uses an iteration-dependent bandwidth schedule motivated by Theorems~3--4. One iteration updates all 71 quantile levels. The algorithm stops when $\max_{\tau_k\in\mathcal T} \max_{0\leq j\leq2} \left| \widehat{\beta}^{(g)}_j(\tau_k) -\widehat{\beta}^{(g-1)}_j(\tau_k)\right|<10^{-3}$. A replication is successful if the pilot and subsequent updates are finite and the stopping criterion is satisfied.

Table~\ref{tab:distributed_iterations} reports the mean and standard deviation of the iteration counts among successful replications, together with their number out of 300. At a fixed $n$, the mean counts vary moderately across the considered values of $B$.

\begin{table}[tbp]
\setlength{\tabcolsep}{6pt}
\tbl{Iteration counts and successful replications of the proposed distributed CQR estimator for different total sample sizes $n$ and numbers of logical nodes $B$}{%
\begin{tabular}{rcccc}
		\toprule
		$n$ & $B=5$ & $B=10$ & $B=20$ & $B=40$\\
		\midrule
		\multicolumn{5}{l}{\textit{Case 1: Homoscedastic error model}}\\[3pt]
		2,000 & \shortstack{9.39 (2.38)\\\scriptsize 298/300} & \shortstack{9.65 (2.28)\\\scriptsize 296/300} & \shortstack{9.62 (2.14)\\\scriptsize 277/300} & \shortstack{9.84 (2.20)\\\scriptsize 223/300}\\[5pt]
		10,000 & \shortstack{5.39 (0.67)\\\scriptsize 300/300} & \shortstack{5.54 (0.76)\\\scriptsize 300/300} & \shortstack{5.72 (0.65)\\\scriptsize 300/300} & \shortstack{5.82 (0.66)\\\scriptsize 299/300}\\[5pt]
		30,000 & \shortstack{4.23 (0.44)\\\scriptsize 300/300} & \shortstack{4.22 (0.43)\\\scriptsize 300/300} & \shortstack{4.44 (0.53)\\\scriptsize 300/300} & \shortstack{4.68 (0.53)\\\scriptsize 300/300}\\[5pt]
		\midrule
		\multicolumn{5}{l}{\textit{Case 2: Heteroscedastic error model}}\\[3pt]
		2,000 & \shortstack{7.96 (1.58)\\\scriptsize 297/300} & \shortstack{8.41 (1.62)\\\scriptsize 277/300} & \shortstack{8.37 (2.54)\\\scriptsize 252/300} & \shortstack{8.66 (1.70)\\\scriptsize 193/300}\\[5pt]
		10,000 & \shortstack{4.79 (0.58)\\\scriptsize 300/300} & \shortstack{5.01 (0.46)\\\scriptsize 300/300} & \shortstack{5.23 (0.53)\\\scriptsize 299/300} & \shortstack{5.38 (0.57)\\\scriptsize 290/300}\\[5pt]
		30,000 & \shortstack{4.02 (0.22)\\\scriptsize 300/300} & \shortstack{4.03 (0.21)\\\scriptsize 300/300} & \shortstack{4.09 (0.29)\\\scriptsize 300/300} & \shortstack{4.28 (0.46)\\\scriptsize 300/300}\\[5pt]
		\bottomrule
	\end{tabular}}
\label{tab:distributed_iterations}
\begin{tabnote}
Each cell reports the mean (standard deviation) of the iteration count among successful replications on the first line and the number of successful replications out of 300 on the second line.
\end{tabnote}
\end{table}

The second experiment fixes $n_b=200$ and varies $B\in\{10,50,100,200\}$, giving total sample sizes $n\in\{2000,10000,20000,40000\}$. This design evaluates end-to-end scalability under a fixed local workload. The comparison method uses local Kaplan--Meier redistribution weights, and 15 refinement rounds at each target quantile $\tau\in\{0.25,0.50,0.75\}$. Method-specific tuning is retained, the proposed estimator uses the bandwidth schedule above, whereas the comparison implementation uses a generalized cross-validation search.

\begin{figure}[tbp]
	\centering
	\includegraphics[width=0.9\linewidth]{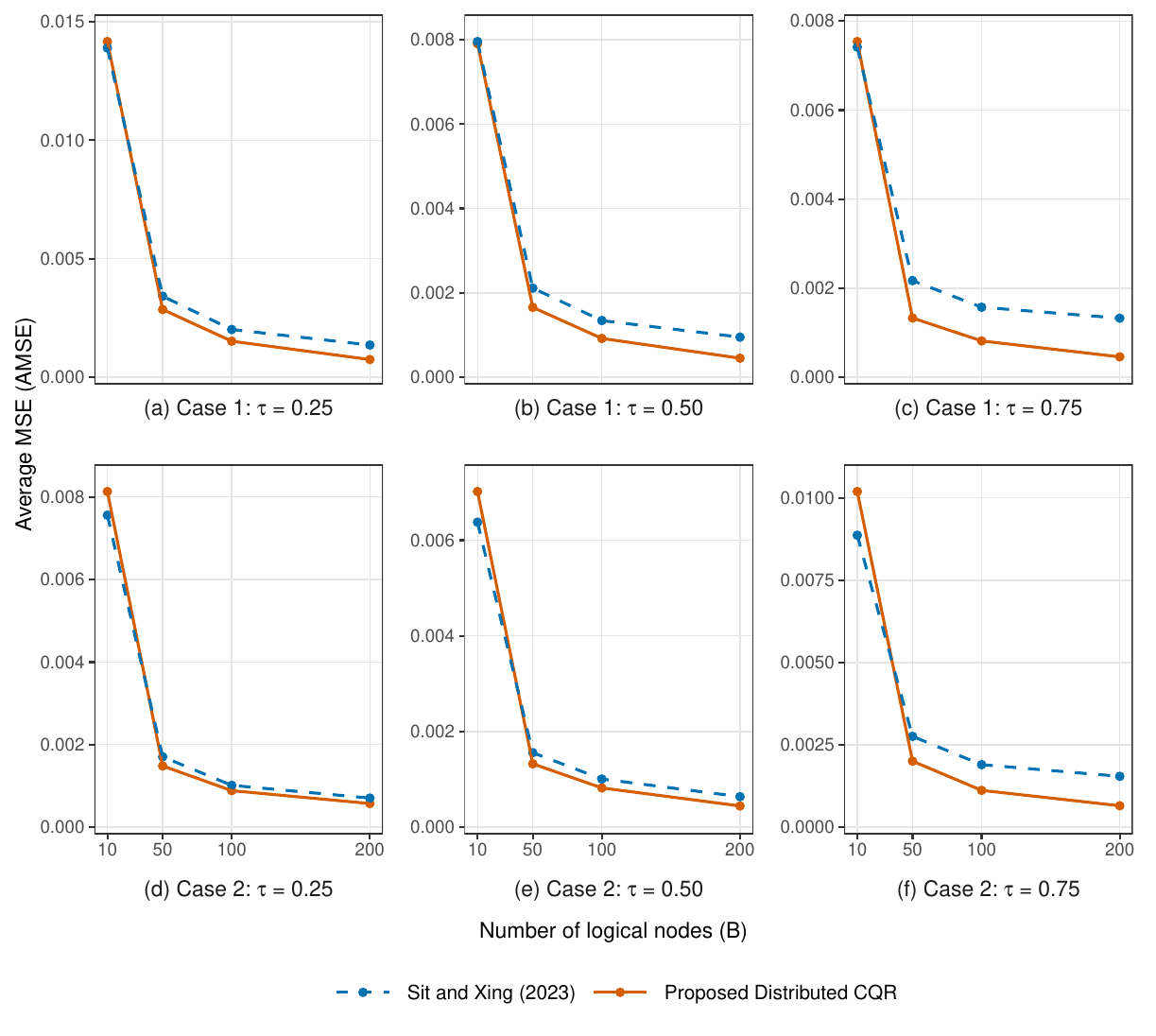}
	\caption{AMSE comparison of the proposed distributed CQR estimator and \citet{sit2023} at $\tau=0.25,0.50,0.75$. Each node has $n_b=200$ observations, so $B=10,50,100,200$ yields $n=2000,10000,20000,40000$. Panels (a)--(c) correspond to Case~1 (homoscedastic errors), and panels (d)--(f) to Case~2 (heteroscedastic errors). 
	}
	\shortreftitle{Distributed estimation error}\label{fig3}
\figurealt{Six panels show estimation error over four node counts. From 50 nodes onwards, the proposed estimator has lower average mean squared error at all three quantiles in both models. At 200 nodes its largest relative gain is at the upper quartile.}
\end{figure}

Figure~\ref{fig3} shows that AMSE decreases across the four configurations for both methods as total sample size increases. The largest relative reductions occur at $\tau=0.75$. The estimation gains are most pronounced in the larger configurations and at the upper target quantile.

\begin{figure}[tbp]
	\centering 
	\includegraphics[width=0.7\linewidth]{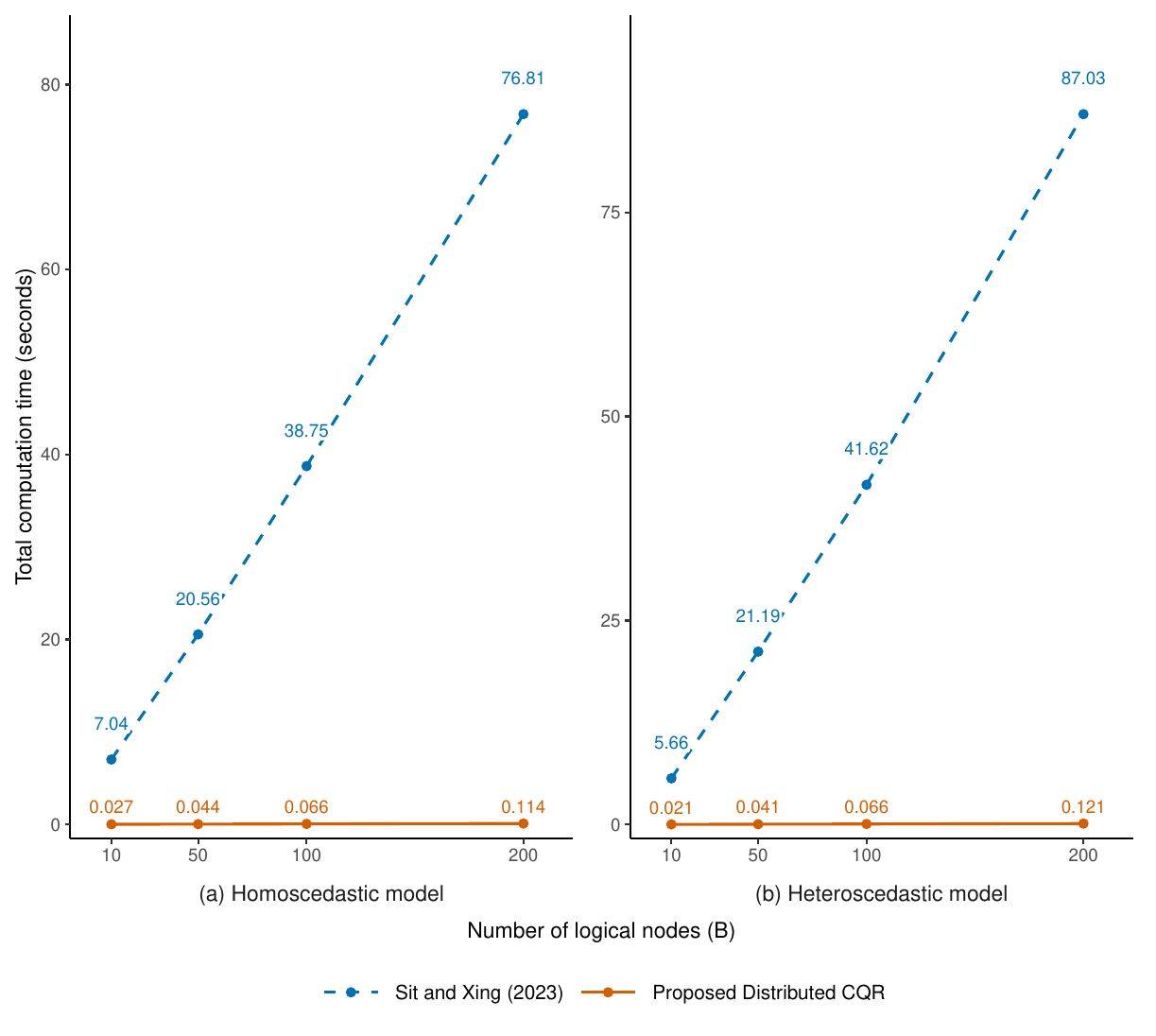}
	\caption{Mean total elapsed time of the proposed distributed CQR estimator and the estimator of \citet{sit2023}, with $n_b=200$ observations per logical node and $n=200B$. Panels (a) and (b) show Cases~1 and~2, respectively. }
	\shortreftitle{Distributed fitting time}\label{fig4}
\figurealt{Two panels show elapsed time as the number of nodes increases from 10 to 200. The proposed implementation stays below 0.13 seconds in both models. The comparison implementation rises to about 77 and 87 seconds, respectively.}
\end{figure}

Figure~\ref{fig4} reports mean total elapsed time over the same paired valid replications. Timing includes initialization and, where applicable, local Kaplan--Meier estimation and bandwidth selection. Data generation, compilation, warm-up, and worker startup are excluded. As $B$ increases from 10 to 200, mean time for the proposed implementation increases from 0.027 to 0.114 seconds in Case~1 and from 0.021 to 0.121 seconds in Case~2. Corresponding times for the comparison implementation increase from 7.04 to 76.81 seconds and from 5.66 to 87.03 seconds.

\section{Full application results}\label{app:full-applications}
\subsection{Analysis conventions}

We apply the proposed streaming estimator $\widetilde{\bbeta}$ and distributed estimator $\hat{\bbeta}$ to SUPPORT survival times and KKBox subscription durations. Both applications estimate conditional log-time quantiles on $\{0.10,0.11,\ldots,0.75\}$ and report $\tau=0.25,0.50,0.75$. Benchmarks are the full-data \citet{peng2008survival} estimator $\hat{\bbeta}_{\mathrm{PH}}$ and the \citet{sit2023} estimator $\hat{\bbeta}_{\mathrm{SX}}$, reconstructed in R as described in Appendix~\ref{app:sim-dist}. 

Covariates are standardized using the initial batch (streaming) or first node (distributed), with coefficients back-transformed to the stated units. Each application uses 100 bootstrap resamples at patient (SUPPORT) or user (KKBox) level, sharing resamples and partitions across methods. ESEs are bootstrap sample standard deviations over paired valid fits; mean times use the same fits, with counts in table notes. Times include initialization, updates and method-specific tuning, excluding common preprocessing, compilation and worker startup. All nodes are logical partitions on one computer. The proposed Rcpp and \citet{sit2023} R implementations fit 66 grid quantiles and the three target quantiles, respectively. 

\subsection{Clinical survival in the SUPPORT cohort}\label{app:full-support}
The preprocessed Study to Understand Prognoses Preferences Outcomes and Risks of Treatment (SUPPORT) data \citep{knaus1995support}, combining the supplied training and test subsets, contain $n=8873$ patients with 31.97\% right-censoring and a median observed follow-up of 231 days. The covariates are age per 10 years, comorbidity count, nonmetastatic and metastatic cancer indicators (reference: no cancer), heart rate per 10 beats/minute, $\log(1+\mathrm{WBC})$ with WBC measured in $10^9$/L, and sodium per 5 mmol/L. We retain the supplied preprocessing. 
The distributed analysis of SUPPORT, including the comparison of coefficient estimates and fitting times, is presented in Appendix~\ref{app:support-distributed}, Table~\ref{tab:support_distributed}.

\textit{Streaming analysis.} An initial batch of $n_0=2000$ patients is followed by batches of 2000 and 4873. Table~1 of the main paper shows that both the streaming and PH estimates associate greater age and higher heart rate with shorter conditional survival times at all three reported quantiles. 
The metastatic-cancer coefficients are small in magnitude at $\tau=0.25$ and more negative at the median and upper quantile. At these latter two quantiles, the streaming estimates are $-1.570$ and $-2.217$, compared with $-1.654$ and $-2.046$ for PH. 
The streaming point estimates reproduce the principal PH patterns, although their bootstrap ESEs are generally larger in this finite sample. Its mean fitting time is 0.773 seconds, compared with 12.081 seconds for the full-data PH implementation.

\subsection{Subscription durations in KKBox}\label{app:full-kkbox}
We use the supplied \texttt{kkbox\_v1} data preprocessed by \citet{kvamme2019time}. The response is subscription-episode duration in days from episode start, with churn defined using the 30-day renewal rule. From the preprocessed file of 1,786,358 episodes, we randomly selected 60\% of users and then 5\% of that group, without replacement at each stage (seed 123). We excluded 30,084 of their 53,674 episodes because age at episode start was missing, nonpositive or flagged as implausible, or because registration duration was missing. The resulting analytic sample contains $n=23{,}590$ episodes from 19,144 users, with 19.77\% right-censoring. Covariates are age per 10 years, $\log(1+\mathrm{Price})$ for listed plan price, $\log(2+\mathrm{Days})$ for registration duration in days, and prior churn (one for a previous churn event). 
The distributed analysis of KKBox, including the comparisons across $B=20$ and 50 nodes, is presented in Appendix~\ref{app:kkbox-distributed}, Table~\ref{tab:kkbox_distributed}.

\textit{Streaming analysis.} We consider two streaming configurations. Initial batches of $n_0=1000$ and 2000 episodes yield six and four subsequent updates, respectively, under the increasing-batch construction of Appendix~\ref{app:sim-stream}. Both configurations are compared with the same full-data PH fit in Table~\ref{tab:kkbox_online}. The streaming log-price coefficients differ from PH by less than 0.010 at all reported quantiles under both configurations. Prior churn is negatively
associated with subscription duration throughout the quantile range; at the median, the streaming estimates are $-1.401$ and $-1.367$, compared with $-1.409$ for PH. Thus, both
streaming configurations recover the main full-data patterns. These results associate higher plan prices with longer conditional episode durations and previous churn with shorter durations.

\begin{table}[tbp]
\setlength{\tabcolsep}{3.5pt}
\renewcommand{\arraystretch}{1.04}
\tbl{Streaming CQR estimates for KKBox ($n=23{,}590$)}{%
\begin{tabular}{lrrrrrrr}
		\toprule
		\multirow{2}{*}{Variable} & \multicolumn{2}{c}{$\tau=0.25$} & \multicolumn{2}{c}{$\tau=0.50$} & \multicolumn{2}{c}{$\tau=0.75$} & \multirow{2}{*}{\shortstack{Mean time\\(seconds)}} \\
		\cmidrule(lr){2-3}\cmidrule(lr){4-5}\cmidrule(lr){6-7}
		& Est & $10^3$ ESE & Est & $10^3$ ESE & Est & $10^3$ ESE & \\
		\midrule
		\multicolumn{8}{l}{\textit{Full-data PH $\hat{\bbeta}_{\mathrm{PH}}$ (shared benchmark)}}\\[2pt]
		Intercept & 1.662 & 43.05 & 2.468 & 38.41 & 3.536 & 81.65 & \multirow{5}{*}{110.087} \\
		Age (per 10 years) & 0.002 & 3.00 & 0.008 & 4.30 & 0.003 & 10.29 &  \\
		$\log(1+\mathrm{Price})$ & 0.533 & 2.02 & 0.486 & 3.57 & 0.587 & 8.68 &  \\
		$\log(2+\mathrm{Days})$ & 0.045 & 6.96 & 0.111 & 4.41 & -0.018 & 10.96 &  \\
		Prior churn & -1.235 & 9.10 & -1.409 & 10.72 & -1.361 & 48.18 &  \\
		\midrule
		\multicolumn{8}{l}{\textit{Proposed streaming $\widetilde{\bbeta}$, $n_0=1000$ (six updates)}}\\[2pt]
		Intercept & 1.634 & 64.20 & 2.487 & 78.99 & 3.662 & 119.50 & \multirow{5}{*}{0.370} \\
		Age (per 10 years) & -0.005 & 16.22 & 0.002 & 13.96 & 0.019 & 23.30 &  \\
		$\log(1+\mathrm{Price})$ & 0.533 & 3.87 & 0.496 & 7.28 & 0.578 & 11.75 &  \\
		$\log(2+\mathrm{Days})$ & 0.057 & 7.98 & 0.109 & 7.71 & -0.029 & 14.20 &  \\
		Prior churn & -1.281 & 100.82 & -1.401 & 31.30 & -1.395 & 59.00 &  \\
		\midrule
		\multicolumn{8}{l}{\textit{Proposed streaming $\widetilde{\bbeta}$, $n_0=2000$ (four updates)}}\\[2pt]
		Intercept & 1.644 & 59.79 & 2.448 & 66.96 & 3.620 & 139.34 & \multirow{5}{*}{1.050} \\
		Age (per 10 years) & -0.004 & 12.47 & 0.011 & 13.89 & 0.034 & 29.01 &  \\
		$\log(1+\mathrm{Price})$ & 0.530 & 3.77 & 0.493 & 5.86 & 0.581 & 33.34 &  \\
		$\log(2+\mathrm{Days})$ & 0.052 & 6.70 & 0.113 & 6.63 & -0.032 & 15.91 &  \\
		Prior churn & -1.215 & 26.94 & -1.367 & 23.39 & -1.397 & 142.12 &  \\
		\bottomrule
	\end{tabular}}
\label{tab:kkbox_online}
\begin{tabnote}
Est denotes the original-sample coefficient estimate; only ESE is multiplied by $10^3$. ESEs and mean fitting times use the same 100 valid user-level bootstrap resamples. The PH benchmark is shared across streaming configurations. Prior churn equals one for a previous churn event.
\end{tabnote}
\end{table}

Together, the applications support the main empirical findings: streaming estimates
preserve the principal quantile-specific patterns of full-data PH, while distributed estimates remain stable across partition counts and are substantially faster in the implementations studied.

\bibliographystyle{biometrika}
\bibliography{resbib}